\documentclass[reprint, twocolumn, amsmath, amssymb, aps, prl, superscriptaddress]{revtex4-2}

\usepackage{amsthm}
\usepackage{graphicx}
\usepackage[colorlinks]{hyperref}
\hypersetup{linkcolor=magenta,urlcolor=blue,citecolor=blue}

\newtheorem{theorem}{Theorem}
\newtheorem{corollary}{Corollary}

\begin{document}

\title{No Finite Reversible Entanglement-Generating Set for Three-Qubit Pure States}

\author{Jinfu Gu}
\affiliation{School of Physics Science and Engineering, Tongji University, Shanghai 200092, China}

\author{Chenxu Wang}
\affiliation{School of Physics Science and Engineering, Tongji University, Shanghai 200092, China}

\author{Xingze Qiu}
\email{xingze@tongji.edu.cn}
\affiliation{School of Physics Science and Engineering, Tongji University, Shanghai 200092, China}

\date{\today}

\begin{abstract}
Bell pairs reversibly generate every bipartite pure state under asymptotic local operations and classical communication (LOCC). Whether finitely many elementary resources can play the same role for three or more laboratories has remained unresolved. We prove that any $M$ tripartite pure resources of arbitrary finite local dimensions reversibly generate at most $M$ distinct members of a continuous three-qubit family where a third qubit coherently records a Bell phase. This sharp counting law persists under fixed joint trace-distance error below $1$, enforces a target-dependent minimum cut-entropy loss for one-way preparation from fewer resources, and extends to the $N$-qubit Greenberger-Horne-Zeilinger (GHZ) class for every fixed $N \ge 3$, even arbitrarily close to $|\mathrm{GHZ}\rangle$ up to local unitaries. Our proof introduces a budget-dependent marginal entanglement profile obeying a fixed-error two-sided LOCC balance law. Solved via tensorized matrix norms, this profile equates its threshold with entanglement cost for all maximally correlated states and determines exact extremal GHZ-and-Bell formation and simultaneous distillation rates whose cycle loss equals the mixed-state irreversibility gap.
\end{abstract}

\maketitle

{\it Introduction}---How many elementary entangled states must separated laboratories store to prepare arbitrary multipartite pure states and recover their original supply at matching asymptotic rates under local operations and classical communication (LOCC) \cite{Horodecki2009RMP,Chitambar2019RMP}? For two laboratories, Bell pairs alone form a minimal reversible entanglement-generating set (MREGS), since entanglement entropy fixes the asymptotic reversible conversion rate \cite{Bennett1996PRA_Conc,Nielsen1999PRL,Vidal2000JMO}. Extending this minimal basis to three or more laboratories, as proposed by Bennett \textit{et al.} \cite{Bennett2000PRA}, confronts two subtleties. First, one bipartite resource spans a continuum of states via its conversion rate, so neither single-copy stochastic-LOCC (SLOCC) classes \cite{Dur2000PRA} nor infinite maximally entangled sets \cite{deVicente2013PRL} preclude a finite asymptotic basis. Second, unlike one-way tasks such as teleportation \cite{Bennett1993PRL}, state merging \cite{Horodecki2007CMP}, or entanglement combing \cite{Yang2009PRL}, reversibility conserves every single-party cut entropy. Yet because each party's entropy in a tripartite pure state never exceeds the sum of the other two, pairwise Bell pairs match every admissible entropy triple.

Because cut entropies cannot separate multipartite structures, Linden \textit{et al.} \cite{Linden2005QIP} introduced a marginal relative-entropy balance for locally invariant comparison sets. Subsequent work derived conditional obstructions \cite{Galvao2000JPA}, excluded the four-state Greenberger-Horne-Zeilinger (GHZ) and Bell list \cite{Acin2003QIC}, and identified a correlation deficit in a phase-record family \cite{Groisman2005PRA,Smolin2005PRA}. Other studies analyzed restricted communication \cite{Brandao2009Talk}, announced an exclusion of finite three-qubit sets \cite{Brandao2010Talk} (noting work in preparation \cite{BrandaoDatta2011IEEE}), or enlarged LOCC to positive-partial-transpose (PPT)-preserving \cite{Ishizaka2005PRA} and asymptotically entanglement-nonincreasing maps \cite{Streltsov2025IEEE}. Under unrestricted two-way LOCC, however, ruling out fixed lists never bounds larger generator sets of arbitrary finite dimensions, nor can scalar tests quantify losses when cut entropies and pairwise regularized separable or PPT relative entropies agree. Addressing both problems requires a multi-copy invariant that bounds how two-way feedback creates or destroys marginal entanglement without generator additivity and survives fixed conversion errors.

Here we build such an invariant through a budget-dependent marginal entanglement profile obeying a fixed-error two-sided balance law. Applied to a continuous three-qubit GHZ-class family, it proves that any $M$ finite-dimensional tripartite pure resources reversibly generate at most $M$ distinct members under unrestricted LOCC, even at fixed error below $1$, and incur a strictly positive cut-entropy loss when preparing more targets than stored resources. The same framework extends to $N$ laboratories ($N \ge 3$), equates the profile threshold with entanglement cost for all maximally correlated states, determines exact extremal GHZ-and-Bell formation and simultaneous distillation rates, and links multipartite cycle losses to mixed-state irreversibility.

{\it Witness family and sharp counting law}---To expose correlations invisible to cut entropies, consider laboratories $A$, $B$, and $C$ sharing the three-qubit family attributed to Rohrlich \cite{Linden2005QIP,Groisman2005PRA,Smolin2005PRA}. With $|\Phi_\pm\rangle = (|00\rangle \pm |11\rangle)/\sqrt{2}$ and $0 < p < 1/2$, define
\begin{equation}
\begin{split}
|\chi_p\rangle :={}& \sqrt{1-p}\,|\Phi_+\rangle_{AB}|0\rangle_C + \sqrt{p}\,|\Phi_-\rangle_{AB}|1\rangle_C \\
={}& \frac{1}{\sqrt{2}}\Bigl(|00\rangle_{AB}|c_+(p)\rangle_C + |11\rangle_{AB}|c_-(p)\rangle_C\Bigr),
\end{split}
\label{eq:qubit_witness}
\end{equation}
where $|c_\pm(p)\rangle = \sqrt{1-p}|0\rangle \pm \sqrt{p}|1\rangle$ have overlap $\langle c_-(p)|c_+(p)\rangle = 1 - 2p$. In the first form, $C$ coherently records a Bell phase on $AB$, interpolating between $|\Phi_+\rangle_{AB}|0\rangle_C$ ($p = 0$) and a state mapped by a Hadamard gate on $C$ to $|\mathrm{GHZ}\rangle = (|000\rangle + |111\rangle)/\sqrt{2}$ ($p = 1/2$). In the second form, $A$ and $B$ share an unbiased bit whose records at $C$ overlap by $1 - 2p$. Write $\psi = |\psi\rangle\langle\psi|$, $S(Y)_\rho = -\mathrm{Tr}(\rho_Y\log\rho_Y)$ in base-$2$ logarithms ($\ln$ natural, omitting subscripts when clear), and $h_2(x) = -x\log x - (1-x)\log(1-x)$. Tracing out $C$ leaves $\omega_p = (1-p)\Phi_+ + p\Phi_-$, giving cut entropies $(S(A), S(B), S(C)) = (1, 1, h_2(p))$ and mutual information $I(A:C) = h_2(p)$ \cite{Horodecki2009RMP}. Hence $h_2(p)$ GHZ states and $1 - h_2(p)$ Bell pairs on $AB$ match every cut entropy and every pairwise regularized separable or PPT relative entropy $(1 - h_2(p), 0, 0)$ across $(AB, AC, BC)$ \cite{Linden2005QIP,Groisman2005PRA,Horodecki1999PRA,Rains1999PRA,ChenYang2002}. Yet measuring $C$ in $|\pm\rangle = (|0\rangle \pm |1\rangle)/\sqrt{2}$ yields $1 - c(p)$ bits of classical mutual information with the computational bit at $A$, where $c(p) := h_2(1/2 - \sqrt{p(1-p)})$. This attains the maximum single-copy correlation from measuring $C$, yet stays strictly below $h_2(p)$ \cite{Smolin2005PRA,Henderson2001JPA,Koashi2004PRA,Wootters1998PRL}. Ruling out collective two-way protocols requires a multi-copy test.

To test finite resource lists, consider $\mathcal{G} = \{|g_1\rangle, \dots, |g_M\rangle\}$ of $M$ fixed finite-dimensional tripartite pure states. Just as bipartite states adjust their Bell-pair rate to match their entanglement entropy, each pure target $|\psi\rangle$ may use its own nonnegative rate vector $(r_1, \dots, r_M)$, with $r_i = 0$ when $|g_i\rangle$ is unused. We say $\mathcal{G}$ reversibly generates $|\psi\rangle$ at these target-dependent rates if deterministic asymptotic LOCC converts $r_i n + o(n)$ copies of each $|g_i\rangle$ into $n$ copies of $|\psi\rangle$ with vanishing joint trace-distance error $T_n \to 0$, and recovers the supply at matching limiting rates along independent diverging block lengths. Closure conventions encompassing Ref.~\cite{Bennett2000PRA} appear in Supplemental Material (SM)~\cite{OurSM}, Sec.~S1 \cite{Chitambar2014CMP}.

\begin{theorem}
\label{thm:main}
Under asymptotic LOCC with target-dependent nonnegative rates, any finite set $\mathcal{G}$ of $M$ tripartite pure states of arbitrary finite local dimensions reversibly generates at most $M$ distinct states $|\chi_p\rangle$ from Eq.~\eqref{eq:qubit_witness}. This sharp bound persists whenever each conversion direction admits a diverging subsequence with joint trace-distance error bounded strictly below $1$ ($\liminf_n T_n < 1$) at matching limiting rates.
\end{theorem}

Theorem~\ref{thm:main} settles the finite-MREGS question quantitatively. Storing any $M$ targets attains the bound, whereas adding one more distinct target is impossible independently of the finite local dimensions chosen for $\mathcal{G}$. Invertible local filters on $C$ map $|c_\pm(p)\rangle$ to $|0\rangle$ and $|1\rangle$, placing every $|\chi_p\rangle$ in the GHZ SLOCC class \cite{Dur2000PRA}, while intervals near $p = 1/2$ stay arbitrarily close (up to a Hadamard gate on $C$) to $|\mathrm{GHZ}\rangle$ with all single-party entropies near $1$ bit. When each target uses a fixed finite resource subset, covering any interval demands an uncountable continuum of generators (SM~\cite{OurSM}, Sec.~S4). The proof unfolds in three stages below. First, linear dependence among $M + 1$ rate vectors yields two distinct target combinations demanding identical supplies. Second, our profile exchanges each target for its supply inside arbitrary blocks without generator additivity, equating both profiles even at fixed error below $1$. Third, solving this profile for $\omega_{p_j}$ reveals distinct decay scales for distinct $p_j$, proving linear independence.

{\it Budgeted profiles and balance}---To implement this exchange, we need an asymptotic invariant on $\psi_{AB}$ immune to classical feedback from $C$. Entanglement of formation $E_F$ and asymptotic dilution cost $E_C$ \cite{Hayden2001JPA,Buscemi2011PRL} fail here due to locking \cite{Horodecki2005PRL}, where random dephasing drops them while one bit restores them. Instead, we ask how closely $A$ and $B$ can reproduce $\rho_{AB}^{\otimes n}$ using at most $t$ ebits per copy. For integer $K \ge 1$, let $\mathcal{C}_K$ be the bipartite states of Schmidt number at most $K$, the convex hull of pure states with Schmidt rank at most $K$, preparable by LOCC from a rank-$K$ maximally entangled state ($\log K$ ebits) \cite{Terhal2000PRA,Nielsen1999PRL}. Its relative-entropy distance $E_K(\rho) := \inf_{\sigma \in \mathcal{C}_K} D(\rho \| \sigma)$, with $D(\rho \| \sigma) = \mathrm{Tr}[\rho(\log\rho - \log\sigma)]$ finite when $\operatorname{supp}(\rho) \subseteq \operatorname{supp}(\sigma)$, measures residual entanglement beyond budget $K$ (supplying no extra entanglement) and reduces at $K = 1$ to relative entropy of entanglement $E_R$ \cite{Vedral1997PRL,Vedral1998PRA}.

With $K_n(t) = \lfloor 2^{nt}\rfloor$, tensor subadditivity guarantees the asymptotic profile $e_\rho(t) := \lim_{n\to\infty} n^{-1} E_{K_n(t)}(\rho^{\otimes n})$, while block sharing and Schmidt-rank partitioning make it nonincreasing, convex, and $1$-Lipschitz. It drops from the regularized separable distance $E_R^\infty(\rho)$ to zero at $t_0(\rho) := \inf\{t \ge 0 : e_\rho(t) = 0\}$, obeying $E_R^\infty(\rho) \le t_0(\rho) \le E_C(\rho) \le E_F(\rho)$ (SM~\cite{OurSM}, Secs.~S2 and S4). To compare entire curves below $t_0(\rho)$, we encode their supporting lines of slope $-s$ ($0 < s < 1$) via $B_s(\rho) := \min_{K \ge 1}\{E_K(\rho) + s\log K\}$ and its Legendre intercept
\begin{equation}
b_\rho(s) := \inf_{t \ge 0}\bigl\{e_\rho(t) + st\bigr\} = \lim_{n\to\infty} \frac{1}{n} B_s(\rho^{\otimes n}),
\label{eq:legendre_def}
\end{equation}
which reconstructs the full curve via $e_\rho(t) = \sup_{0<s<1}[b_\rho(s) - st]$ (SM~\cite{OurSM}, Sec.~S4).

To bound how LOCC can increase this marginal profile, we instantiate the locally invariant balance of Refs.~\cite{Linden2005QIP,Acin2003QIC} at every budget $K \ge 1$ on pure tripartite states,
\begin{equation}
\begin{split}
F_K(\psi) :={}& S(C)_\psi + E_K(\psi_{AB}) \\
={}& \inf_{\sigma \in \mathcal{C}_K,\,\sigma > 0} \bigl[-\mathrm{Tr}(\psi_{AB}\log\sigma)\bigr].
\end{split}
\label{eq:FK_def}
\end{equation}
Operations at $A$ or $B$ preserve $\mathcal{C}_K$ and lower $F_K$ on average by data processing \cite{Lieb1973JMP,Lindblad1975CMP} and concavity of $S$. At $C$, purity $S(C)_\psi = S(AB)_\psi$ cancels $-S(AB)_\psi$ in $D$, making Eq.~\eqref{eq:FK_def} concave in $\psi_{AB}$; feedback from $C$ thus raises $E_K$ by at most the entropy lost at $C$ (SM~\cite{OurSM}, Sec.~S3).

Uniform continuity \cite{Donald1987MPCPS,SynakRadtke2006JPA,Winter2016CMP} extends Eq.~\eqref{eq:FK_def} to vanishing errors (SM~\cite{OurSM}, Sec.~S3), while fixed errors below $1$ lift $F_K$ to hypothesis testing against the separable-channel-invariant set $\mathcal{T}_K := \operatorname{conv}\{\sigma_{AB} \otimes \tau_C : \sigma_{AB} \in \mathcal{C}_K\}$. Spectral grouping bounds the distance of $n$-copy pure blocks to $\mathcal{T}_K$ within $O(\log n)$ of $F_K$ uniformly in $K$ (SM~\cite{OurSM}, Sec.~S6, where $K = 1$ also saturates Ref.~\cite{PlenioVedral2001JPA}). By the generalized quantum Stein lemma \cite{HayashiYamasaki2025,Lami2025IEEE}, whose tensor-stable form \cite{HayashiYamasaki2025} applies directly to $\mathcal{T}_{K_n(t)}$, $S(C)_\psi + e_{\psi_{AB}}(t)$ is the testing exponent for every tolerance in $(0, 1)$. Pulling an output test back through any separable channel (including LOCC) mapping $n$ copies of $|\varphi\rangle$ to $rn + o(n)$ copies of $|\psi\rangle$ ($r > 0$) at error $\delta < 1$ keeps rejection below $1$ without raising acceptance on $\mathcal{T}_{K_n(t)}$, giving
\begin{equation}
r\bigl[S(C)_\psi + e_{\psi_{AB}}(t/r)\bigr] \le S(C)_\varphi + e_{\varphi_{AB}}(t)
\label{eq:general_rate}
\end{equation}
for all $t \ge 0$ (and cyclic permutations), which extends to multi-species blocks and forces joint error to $1$ upon any strict violation (SM~\cite{OurSM}, Sec.~S6).

Equation~\eqref{eq:general_rate} caps how much marginal entanglement can \emph{increase}, yet simultaneous distillation also requires limiting how much it can \emph{decrease}. In quantum state redistribution \cite{DevetakYard2008PRL,YardDevetak2009IEEE}, sending $E$ to $B$ in $\rho_{ABE}$ uses $\frac{1}{2}I(A:E|B)$ qubits per copy, where $I(A:E|B) = S(AB) + S(BE) - S(B) - S(ABE)$. Since each qubit raises $E_K$ by at most $2$ bits uniformly in $K$, this proves $e_{\rho_{A:BE}}(t) - e_{\rho_{A:B}}(t) \le I(A:E|B)_\rho$ for all $t \ge 0$ \cite{BrandaoChristandlYard2011CMP,BertaTomamichel2024CMP}. Applied to a coherent measurement dilation at $A$ or $B$, it shows that $S(A)_\psi + S(B)_\psi - e_{\psi_{AB}}(t)$ is nonincreasing on average under pure-state LOCC \cite{Ishihara2026Preprint}. For pure product blocks under separable channels, pushing an input Stein test forward through each product Kraus operator and truncating local singular values below the output typical dimension lifts this lower bound to any fixed error below $1$ (SM~\cite{OurSM}, Sec.~S6). Writing $\Delta_Y := S(Y)_\varphi - r S(Y)_\psi$ unites both constraints into the fixed-error two-sided balance law
\begin{equation}
-\Delta_A - \Delta_B \le r\, e_{\psi_{AB}}(t/r) - e_{\varphi_{AB}}(t) \le \Delta_C,
\label{eq:two_sided}
\end{equation}
complementing merging and combing bounds \cite{Streltsov2020PRL}. Both sides hold for pure states under separable channels whenever $\liminf_n T_n < 1$, so even a \emph{unidirectional} conversion conserving all cut entropies ($\Delta_A = \Delta_B = \Delta_C = 0$) preserves $e_{\varphi_{AB}}(t) = r\,e_{\psi_{AB}}(t/r)$.

{\it Matrix-norm solution and proofs}---To apply Eqs.~\eqref{eq:general_rate} and \eqref{eq:two_sided} to our witness family, we must evaluate $e_{\omega_p}(t)$. Because a rank-$K$ pure state can superpose coherently across all $2^n$ Bell-phase strings, string-by-string bounds lose their shared rank constraint. On any maximally correlated state $\rho_{AB} = \sum_{i,j=1}^d a_{ij}|ii\rangle\langle jj|$, matrix norms capture this constraint directly. Any $n$-copy rank-$K$ unit vector $|w\rangle$ has a coefficient matrix $C_w$ of Frobenius norm $1$ and rank at most $K$, so its diagonal obeys $\sum_J |(C_w)_{JJ}|^2 \le 1$ and, by trace-norm bounds, $\sum_J |(C_w)_{JJ}| \le \sqrt{K}$. Interpolating yields an $\ell^\nu$ norm at most $K^{1/\nu - 1/2}$ ($\nu \in [1, 2]$). Since induced $\ell^\nu \to \ell^2$ norms factorize, $\|X^{\otimes n}\|_{\nu\to 2} = \|X\|_{\nu\to 2}^n$ \cite{Bhattiprolu2023SICOMP}, product weights on $\mathcal{C}_K$ obey a single-copy norm bound times $K^{2/\nu - 1}$. Pairing exponential weights with the convex-roof dual of $E_F$ proves Theorem~\ref{thm:mc} (SM~\cite{OurSM}, Sec.~S4).

\begin{theorem}
\label{thm:mc}
For every finite-dimensional maximally correlated bipartite state $\rho_{AB} = \sum_{i,j=1}^d a_{ij}|ii\rangle\langle jj|$,
\begin{equation}
t_0(\rho_{AB}) = E_C(\rho_{AB}) = E_F(\rho_{AB}),
\label{eq:mc_exact}
\end{equation}
and for every fixed $0 \le t < E_F(\rho_{AB})$, the trace distance from $\rho_{AB}^{\otimes n}$ to $\mathcal{C}_{\lfloor 2^{nt}\rfloor}$ converges to $1$ exponentially in block length $n$.
\end{theorem}

Theorem~\ref{thm:mc} strengthens $E_C = E_F$ \cite{Vidal2002PRL,Winter2016PRL} and pairs with known distillation converses \cite{Petz1986RMP,OgawaNagaoka2000IEEE,Devetak2005PRSA,Fang2019IEEE} to prove exponential strong-converse irreversibility whenever $E_F(\rho_{AB}) > S(\rho_A) - S(\rho_{AB})$. For $\omega_p$, the support contains $|00\rangle$, so support-projector formation bounds \cite{Kondra2026Preprint} vanish, yet Theorem~\ref{thm:mc} proves exponential separation across $(0, 1/2)$ and fixes $t_0(\omega_p) = E_F(\omega_p) = c(p)$ \cite{Wootters1998PRL}.

This single scalar threshold $t_0(\omega_p)$, however, cannot separate $M + 1$ linearly dependent target combinations in Theorem~\ref{thm:main} or bound conversion rates at budgets $t < c(p)$. To unlock both the counting proof and exact rate bounds, we specialize the same $\ell^\nu \to \ell^2$ norm method to $\omega_p$ by weighting $|\Phi_\pm\rangle$ asymmetrically at $\nu = 2/(1 + s)$, lower-bounding $b_p(s) := b_{\omega_p}(s)$. Its norm maximizer reproduces the target Bell-phase law after weighting while concentrating before weighting on $2^{nh_2(q)}$ typical computational strings. Truncating to those strings bounds Schmidt rank, tensorization preserves the weighted law, and paired bit-flip dephasing builds a matching reference in $\mathcal{C}_{K_n(t)}$. Combining both bounds yields Theorem~\ref{thm:exact_profile} (proved in SM~\cite{OurSM}, Sec.~S4), fixing the full profile, product additivity, and the $s \uparrow 1$ decay scales.

\begin{theorem}
\label{thm:exact_profile}
For every $0 < p < 1/2$ and $0 < t < c(p)$, with $q = h_2^{-1}(t) \in (0, 1/2)$ and $z = 2q/[1 - 2p + \sqrt{(1 - 2p)^2 - 4q(1-q)}]$, the asymptotic profile of $\omega_p$ is
\begin{equation}
\begin{split}
e_{\omega_p}(t) ={}& 1 - h_2(p) + t - 2(1-p)\log(1+z) \\
&- 2p\log(1-z) + 2q\log z,
\end{split}
\label{eq:exact_profile}
\end{equation}
with $e_{\omega_p}(0) = 1 - h_2(p)$ and $e_{\omega_p}(t) = 0$ for $t \ge c(p)$. Moreover, for any fixed finite list $\{p_j\}_{j=1}^J$ with $m_j/n \to u_j \ge 0$, $n^{-1} B_s(\bigotimes_{j=1}^J \omega_{p_j}^{\otimes m_j})$ converges to $\sum_{j=1}^J u_j b_{p_j}(s)$, and $1 - h_2(p) - b_p(s) \sim [(1-s)/\ln 2](1 - 2p)^{2/(1-s)}$ as $s \uparrow 1$.
\end{theorem}

\begin{proof}[Proof of Theorem~\ref{thm:main}]
Suppose $\mathcal{G}$ reversibly generates $M + 1$ distinct $|\chi_{p_j}\rangle$ ($0 < p_1 < \dots < p_{M+1} < 1/2$) at rate vectors $\mathbf{r}_j \in \mathbb{R}_+^M$, with $\liminf_n T_n < 1$ in each direction. Linear dependence yields distinct nonnegative target combinations $\mathbf{u}, \mathbf{v}$ demanding identical supplies $\sum_j u_j \mathbf{r}_j = \sum_j v_j \mathbf{r}_j$. Over the labeled tuple of all $2M + 1$ species, let $\bar{b}_s(\mathbf{x})$ be the regularized limit of $n^{-1} B_s$ at proportions $\mathbf{x} \ge 0$, with $\mathbf{e}_j$ selecting $|\chi_{p_j}\rangle$. Appending untouched tensor factors (spectators) preserves joint trace distance. Applying the multi-species form of Eq.~\eqref{eq:general_rate} in both directions, taking the Legendre infimum over $t$, and canceling conserved $C$ entropies (fixed at large $t$) gives $\bar{b}_s(\mathbf{x} + \gamma\mathbf{e}_j) = \bar{b}_s(\mathbf{x} + \gamma\mathbf{r}_j)$ for $\gamma \ge 0$ by homogeneity, without generator additivity \cite{Shor2004CMP,Hastings2009NP} (SM~\cite{OurSM}, Secs.~S4 and S6). Replacing each witness by its supply equates $\bar{b}_s(\sum_j u_j \mathbf{e}_j) = \bar{b}_s(\sum_j v_j \mathbf{e}_j)$, so Theorem~\ref{thm:exact_profile} yields $\sum_j (u_j - v_j) b_{p_j}(s) = 0$. Subtracting the $s \uparrow 1$ limit leaves $\sum_j (u_j - v_j)[1 - h_2(p_j) - b_{p_j}(s)] = 0$, whose terms decay exponentially as $(1 - 2p_j)^{2/(1-s)}$ with strictly decreasing bases. Dividing successively by the slowest-decaying factor forces $\mathbf{u} = \mathbf{v}$, a contradiction.
\end{proof}

Without recovery, can $M$ pure resources prepare $M + 1$ distinct $|\chi_{p_j}\rangle$ one way if small cut-entropy losses are allowed? Equation~\eqref{eq:two_sided} rules this out quantitatively. For one-way preparation under separable channels with $\liminf_n T_n < 1$, let $L_j := \sum_{Y=A,B,C}[\sum_i r_{j,i} S(Y)_{g_i} - S(Y)_{\chi_{p_j}}] \ge 0$ be the cut entropy wasted per copy on target $j$. Since $S(C)$ is no longer conserved, we keep it in the tripartite intercept $\widetilde{b}_s(\mathbf{x}) := \sum_\ell x_\ell S(C)_{\psi_\ell} + \bar{b}_s(\mathbf{x})$, which equals $h_2(p_j) + b_{p_j}(s)$ on $|\chi_{p_j}\rangle$. By Eq.~\eqref{eq:two_sided}, replacing target $j$ by its supply shifts $\widetilde{b}_s$ by at most $L_j$, so any unit-norm dependence $\sum_j \alpha_j \mathbf{r}_j = 0$ ($\sum_j |\alpha_j| = 1$) gives $\max_j L_j \ge |\sum_j \alpha_j [h_2(p_j) + b_{p_j}(s)]|$ for all $s \in [0, 1]$. Theorem~\ref{thm:exact_profile} thus forces a target-dependent minimum waste $\max_j L_j \ge L_{\min}(p_1, \dots, p_{M+1}) > 0$ (e.g., $L_{\min} > 0.0154$ bits/copy for $M = 2$ and $p = 0.01, 0.1, 0.4$; SM~\cite{OurSM}, Sec.~S6). Lossless one-way preparation ($L_j = 0$) reaches at most $M$ distinct witnesses.

\begin{figure}[t]
\centering
\includegraphics[width=0.95\columnwidth]{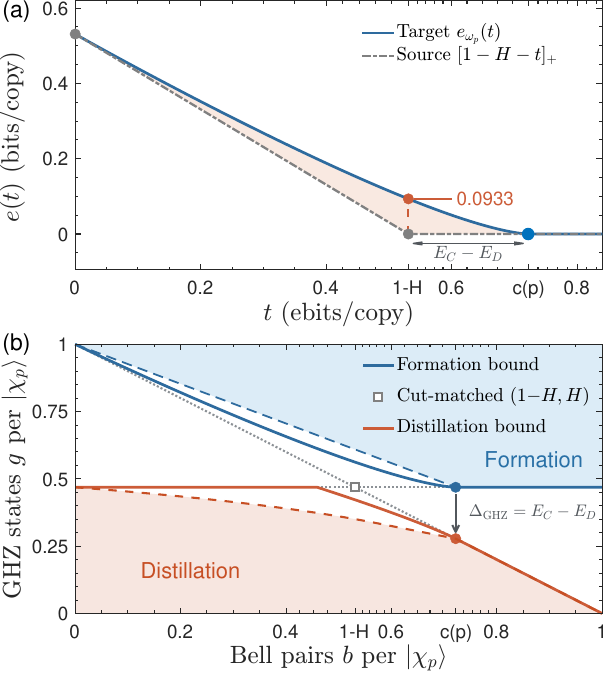}
\caption{Profile separation and bidirectional GHZ-and-Bell conversion-rate diagram at $p = 0.1$ ($H = h_2(p) \approx 0.469$, $c(p) \approx 0.722$). (a) Exact target profile $e_{\omega_p}(t)$ from Eq.~\eqref{eq:exact_profile} (solid blue) versus the cut-matched source $[1 - H - t]_+$ (dash-dotted gray; shading marks the profile separation). Both start at $E_R^\infty = 1 - H$, while their thresholds separate by $E_C - E_D$ (horizontal arrow) with vertical gap $0.0933$ bits/copy at $t = 1 - H$ (dashed orange). (b) Conversion rates between $|\chi_p\rangle$ and $g\,\mathrm{GHZ} + b\,\Phi_{AB}$, with dotted cut-entropy lines meeting at $(1 - H, H)$ (square). Solid curves give outer bounds for formation (blue) and distillation (orange), enclosing a white forbidden corridor; dashed curves bound shaded achievable regions (time sharing for formation; filtering convex hull for distillation), leaving narrow undecided slivers. Both bounds meet tightly at $(c(p), H)$ and $(c(p), 1 - c(p))$, fixing $\Delta_{\mathrm{GHZ}} = E_C - E_D$ (vertical arrow).}
\label{fig:profiles_phase}
\end{figure}

{\it Conversion boundaries and $N$-party extension}---Beyond resource counting, Eqs.~\eqref{eq:general_rate}, \eqref{eq:two_sided}, and \eqref{eq:exact_profile} map irreversible conversions wherever scalar tests agree. Writing $H := h_2(p)$, Fig.~\ref{fig:profiles_phase}(a) contrasts $|\chi_p\rangle$ with the cut-matched supply $H\,\mathrm{GHZ} + (1 - H)\,\Phi_{AB}$ at $p = 0.1$. Both start at $E_R^\infty = 1 - H \approx 0.531$, leaving zero-budget relative entropy blind to any gap. Since GHZ has a separable $AB$ marginal, the source profile $[1 - H - t]_+ := \max\{1 - H - t, 0\}$ hits zero at $t = 1 - H$, whereas $e_{\omega_p}(t)$ keeps a $0.0933$ bits/copy gap and vanishes only at $t = c(p) \approx 0.722$. Since $E_D(\omega_p) = 1 - H$ \cite{Bennett1996PRA_Mixed,Rains1999PRA} and $E_C(\omega_p) = c(p)$ by Theorem~\ref{thm:mc}, this threshold shift equals the mixed-state irreversibility gap $E_C(\omega_p) - E_D(\omega_p) = H + c(p) - 1 \approx 0.191$.

Figure~\ref{fig:profiles_phase}(b) translates this gap into the conversion-rate diagram between $|\chi_p\rangle$ and $g\,\mathrm{GHZ} + b\,\Phi_{AB}$ per copy. In formation ($g\,\mathrm{GHZ} + b\,\Phi_{AB} \to |\chi_p\rangle$), Eq.~\eqref{eq:general_rate} at $t = b$ forces $g \ge H + e_{\omega_p}(b)$ even at fixed error below $1$, requiring $b \ge c(p)$ along $g = H$. Conversely, diluting $c(p)$ Bell pairs into $\sqrt{1-p}|\Phi_+\rangle + \sqrt{p}|\Phi_-\rangle$ on $AB$ and using $H$ GHZ states to write random phase parities coherently into $C$ via controlled bit flips attains $(c(p), H)$ \cite{Bennett1996PRA_Conc,Bennett1996PRA_Mixed} (SM~\cite{OurSM}, Sec.~S6). Time sharing with deterministic single-GHZ preparation at $(0, 1)$ \cite{Turgut2010PRA} fills the shaded blue region above the dashed blue line.

In simultaneous distillation ($|\chi_p\rangle \to g\,\mathrm{GHZ} + b\,\Phi_{AB}$), Eq.~\eqref{eq:two_sided} at $t = b$ gives $e_{\omega_p}(b) \le 2(1 - g - b)$, confining $(b, g)$ on or below $g = \min\{H, 1 - b - e_{\omega_p}(b)/2\}$ even at fixed error below $1$. Along $g + b = 1$, this forces $b \ge c(p)$ and $g \le 1 - c(p)$. Smolin, Verstraete, and Winter \cite{Smolin2005PRA} attained $(c(p), 1 - c(p))$ and proved its optimality under one-way broadcast from $C$; Eq.~\eqref{eq:two_sided} proves it stays optimal under unrestricted LOCC along $g + b = 1$, and converting GHZ states into $AB$ Bell pairs spans the diagonal to $(1, 0)$. For $0 \le b \le 1 - 2p$, a local filter on $C$ extracts an $AB$ Bell pair with probability $b$ while steering the remaining fraction $1 - b$ into $|\chi_{p'}\rangle$ ($p' = p/(1 - b)$), giving $g_{\mathrm{filt}}(b) = (1 - b)h_2(p')$. Whenever $\log(1 - p) > -[H + c(p) - 1]/c(p)$ ($p \lesssim 0.312$, including $p = 0.1$), its convex hull with $(c(p), 1 - c(p))$ strictly improves time sharing, giving the dashed orange curve in Fig.~\ref{fig:profiles_phase}(b) (SM~\cite{OurSM}, Sec.~S6).

Both constrained extremal rates are thus exact under unrestricted LOCC, giving $b_{\min}^{\,g = H} = c(p)$ and $g_{\max}^{\,g + b = 1} = 1 - c(p)$. Two consequences follow directly from Fig.~\ref{fig:profiles_phase}(b). First, at $b = 1 - H$ ($p = 0.1$), formation requires $g \ge 0.5623$ whereas simultaneous distillation yields $g \le 0.4223$, isolating $H = 0.4690$ inside the forbidden corridor and proving bidirectional incomparability across $0 < p < 1/2$ \cite{Linden2005QIP,Groisman2005PRA}. Second, running the cycle from $(c(p), H)$ down to $(c(p), 1 - c(p))$ preserves all $c(p)$ Bell pairs while losing a net GHZ rate $\Delta_{\mathrm{GHZ}} = H + c(p) - 1 = E_C(\omega_p) - E_D(\omega_p)$, matching Fig.~\ref{fig:profiles_phase}(a). Together with a coherent ensemble-preparation protocol attaining $(b, g) = (E_C(\rho_{AB}), S(\rho_{AB}))$ for any finite-dimensional purification \cite{Uhlmann1976}, Theorem~\ref{thm:mc} extends both exact corners and $\Delta_{\mathrm{GHZ}} = E_C(\rho_{AB}) - E_D(\rho_{AB})$ to all maximally correlated purifications (SM~\cite{OurSM}, Sec.~S6).

For proportional conversion using cut-matched units $(1 - H, H)$, intersecting the dashed and solid boundaries in Fig.~\ref{fig:profiles_phase}(b) brackets the optimal formation rate $r_{\mathrm{form}}^{\mathrm{opt}}$ (targets per source unit) by
\begin{equation}
H + \frac{(1 - H)^2}{c(p)} \le r_{\mathrm{form}}^{\mathrm{opt}} \le r_{\max},
\label{eq:rate_bracket}
\end{equation}
where $r_{\max}$ solves $r[H + e_{\omega_p}((1 - H)/r)] = H$ and squared fidelity decays exponentially above $r_{\max}$ on the unassisted source (SM~\cite{OurSM}, Sec.~S6). At $p = 0.1$, conservative rounding gives $0.85956 \le r_{\mathrm{form}}^{\mathrm{opt}} \le 0.89602$, while single-qubit filtering and Eq.~\eqref{eq:two_sided} bracket proportional distillation by $0.81320 \le r_{\mathrm{dist}}^{\mathrm{opt}} \le 0.94301$, with unit-rate exponential fidelity decay certified in both directions (SM~\cite{OurSM}, Sec.~S6).

Having characterized three-qubit conversions, we extend Theorem~\ref{thm:main} to $N \ge 3$ separated laboratories $A_1, \dots, A_N$ using genuinely $N$-partite entangled states rather than product ancillas. Instead of storing the bit record of Eq.~\eqref{eq:qubit_witness} in a single qubit, we distribute it coherently across all remaining $N - 2$ qubits $A_3, \dots, A_N$ by assigning each an identical state $|c_\pm(q_N)\rangle$. Grouping $C = A_3 \cdots A_N$ yields collective record states $|u_\pm\rangle_C := |c_\pm(q_N)\rangle^{\otimes(N-2)}$ of overlap $\langle u_- | u_+ \rangle = (1 - 2q_N)^{N-2}$. For each $p \in (0, 1/2)$, choosing the unique $q_N \in (0, 1/2)$ solving $(1 - 2q_N)^{N-2} = 1 - 2p$ matches the three-qubit overlap identically. The resulting $N$-qubit state $|\tilde{\chi}_{q_N}^{(N)}\rangle := (|00\rangle_{A_1 A_2}|u_+\rangle_C + |11\rangle_{A_1 A_2}|u_-\rangle_C)/\sqrt{2}$ thus inherits the tripartite structure of $|\chi_p\rangle$ across $A_1$, $A_2$, and $C$, leading directly to Corollary~\ref{cor:N_qubit}. 

\begin{corollary}
\label{cor:N_qubit}
For every fixed $N \ge 3$, the sharp at-most-$M$ count and fixed-error criterion of Theorem~\ref{thm:main} hold for $\{|\tilde{\chi}_{q_N}^{(N)}\rangle\}$ in the $N$-qubit GHZ class under $N$-party LOCC, arbitrarily close to $|\mathrm{GHZ}_N\rangle$ up to fixed local Hadamard gates on $A_3, \dots, A_N$.
\end{corollary}

\begin{proof}
Grouping $A = A_1$, $B = A_2$, and $C = A_3 \cdots A_N$ enlarges LOCC. Equal overlaps yield a local isometry on $C$ mapping $|\chi_p\rangle$ to $|\tilde{\chi}_{q_N}^{(N)}\rangle$ and a trace-preserving left inverse mapping it back, transferring Theorem~\ref{thm:main}. Separate invertible local filters on $A_3, \dots, A_N$ certify GHZ-class membership, with $S(A_1) = S(A_2) = 1$, $S(A_j) = h_2(q_N) \to 1$ ($j \ge 3$), and local-Hadamard overlap tending to $1$ as $p \to 1/2$ (SM~\cite{OurSM}, Sec.~S4).
\end{proof}

{\it Discussion}---Our counting law and stability bound resolve the finite-MREGS question of Bennett \textit{et al.} \cite{Bennett2000PRA}. Arbitrary finite local dimensions cannot compress this three-qubit family onto fewer resources without incurring the target-dependent cut-entropy loss $L_{\min} > 0$, and the fixed-error reversible count extends via $\mathcal{T}_K$ to mixed generators under separable channels (SM~\cite{OurSM}, Sec.~S6). The same framework delineates operational relaxations. The fixed-error count survives independent sublinear-entropy assistance and classically routed sublinear quantum communication \cite{Bennett1993PRL,Thapliyal2003PRA}, while the vanishing-error count survives arbitrarily large finite catalysts returned with an unchanged marginal \cite{Jonathan1999PRL,vanDam2003PRA,Ganardi2024PRL,Ao2026Marginal}. In contrast, fixed positive error $\delta$ with exact marginal catalyst return and output correlations \cite{Masajada2026Preprint} lets one GHZ state reversibly cover $h_2(p) \ge (1 - \delta)^2$, with optimal tolerance $\delta_{\min}(p) = 1 - \sqrt{h_2(p)}$ (SM~\cite{OurSM}, Secs.~S5 and S6).

These findings open three concrete directions for multipartite entanglement theory. First, because one GHZ-class family supports linearly independent asymptotic profiles, classification must move past finite bases toward functional invariants and protocols whose active species grow with block length. Second, grouping any network into three laboratories turns Eq.~\eqref{eq:two_sided} into a fixed-error tool for bounding formation and distillation rates where cut entropies agree, while spectator substitution isolates additive target invariants without global additivity \cite{Vrana2022IEEE}. Third, closing the narrow undecided slivers in Fig.~\ref{fig:profiles_phase}(b) with joint protocols and testing whether $t_0(\rho) = E_C(\rho)$ holds universally or separates when $E_F$ is nonadditive set sharp benchmarks for conversion theory.

\begin{acknowledgments}
This work was supported by the Shanghai Science and Technology Project (No.~24LZ1401600).
\end{acknowledgments}

\nocite{Fuchs1999IEEE,DAriano2004JOB,Renes2004JMP,Hoeffding1963JASA,Audenaert2007JPA,Fekete1923MZ,Hughston1993PLA,Yue2019JMP,Bonami1970AIF,ODonnell2014Book,Polyanskiy2019JFA,Kirshner2021IEEE,Zhu2010NJP}
\bibliography{Refs}

\end{document}


\title{Supplemental Material for ``No Finite Reversible Entanglement-Generating Set for Three-Qubit Pure States''}

\author{Jinfu Gu}
\affiliation{School of Physics Science and Engineering, Tongji University, Shanghai 200092, China}

\author{Chenxu Wang}
\affiliation{School of Physics Science and Engineering, Tongji University, Shanghai 200092, China}

\author{Xingze Qiu}
\email{xingze@tongji.edu.cn}
\affiliation{School of Physics Science and Engineering, Tongji University, Shanghai 200092, China}

\date{\today}

\maketitle

This Supplemental Material provides the operational definitions, complete derivations, and auxiliary analyses supporting the Main Text. Equation, theorem, corollary, and figure numbers without the prefix S refer to the Main Text. Throughout, von Neumann entropies and quantum relative entropies are measured in bits using base-$2$ logarithms ($\log$), while $\ln$ denotes the natural logarithm with $0\log 0 = 0$. State subscripts on entropies are omitted whenever the state is unambiguous.

The six sections follow the logical progression of the Main Text. Section~\ref{sec:S1} defines deterministic reversible asymptotic LOCC conversion at target-dependent nonnegative rates under vanishing-error and fixed-error criteria, connects joint trace distance with fidelity-based yield conventions, and establishes pure-branch Kraus refinement. Section~\ref{sec:S2} proves that every tripartite pure state with positive mutual information $I(A:C)$ admits a correlation-detecting measurement on $C$, and gives a direct Schmidt-dephasing proof of $t_0(\rho) \le E_F(\rho)$. Section~\ref{sec:S3} proves average LOCC monotonicity of the budgeted balance $F_K$ in Eq.~(3), derives $K$-independent uniform continuity, and establishes cut conservation, formation-loss floors, and vanishing-error conversion rates. Section~\ref{sec:S4} develops the asymptotic profile $e_\rho(t)$ and its Legendre dual Eq.~(2), proves Theorem~2 and strong-converse thresholds for maximally correlated states via tensorized matrix norms, and solves the exact binary Bell-mixture profile in Theorem~3. It then completes the vanishing-error counting proof of Theorem~1, analyzes the scalar threshold ratio in Fig.~\ref{fig:S1_ratio} alongside independent alternative proofs, and proves Corollary~1. Section~\ref{sec:S5} extends the vanishing-error counting law to independent consumable sublinear assistance, classically routed sublinear quantum communication, and returned catalysts with vanishing primary error. Section~\ref{sec:S6} derives the complementary profile balance via quantum state redistribution, proves the exact GHZ-and-Bell extremal rates, general coherent ensemble preparation, single-qubit filtering distillation, Eq.~(8), and elementary bidirectional unit-rate exponential converses. It then establishes the regularized full-separability identity, lifts both sides of Eq.~(5) to fixed errors below $1$ under separable channels, and proves the quantitative unidirectional compression bound $L_{\min} > 0$. It concludes by extending Theorem~1 to mixed generators, determining the exact correlated-catalyst error threshold $\delta_{\min}(p) = 1 - \sqrt{h_2(p)}$, and recording a shorter counting proof without the exact profile. Table~\ref{tab:S_notation} summarizes the principal notation used across both documents.

\begin{table}[h]
\centering
\caption{Summary of principal symbols used in the Main Text and Supplemental Material.}
\label{tab:S_notation}
\begin{ruledtabular}
\begin{tabular}{ll}
Symbol & Meaning \\
\hline
$\operatorname{SR}(|\phi\rangle),\; \operatorname{SN}(\rho)$ & Pure-state Schmidt rank and mixed-state Schmidt number \\
$\mathcal{C}_K,\; \mathcal{T}_K,\; \mathcal{S}_K$ & Bipartite Schmidt-number set, tripartite LOCC-invariant set, and fixed-marginal set \\
$E_K(\rho),\; E_{\mathcal{T}_K}(\omega)$ & Relative-entropy distances to $\mathcal{C}_K$ and $\mathcal{T}_K$ \\
$F_K(\psi),\; G_K(\omega)$ & Pure-state budgeted balance Eq.~(3) and convex mixed-output extension \\
$e_\rho(t),\; t_0(\rho)$ & Regularized marginal profile at $K_n(t) = \lfloor 2^{nt}\rfloor$ and its first zero \\
$B_s(\rho),\; b_\rho(s)$ & Finite-block supporting-line functional and single-species Legendre intercept Eq.~(2) \\
$\bar{b}_s(\mathbf{x}),\; \widetilde{b}_s(\mathbf{x})$ & Multi-species marginal and full tripartite regularized intercepts \\
$\mathcal{E}_\rho(t),\; \mathcal{E}(\mathbf{x}, t)$ & Single-species and multi-species hypothesis-testing exponents against $\mathcal{T}_{K_n(t)}$ \\
$C_w,\; \mathbf{d},\; \|X\|_{\nu\to 2}$ & Coefficient matrix of $|w\rangle$, diagonal amplitude vector, and induced $\ell^\nu \to \ell^2$ norm \\
$H,\; a_0,\; c(p),\; \xi$ & $h_2(p)$, $1 - h_2(p)$, $h_2(1/2 - \sqrt{p(1-p)})$, and overlap $1 - 2p$ \\
$L_j,\; L_{\min}$ & Total excess cut entropy on target $j$ and target-dependent compression floor \\
$T(\rho, \omega),\; f(\omega, \phi),\; F(\rho, \omega)$ & Trace distance $\|\rho - \omega\|_1 / 2$, pure-target fidelity $\langle\phi|\omega|\phi\rangle$, and Uhlmann fidelity
\end{tabular}
\end{ruledtabular}
\end{table}

\tableofcontents

\newpage

\section{Operational Model and LOCC Refinement}
\label{sec:S1}

Before building the entanglement invariants used in the Main Text, we formalize deterministic asymptotic LOCC conversion and show how finite-round protocols decompose into pure branches. Section~\ref{sec:S1.1} defines reversible conversion at target-dependent nonnegative rates under both vanishing-error and fixed-error criteria, distinguishes joint error across all copies from per-copy fidelity, and verifies that our model encompasses the fidelity and yield-tolerance conventions of Bennett \textit{et al.} \cite{Bennett2000PRA}. Section~\ref{sec:S1.2} specifies the closure of finite-round LOCC channels on fixed finite dimensions and refines local ancillas, classical randomness, and subsystem discarding into pure single-Kraus branches, preparing the direct-sum monotonicity argument of Section~\ref{sec:S3}.

\subsection{Reversible Conversion and Yield Conventions}
\label{sec:S1.1}

Consider three separated laboratories $A$, $B$, and $C$ sharing finite-dimensional quantum systems. For any density operator $\rho$, denote its von Neumann entropy by
\begin{equation}
S(\rho) := -\mathrm{Tr}(\rho\log\rho),
\label{eq:S_vN_def}
\end{equation}
with $0\log 0 = 0$. For any subsystem $Y$ with complement $\bar{Y}$, write $\rho_Y := \mathrm{Tr}_{\bar{Y}}(\rho)$ for the reduced state and $S(Y)_\rho := S(\rho_Y)$ for its entropy. A normalized pure-state symbol without a ket denotes its rank-one projector, such as $v := |v\rangle\langle v|$. The quantum mutual information of a bipartite marginal $\rho_{AC}$ is
\begin{equation}
I(A:C)_\rho := S(\rho_A) + S(\rho_C) - S(\rho_{AC}).
\label{eq:S_MI_def}
\end{equation}
When the global tripartite state $|v\rangle_{ABC}$ is pure, the Schmidt decomposition across $AC$ versus $B$ shows that $v_{AC}$ and $v_B$ share identical nonzero eigenvalues \cite{Horodecki2009RMP}. Hence $S(AC)_v = S(B)_v$, and Eq.~\eqref{eq:S_MI_def} reduces to
\begin{equation}
I(A:C)_v = S(A)_v + S(C)_v - S(B)_v.
\label{eq:S_MI_pure}
\end{equation}

A finite candidate generating set consists of $M$ fixed normalized tripartite pure states
\begin{equation}
\mathcal{G} = \bigl\{|g_i\rangle\bigr\}_{i=1}^{M},
\qquad
|g_i\rangle \in \mathcal{H}_A^{(i)} \otimes \mathcal{H}_B^{(i)} \otimes \mathcal{H}_C^{(i)},
\label{eq:S_gen_tuple}
\end{equation}
where each resource state $|g_i\rangle$ carries arbitrary fixed finite local dimensions $d_A^{(i)}$, $d_B^{(i)}$, and $d_C^{(i)}$. When $M = 0$, an empty tensor product denotes the unique normalized state on a one-dimensional Hilbert space. Let $|\psi\rangle \in \mathcal{H}_A \otimes \mathcal{H}_B \otimes \mathcal{H}_C$ be a normalized target pure state with finite local dimensions $d_A$, $d_B$, and $d_C$. Just as bipartite pure states adjust their Bell-pair rate to match their entanglement entropy, each target $|\psi\rangle$ may use its own nonnegative rate vector
\begin{equation}
\mathbf{r} = (r_1, \dots, r_M) \in [0, \infty)^M.
\label{eq:S_rate_vec}
\end{equation}
Each entry $r_i$ counts copies of $|g_i\rangle$ consumed per target copy of $|\psi\rangle$. The rates need not sum to unity, and $r_i = 0$ is allowed when generator $|g_i\rangle$ is unused (permitting $o(n)$ copies). Under the vanishing-error convention, $\mathcal{G}$ reversibly generates $|\psi\rangle$ at rates $\mathbf{r}$ under asymptotic LOCC if deterministic trace-preserving channels in the closure $\overline{\mathrm{LOCC}}$ of finite-round LOCC succeed in both formation and recovery with vanishing joint trace-distance error at matching limiting rates.

In the formation direction, there exist diverging positive integer target counts $n_k \to \infty$, nonnegative integer resource counts $m_i(n_k)$ satisfying $m_i(n_k)/n_k \to r_i$ for each $i = 1, \dots, M$, and channels $\Lambda_k \in \overline{\mathrm{LOCC}}$ such that
\begin{equation}
\lim_{k\to\infty} T\!\left(\Lambda_k(\Gamma_{n_k}),\, \psi^{\otimes n_k}\right) = 0,
\qquad
|\Gamma_{n_k}\rangle := \bigotimes_{i=1}^{M} |g_i\rangle^{\otimes m_i(n_k)}.
\label{eq:S_form}
\end{equation}
Here $T(\rho, \omega) := \|\rho - \omega\|_1 / 2$ denotes the trace distance with $\|X\|_1 := \mathrm{Tr}\sqrt{X^\dagger X}$. In the recovery direction, there exist diverging positive integer target counts $\tilde{n}_k \to \infty$, nonnegative integer resource counts $\tilde{m}_i(\tilde{n}_k)$ obeying $\tilde{m}_i(\tilde{n}_k)/\tilde{n}_k \to r_i$ for the same rate vector $\mathbf{r}$, and channels $\tilde{\Lambda}_k \in \overline{\mathrm{LOCC}}$ such that
\begin{equation}
\lim_{k\to\infty} T\!\left(\tilde{\Lambda}_k(\psi^{\otimes \tilde{n}_k}),\, \tilde{\Gamma}_{\tilde{n}_k}\right) = 0,
\qquad
|\tilde{\Gamma}_{\tilde{n}_k}\rangle := \bigotimes_{i=1}^{M} |g_i\rangle^{\otimes \tilde{m}_i(\tilde{n}_k)}.
\label{eq:S_rec}
\end{equation}
To test whether tolerating a fixed nonzero error can restore a finite generating set, Theorem~1 also covers the fixed-error criterion in which each conversion direction admits a diverging subsequence with joint trace-distance error bounded by a constant strictly below $1$,
\begin{equation}
\liminf_{k\to\infty} T\!\left(\Lambda_k(\Gamma_{n_k}),\, \psi^{\otimes n_k}\right) < 1,
\qquad
\liminf_{k\to\infty} T\!\left(\tilde{\Lambda}_k(\psi^{\otimes \tilde{n}_k}),\, \tilde{\Gamma}_{\tilde{n}_k}\right) < 1,
\label{eq:S_fixed_err_crit}
\end{equation}
evaluated independently in each direction at matching limiting rates $\mathbf{r}$ (established in Section~\ref{sec:S6.3}).

To connect trace distance with fidelity-based conventions, let $|\phi\rangle$ be any pure target state and let $\omega$ be any density operator on the same Hilbert space. Define their squared fidelity by
\begin{equation}
f(\omega, \phi) := \langle\phi|\omega|\phi\rangle.
\label{eq:S_sq_fid_def}
\end{equation}
Measuring the binary observable $\{\phi, \mathbb{I} - \phi\}$ gives the lower bound $T(\omega, \phi) \ge 1 - f$. For an upper bound, let $|\Omega\rangle_{SE}$ purify $\omega_S$ on an environment $E$. Whenever $f > 0$, define the unit vector
\begin{equation}
|\eta\rangle_E := \frac{1}{\sqrt{f}}\bigl(\langle\phi|_S \otimes \mathbb{I}_E\bigr)|\Omega\rangle_{SE},
\label{eq:S_purif_eta}
\end{equation}
which obeys $|\langle\phi \otimes \eta|\Omega\rangle|^2 = f$ (when $f = 0$, pick any unit vector $|\eta\rangle_E$). Contractivity of the trace distance under partial trace over $E$ yields the pure-target Fuchs-van de Graaf bounds \cite{Fuchs1999IEEE},
\begin{equation}
1 - f \le T(\omega, \phi) \le T\!\left(|\Omega\rangle\langle\Omega|,\, |\phi \otimes \eta\rangle\langle\phi \otimes \eta|\right) = \sqrt{1 - f}.
\label{eq:S_fvdg}
\end{equation}
Hence vanishing joint trace-distance error is equivalent to $f \to 1$, and a lower limit of $T$ strictly below $1$ is equivalent to a positive upper limit of $f$.

Both operational criteria in Eqs.~\eqref{eq:S_form}, \eqref{eq:S_rec}, and \eqref{eq:S_fixed_err_crit} evaluate approximation error jointly across all retained copies rather than on single-copy marginals. Vanishing per-copy error alone does not control joint fidelity. If each of $n$ copies suffers an independent orthogonal error with probability $1/\sqrt{n}$, every single-copy error vanishes while the joint squared fidelity $(1 - 1/\sqrt{n})^n$ decays to $0$. With error probability $1/n$ per copy, the joint squared fidelity increases to $e^{-1} \in (0, 1)$, failing Eqs.~\eqref{eq:S_form} and \eqref{eq:S_rec} yet still satisfying Eq.~\eqref{eq:S_fixed_err_crit}. Moreover, the diverging block-length sequences $n_k$ and $\tilde{n}_k$ need not coincide, and $\tilde{\Lambda}_k$ need not invert $\Lambda_k$. Permitting independent subsequences yields a model that contains synchronized full-sequence definitions as a special case.

In Eqs.~(18), (24), and (30) of Bennett \textit{et al.} \cite{Bennett2000PRA}, deterministic nonnegative-rate asymptotic convertibility is stated using squared fidelity and shrinking yield tolerances. In that convention, shrinking tolerances produce sequences indexed by $k$ with positive integer target counts $n_k$, nonnegative integer resource counts $m_{i,k}$, a common scale $\nu_k$ satisfying $m_{i,k}/\nu_k = r_i + o(1)$ and $n_k/\nu_k = 1 + o(1)$, and trace-distance errors $\epsilon_k \to 0$. Dividing gives $m_{i,k}/n_k \to r_i$. If $n_k$ diverges, passing to a strictly increasing subsequence directly recovers Eqs.~\eqref{eq:S_form} and \eqref{eq:S_rec}. If instead $n_k \ge 1$ stays bounded along a subsequence, choose integers $Q_k \to \infty$ slowly enough that $Q_k \epsilon_k \to 0$, for example $Q_k = \lfloor \epsilon_k^{-1/2}\rfloor$ when $\epsilon_k > 0$ and $Q_k = k$ when $\epsilon_k = 0$. Running $Q_k$ independent copies of $\Lambda_k$ in parallel on $\Gamma_k := \bigotimes_{i=1}^M g_i^{\otimes m_{i,k}}$ stays inside $\overline{\mathrm{LOCC}}$. It yields diverging target counts $N_k := Q_k n_k \to \infty$ with unchanged ratios $Q_k m_{i,k}/N_k = m_{i,k}/n_k \to r_i$. Replacing one tensor factor $\Lambda_k(\Gamma_k)$ by $\psi^{\otimes n_k}$ at a time, invariance of trace distance under tensoring and the triangle inequality give
\begin{equation}
T\!\left(\Lambda_k^{\otimes Q_k}(\Gamma_k^{\otimes Q_k}),\, \psi^{\otimes Q_k n_k}\right)
\le \sum_{j=1}^{Q_k} T\!\left(\Lambda_k(\Gamma_k),\, \psi^{\otimes n_k}\right)
= Q_k \epsilon_k \to 0,
\label{eq:S_telescope}
\end{equation}
and analogously in recovery up to local permutations of identical copies. Passing to a strictly increasing subsequence of $N_k$ recovers Eqs.~\eqref{eq:S_form} and \eqref{eq:S_rec}, confirming that our operational model encompasses Ref.~\cite{Bennett2000PRA}.

\subsection{LOCC Closure and Pure-Branch Refinement}
\label{sec:S1.2}

At each fixed block length, finite input and output Hilbert spaces are specified separately. On these fixed spaces, a finite-round LOCC protocol is a finite adaptive tree of finite-outcome local quantum instruments \cite{Chitambar2014CMP}. In each round, one laboratory applies a local instrument conditioned on the prior classical transcript and broadcasts its outcome to the other laboratories. The class $\overline{\mathrm{LOCC}}$ is the topological closure of these finite-round channels on the fixed input and output spaces. All norms on a finite-dimensional channel space induce the same closure, and our proofs never require norm-equivalence constants uniform in $n$. Given any $\Lambda_n \in \overline{\mathrm{LOCC}}$ acting on a prescribed input $\Gamma_n$, we select at each fixed $n$ a finite-round protocol $\Lambda_n^{\mathrm{fin}}$ obeying
\begin{equation}
T\!\left(\Lambda_n^{\mathrm{fin}}(\Gamma_n),\, \Lambda_n(\Gamma_n)\right) \le \delta_n,
\label{eq:S_fin_approx}
\end{equation}
for any prescribed strictly positive tolerance $\delta_n > 0$, such as $\delta_n = 1/n$. Similarly, consider any countably branching protocol that terminates at a finite leaf almost surely on a prescribed input. For any $\delta > 0$, retaining a finite prefix tree of leaves with total probability above $1 - \delta$ and redirecting omitted continuations to a fixed product state approximates the output within trace distance $\delta$.

To track how local operations transform pure-state entanglement round by round, we refine every finite-round LOCC protocol so that all intermediate conditional states stay pure without changing the overall channel. Appending a local pure ancilla is a local isometric embedding. Appending a local mixed ancilla is equivalent to preparing its spectral eigenstates with probabilities equal to its eigenvalues and discarding the classical label at the end. Discarding a local subsystem is equivalent to measuring it in a local orthonormal basis, discarding the post-measurement register, and ignoring the outcome. Every local instrument element $\mathcal{E}_x(\cdot) = \sum_\alpha A_{x,\alpha}(\cdot) A_{x,\alpha}^\dagger$ therefore refines into individual Kraus operators indexed by $y = (x, \alpha)$, while subsequent classical control uses only the prior transcript and $x$, ignoring the extra index $\alpha$.

When laboratory $A$ acts on a normalized pure tripartite state $|\psi\rangle_{ABC}$ with a single local Kraus operator $A_y : \mathcal{H}_A \to \mathcal{H}_{A'_y}$, outcome $y$ occurs with probability $p_y$ and prepares the normalized conditional pure state $|\psi^{(y)}\rangle_{A'_y B C}$ given by
\begin{equation}
p_y := \langle\psi|\bigl(A_y^\dagger A_y \otimes \mathbb{I}_{BC}\bigr)|\psi\rangle,
\qquad
|\psi^{(y)}\rangle_{A'_y B C} := \frac{\bigl(A_y \otimes \mathbb{I}_{BC}\bigr)|\psi\rangle_{ABC}}{\sqrt{p_y}} \quad (p_y > 0),
\label{eq:S_pure_branch}
\end{equation}
and analogously when $B$ or $C$ acts. Each Kraus operator $A_y$ may have arbitrary matrix rank, and local output dimensions may vary across branches and rounds. Starting from a pure input, every nonzero refined branch stays pure throughout the protocol tree. Averaging over all terminal pure leaves $|\xi_b\rangle\langle\xi_b|$ weighted by their joint probabilities $p_b$ reproduces the exact unconditioned output on the retained output registers,
\begin{equation}
\omega^{\mathrm{fin}} = \sum_{b} p_b |\xi_b\rangle\langle\xi_b|.
\label{eq:S_leaf_avg}
\end{equation}

\section{Detecting Measurements and Dephasing Bound}
\label{sec:S2}

Two single-state properties underpin the profile threshold bound $t_0(\rho) \le E_F(\rho)$ in the Main Text and the explicit rare-flip exclusion analyzed in Section~\ref{sec:S4}. Section~\ref{sec:S2.1} proves that every tripartite pure state with positive mutual information $I(A:C)$ admits a rank-one projective measurement on $C$ whose post-measurement average entropy on $A$ is strictly smaller than $S(A)$, certifying strict positivity of the one-way correlation $J(A|C)$. It also constructs a state-independent rank-one informationally complete measurement that yields a computable lower bound on the finite-list constant $\eta_{\mathcal{G}}$ of Section~\ref{sec:S4.1}. Section~\ref{sec:S2.2} provides a direct finite-block Schmidt-dephasing proof of $t_0(\rho) \le E_F(\rho)$ without invoking asymptotic entanglement dilution.

\subsection{Detecting Basis and Universal IC-POVM}
\label{sec:S2.1}

Let $|g_i\rangle$ be a normalized tripartite pure state in the Hilbert space of Eq.~\eqref{eq:S_gen_tuple}, and set $a_i := S(A)_{g_i}$ and $j_i := I(A:C)_{g_i}$. To quantify how $(g_i)_{AC}$ departs from a product state, define the correlation difference operator
\begin{equation}
\Delta_i := (g_i)_{AC} - (g_i)_A \otimes (g_i)_C.
\label{eq:S_Delta_def}
\end{equation}
Suppose $j_i > 0$. Because quantum mutual information equals $D((g_i)_{AC} \| (g_i)_A \otimes (g_i)_C)$, strict positivity of $j_i$ is equivalent to $\Delta_i \neq 0$. Whenever $A$ and $C$ are correlated, at least one rank-one projection on $C$ must steer $A$ away from its unconditioned marginal $(g_i)_A$. Formally, there exists a unit vector $|v\rangle \in \mathcal{H}_C^{(i)}$ obeying
\begin{equation}
\bigl(\mathbb{I}_A^{(i)} \otimes \langle v|\bigr)\,\Delta_i\,\bigl(\mathbb{I}_A^{(i)} \otimes |v\rangle\bigr) \neq 0.
\label{eq:S_detect_vec}
\end{equation}
If Eq.~\eqref{eq:S_detect_vec} failed for every unit vector $|v\rangle \in \mathcal{H}_C^{(i)}$, then $\mathrm{Tr}[(N \otimes |v\rangle\langle v|)\Delta_i] = 0$ would hold for every Hermitian operator $N$ on $\mathcal{H}_A^{(i)}$ and every rank-one projector $|v\rangle\langle v|$ on $\mathcal{H}_C^{(i)}$. By the spectral theorem, rank-one projectors span all Hermitian operators on $\mathcal{H}_C^{(i)}$ over $\mathbb{R}$, so product operators $N \otimes L$ span all Hermitian operators on $\mathcal{H}_A^{(i)} \otimes \mathcal{H}_C^{(i)}$. That would force $\Delta_i = 0$, contradicting $j_i > 0$. Extending one detecting unit vector $|v\rangle$ to an orthonormal basis of $\mathcal{H}_C^{(i)}$ yields a rank-one projective measurement $\{M_{ix}\}$ for generator $i$ (when $\Delta_i = 0$, any orthonormal basis suffices).

For explicit calculations that avoid a state-dependent basis search, one can instead use a universal rank-one informationally complete positive operator-valued measure (IC-POVM) in any finite dimension $d_C \ge 1$, without assuming symmetric IC-POVMs exist \cite{DAriano2004JOB,Renes2004JMP}. Fix an orthonormal basis $\{|u\rangle\}_{u=1}^{d_C}$ of $\mathcal{H}_C$, and define $d_C + 4\binom{d_C}{2} = 2d_C^2 - d_C$ rank-one positive semidefinite operators by
\begin{align}
P_u &:= |u\rangle\langle u| && (1 \le u \le d_C), \nonumber \\
P_{uv}^{R,\pm} &:= \frac{1}{2}\bigl(|u\rangle \pm |v\rangle\bigr)\bigl(\langle u| \pm \langle v|\bigr) && (1 \le u < v \le d_C), \nonumber \\
P_{uv}^{I,\pm} &:= \frac{1}{2}\bigl(|u\rangle \pm i|v\rangle\bigr)\bigl(\langle u| \mp i\langle v|\bigr) && (1 \le u < v \le d_C).
\label{eq:S_ic_elems}
\end{align}
Adding each opposite-sign pair cancels the off-diagonal cross terms, yielding $P_{uv}^{R,+} + P_{uv}^{R,-} = P_u + P_v$ and $P_{uv}^{I,+} + P_{uv}^{I,-} = P_u + P_v$. Because each index $u \in \{1, \dots, d_C\}$ appears in $d_C - 1$ unordered pairs $\{u, v\}$ with $v \neq u$, summing all operators gives
\begin{equation}
\sum_{u=1}^{d_C} P_u + \sum_{1 \le u < v \le d_C} \bigl(P_{uv}^{R,+} + P_{uv}^{R,-} + P_{uv}^{I,+} + P_{uv}^{I,-}\bigr)
= \sum_{u=1}^{d_C} P_u + 2\sum_{1 \le u < v \le d_C} (P_u + P_v)
= (2d_C - 1)\mathbb{I}_{d_C}.
\label{eq:S_ic_sum}
\end{equation}
Dividing every operator in Eq.~\eqref{eq:S_ic_elems} by $2d_C - 1$ defines a rank-one POVM $\{M_x\}_{x=1}^{2d_C^2 - d_C}$ on $\mathcal{H}_C$, reducing at $d_C = 1$ to the single basis projector. Subtracting opposite-sign pairs reconstructs all off-diagonal Hermitian basis elements,
\begin{equation}
|u\rangle\langle v| + |v\rangle\langle u| = P_{uv}^{R,+} - P_{uv}^{R,-},
\qquad
-i\bigl(|u\rangle\langle v| - |v\rangle\langle u|\bigr) = P_{uv}^{I,+} - P_{uv}^{I,-},
\label{eq:S_ic_span}
\end{equation}
so the effects $\{M_x\}$ span all Hermitian operators on $\mathcal{H}_C$ over $\mathbb{R}$.

Let $\{M_{ix}\}$ on $\mathcal{H}_C^{(i)}$ be either the detecting projective basis or this universal IC-POVM, written as $M_{ix} = |m_{ix}\rangle\langle m_{ix}|$ with normalization absorbed into $|m_{ix}\rangle$. In our proofs, these measurements need only be used analytically to construct a pure-state decomposition of $(g_i)_{AB}$ (though any physical protocol is free to implement them). Outcome $x$ occurs with probability $p_{ix} := \mathrm{Tr}[M_{ix}(g_i)_C]$. For $p_{ix} > 0$, it steers $AB$ into the conditional pure state $|\phi_{ix}\rangle_{AB}$ with reduced state $\rho_A^{ix}$ on $A$,
\begin{equation}
|\phi_{ix}\rangle_{AB} := \frac{1}{\sqrt{p_{ix}}}\bigl(\mathbb{I}_{AB}^{(i)} \otimes \langle m_{ix}|\bigr)|g_i\rangle,
\qquad
\rho_A^{ix} := \mathrm{Tr}_B\bigl(|\phi_{ix}\rangle\langle\phi_{ix}|\bigr).
\label{eq:S_cond_states}
\end{equation}
Because $\sum_x M_{ix} = \mathbb{I}_C^{(i)}$, summing over positive-probability outcomes decomposes $(g_i)_{AB}$ into a finite pure-state ensemble of mean entanglement $s_i$,
\begin{equation}
(g_i)_{AB} = \sum_{x:\,p_{ix}>0} p_{ix}|\phi_{ix}\rangle\langle\phi_{ix}|,
\qquad
s_i := \sum_{x:\,p_{ix}>0} p_{ix} S(\rho_A^{ix}).
\label{eq:S_ens_decomp}
\end{equation}
Tracing out $B$ gives $(g_i)_A = \sum_{x:\,p_{ix}>0} p_{ix}\rho_A^{ix}$, so every $\rho_A^{ix}$ with $p_{ix} > 0$ obeys $\operatorname{supp}(\rho_A^{ix}) \subseteq \operatorname{supp}((g_i)_A)$. Recall that the quantum relative entropy
\begin{equation}
D(\rho\|\sigma) := \mathrm{Tr}\bigl[\rho(\log\rho - \log\sigma)\bigr]
\label{eq:S_D_def}
\end{equation}
is finite whenever $\operatorname{supp}(\rho) \subseteq \operatorname{supp}(\sigma)$ and $+\infty$ otherwise. Recording the outcome in a classical register $X_i$ defines the classical-quantum state
\begin{equation}
\Omega_{A X_i} := \sum_{x:\,p_{ix}>0} p_{ix}\rho_A^{ix} \otimes |x\rangle\langle x|.
\label{eq:S_cq_state}
\end{equation}
Its mutual information equals the average entropy drop on $A$, which expands into an average relative entropy,
\begin{align}
a_i - s_i
&= I(A:X_i)_{\Omega_{A X_i}}
= -\mathrm{Tr}\bigl[(g_i)_A\log(g_i)_A\bigr] + \sum_{x:\,p_{ix}>0} p_{ix}\mathrm{Tr}(\rho_A^{ix}\log\rho_A^{ix}) \nonumber \\
&= \sum_{x:\,p_{ix}>0} p_{ix}\mathrm{Tr}\!\Bigl[\rho_A^{ix}\bigl(\log\rho_A^{ix} - \log(g_i)_A\bigr)\Bigr]
= \sum_{x:\,p_{ix}>0} p_{ix} D\bigl(\rho_A^{ix} \,\|\, (g_i)_A\bigr) \ge 0.
\label{eq:S_holevo}
\end{align}
Data processing of mutual information under the local measurement on $C$ also gives $a_i - s_i \le j_i$.

To verify strict positivity of $a_i - s_i$, suppose to the contrary that $a_i - s_i = 0$. Since relative entropy vanishes only for identical states, Eq.~\eqref{eq:S_holevo} forces $\rho_A^{ix} = (g_i)_A$ for every $x$ with $p_{ix} > 0$. Multiplying by $p_{ix}$ yields
\begin{equation}
\mathrm{Tr}_C\!\left[(\mathbb{I}_A^{(i)} \otimes M_{ix})\,\Delta_i\right] = 0
\label{eq:S_delta_test}
\end{equation}
for every $x$ with $p_{ix} > 0$. Equation~\eqref{eq:S_delta_test} also holds when $p_{ix} = 0$, because the unnormalized positive semidefinite operator
\begin{equation}
\tilde{\rho}_A^{ix} := \bigl(\mathbb{I}_A^{(i)} \otimes \langle m_{ix}|\bigr)(g_i)_{AC}\bigl(\mathbb{I}_A^{(i)} \otimes |m_{ix}\rangle\bigr)
\label{eq:S_unnorm_rhoA}
\end{equation}
has trace $p_{ix} = 0$ and therefore vanishes identically, matching $p_{ix}(g_i)_A = 0$. For the detecting basis, the vector $|v\rangle$ violates Eq.~\eqref{eq:S_delta_test} whenever $\Delta_i \neq 0$. For the universal IC-POVM, spanning of Hermitian operators forces $\Delta_i = 0$. Taking the contrapositive establishes $0 < a_i - s_i \le j_i$ whenever $j_i > 0$.

Now consider any local POVM $\{M_x\}$ on $\mathcal{H}_C^{(i)}$, yielding probabilities $p_x := \mathrm{Tr}[M_x(g_i)_C]$ and conditional reduced states
\begin{equation}
\rho_A^x := \frac{1}{p_x}\mathrm{Tr}_C\!\left[\bigl(\mathbb{I}_A^{(i)} \otimes M_x\bigr)(g_i)_{AC}\right] \qquad (p_x > 0).
\label{eq:S_cond_rhoA}
\end{equation}
Refining each effect $M_x$ into rank-one positive operators cannot increase the average conditional entropy on $A$ by concavity of $S$. By the ensemble theorem of Hughston, Jozsa, and Wootters \cite{Hughston1993PLA}, pure-state ensembles on $AB$ steered by rank-one measurements on $C$ exhaust all pure-state decompositions of $(g_i)_{AB}$. Recall the entanglement of formation
\begin{equation}
E_F(\rho_{AB}) := \inf_{\{q_x,\phi_x\}} \sum_{x} q_x S\bigl((\phi_x)_A\bigr),
\label{eq:S_EF_def}
\end{equation}
taken over all pure-state decompositions $\rho_{AB} = \sum_x q_x |\phi_x\rangle\langle\phi_x|$. The Koashi-Winter relation \cite{Henderson2001JPA,Koashi2004PRA} identifies the maximum one-way correlation obtained by measuring $C$ as
\begin{equation}
J(A|C)_{g_i} := \max_{\{M_x\}}\Bigl[S(A)_{g_i} - \sum_{x:\,p_x>0} p_x S(\rho_A^x)\Bigr] = S(A)_{g_i} - E_F\bigl((g_i)_{AB}\bigr).
\label{eq:S_KW_def}
\end{equation}
In general, $J(A|C)_{g_i}$ is the maximum mutual information between the quantum register $A$ and the classical measurement outcome at $C$. When an optimizing measurement yields commuting conditional states $\rho_A^x$ sharing a common eigenbasis, as occurs for the Hadamard readout on $|\chi_p\rangle$, $J(A|C)_{g_i}$ coincides with the classical mutual information obtained by applying that measurement on $C$ and measuring $A$ in that eigenbasis. Combining Eq.~\eqref{eq:S_KW_def} with $0 < a_i - s_i \le j_i$ proves
\begin{equation}
I(A:C)_{g_i} > 0
\implies
0 < a_i - s_i \le J(A|C)_{g_i} = S(A)_{g_i} - E_F\bigl((g_i)_{AB}\bigr) \le I(A:C)_{g_i}.
\label{eq:S_J_pos}
\end{equation}
This strict positivity ensures that the finite-list threshold floor $\eta_{\mathcal{G}}$ derived in Section~\ref{sec:S4.1} is strictly positive. Using the universal IC-POVM also gives the explicit computable lower bound
\begin{equation}
\eta_{\mathcal{G}}^{\mathrm{IC}} := \min\!\left(\{1\} \cup \left\{\frac{a_i - s_i^{\mathrm{IC}}}{j_i} : 1 \le i \le M,\; j_i > 0\right\}\right) \le \eta_{\mathcal{G}},
\label{eq:S_eta_IC}
\end{equation}
where $s_i^{\mathrm{IC}}$ is the mean entanglement in Eq.~\eqref{eq:S_ens_decomp} for the IC-POVM.

\subsection{Support-Preserving Schmidt Dephasing}
\label{sec:S2.2}

We next provide a direct finite-block construction proving $t_0(\rho) \le E_F(\rho)$ without invoking asymptotic entanglement dilution. Denote the Schmidt rank of a pure bipartite state $|\phi\rangle$ by $\operatorname{SR}(|\phi\rangle)$, and define the Schmidt number of a bipartite density operator $\rho$ as \cite{Terhal2000PRA}
\begin{equation}
\operatorname{SN}(\rho) := \min_{\rho = \sum_x p_x |\phi_x\rangle\langle\phi_x|} \max_{x} \operatorname{SR}(|\phi_x\rangle).
\label{eq:S_SN_def}
\end{equation}
For any integer $K \ge 1$, let $\mathcal{C}_K$ denote the bipartite states of Schmidt number at most $K$, namely the convex hull of pure states with Schmidt rank at most $K$, equivalently states preparable by LOCC from a rank-$K$ maximally entangled state carrying $\log K$ ebits \cite{Terhal2000PRA,Nielsen1999PRL}. Its relative-entropy distance defines the residual entanglement beyond budget $K$,
\begin{equation}
\mathcal{C}_K := \operatorname{conv}\bigl\{|\phi\rangle\langle\phi| : \operatorname{SR}(|\phi\rangle) \le K\bigr\} = \bigl\{\sigma : \operatorname{SN}(\sigma) \le K\bigr\},
\qquad
E_K(\omega) := \inf_{\sigma \in \mathcal{C}_K} D(\omega\|\sigma).
\label{eq:S_CK_EK_def}
\end{equation}
Fix any bipartite density operator $\rho$ on $\mathcal{H}_A \otimes \mathcal{H}_B$, let $d_{\min} := \min\{d_A, d_B\}$, and let $\rho = \sum_{x:\,p_x>0} p_x |\phi_x\rangle\langle\phi_x|$ be any finite pure-state decomposition with mean entanglement
\begin{equation}
\bar{e} := \sum_{x:\,p_x>0} p_x S\bigl((\phi_x)_A\bigr).
\label{eq:S_ebar_def}
\end{equation}
We show that $E_{\lfloor 2^{nt}\rfloor}(\rho^{\otimes n}) = O(1) = o(n)$ for every fixed budget $t > \bar{e}$.

For each branch $x$ with $p_x > 0$, let $\{\lambda_{x\ell}\}_\ell$ be the nonzero squared Schmidt coefficients of $|\phi_x\rangle$. Define a discrete random variable $Z$ that samples $(x, \ell)$ with joint probability $p_x \lambda_{x\ell}$ and outputs $-\log\lambda_{x\ell}$. The ensemble weight $p_x$ enters only the sampling probability and not the logarithm, because Schmidt rank is counted separately within each pure component. Since the decomposition is finite, $Z$ takes finitely many values inside a bounded interval $[z_{\min}, z_{\max}]$, has finite variance $v \ge 0$, and has expectation
\begin{equation}
\mathbb{E}[Z] = \sum_{x:\,p_x>0} p_x \sum_\ell \lambda_{x\ell}(-\log\lambda_{x\ell}) = \sum_{x:\,p_x>0} p_x S\bigl((\phi_x)_A\bigr) = \bar{e}.
\label{eq:S_EZ}
\end{equation}
Let $Z_1, \dots, Z_n$ be independent copies of $Z$, and form their sum $U_n := \sum_{j=1}^n Z_j$, which satisfies $\mathbb{E}[U_n] = n\bar{e}$ and $\mathrm{Var}(U_n) = nv$. Expanding the $n$-fold tensor power of the ensemble gives
\begin{equation}
\rho^{\otimes n} = \sum_{\mathbf{x}} P(\mathbf{x}) |\Phi_{\mathbf{x}}\rangle\langle\Phi_{\mathbf{x}}|,
\qquad
|\Phi_{\mathbf{x}}\rangle = \sum_{\boldsymbol{\ell}} \sqrt{\Lambda_{\mathbf{x},\boldsymbol{\ell}}}\,|a_{\mathbf{x},\boldsymbol{\ell}}\rangle_A |b_{\mathbf{x},\boldsymbol{\ell}}\rangle_B,
\label{eq:S_tensor_ens}
\end{equation}
where $\mathbf{x}$ and $\boldsymbol{\ell}$ are $n$-copy multi-indices, $P(\mathbf{x})$ is the product of branch probabilities, and $\Lambda_{\mathbf{x},\boldsymbol{\ell}}$ is the product of squared Schmidt coefficients. Under the joint product law $P(\mathbf{x})\Lambda_{\mathbf{x},\boldsymbol{\ell}}$, the quantity $-\log\Lambda_{\mathbf{x},\boldsymbol{\ell}}$ has the distribution of $U_n$.

Fix $t > \bar{e}$ and set $K_n := \lfloor 2^{nt}\rfloor$. Within each branch $\mathbf{x}$, retain the index set $R_{\mathbf{x}}$ of large Schmidt coefficients and denote the remaining tail probability by $\varepsilon(\mathbf{x})$,
\begin{equation}
R_{\mathbf{x}} := \bigl\{\boldsymbol{\ell} : \Lambda_{\mathbf{x},\boldsymbol{\ell}} \ge 2^{-nt}\bigr\},
\qquad
\varepsilon(\mathbf{x}) := \sum_{\boldsymbol{\ell} \notin R_{\mathbf{x}}} \Lambda_{\mathbf{x},\boldsymbol{\ell}}.
\label{eq:S_Rx_def}
\end{equation}
Because the squared Schmidt coefficients sum to unity and every retained coefficient is at least $2^{-nt}$, the set $R_{\mathbf{x}}$ contains at most $K_n$ indices.

Directly projecting $|\Phi_{\mathbf{x}}\rangle$ onto $R_{\mathbf{x}}$ would shrink the support and make the relative entropy infinite whenever $\varepsilon(\mathbf{x}) > 0$. To retain the branch vector $|\Phi_{\mathbf{x}}\rangle$ inside the support of the reference while obeying the ceiling $K_n$, we keep all retained terms in $R_{\mathbf{x}}$ coherent as one vector of Schmidt rank at most $K_n$. Every discarded term $\boldsymbol{\ell} \notin R_{\mathbf{x}}$ is dephased into its own rank-one product vector,
\begin{equation}
|v_{\mathbf{x},0}\rangle := \sum_{\boldsymbol{\ell} \in R_{\mathbf{x}}} \sqrt{\Lambda_{\mathbf{x},\boldsymbol{\ell}}}\,|a_{\mathbf{x},\boldsymbol{\ell}}\rangle_A |b_{\mathbf{x},\boldsymbol{\ell}}\rangle_B,
\qquad
|v_{\mathbf{x},\boldsymbol{\ell}}\rangle := \sqrt{\Lambda_{\mathbf{x},\boldsymbol{\ell}}}\,|a_{\mathbf{x},\boldsymbol{\ell}}\rangle_A |b_{\mathbf{x},\boldsymbol{\ell}}\rangle_B \quad (\boldsymbol{\ell} \notin R_{\mathbf{x}}).
\label{eq:S_group_vecs}
\end{equation}
Let $\mu$ index these pairwise orthogonal groups ($\mu = 0$ or $\mu = \boldsymbol{\ell} \notin R_{\mathbf{x}}$), set $q_{\mathbf{x},\mu} := \langle v_{\mathbf{x},\mu}|v_{\mathbf{x},\mu}\rangle$, and define the normalized group states
\begin{equation}
|\hat{v}_{\mathbf{x},\mu}\rangle := \frac{|v_{\mathbf{x},\mu}\rangle}{\sqrt{q_{\mathbf{x},\mu}}} \qquad (q_{\mathbf{x},\mu} > 0).
\label{eq:S_norm_group_vec}
\end{equation}
The resulting block-dephased state
\begin{equation}
\tau_{\mathbf{x}} := \sum_{\mu:\,q_{\mathbf{x},\mu}>0} |v_{\mathbf{x},\mu}\rangle\langle v_{\mathbf{x},\mu}|
= \sum_{\mu:\,q_{\mathbf{x},\mu}>0} q_{\mathbf{x},\mu} |\hat{v}_{\mathbf{x},\mu}\rangle\langle\hat{v}_{\mathbf{x},\mu}| \in \mathcal{C}_{K_n}
\label{eq:S_dephase_groups}
\end{equation}
is diagonal in the orthonormal basis $\{|\hat{v}_{\mathbf{x},\mu}\rangle\}$ with eigenvalues $q_{\mathbf{x},\mu}$. In the same basis, the pure branch expands as
\begin{equation}
|\Phi_{\mathbf{x}}\rangle = \sum_{\mu:\,q_{\mathbf{x},\mu}>0} \sqrt{q_{\mathbf{x},\mu}}\,|\hat{v}_{\mathbf{x},\mu}\rangle,
\label{eq:S_branch_expand}
\end{equation}
ensuring $|\Phi_{\mathbf{x}}\rangle \in \operatorname{supp}(\tau_{\mathbf{x}})$. Since $S(\Phi_{\mathbf{x}}) = 0$, evaluating the logarithm in the eigenbasis of $\tau_{\mathbf{x}}$ yields
\begin{equation}
D(\Phi_{\mathbf{x}} \| \tau_{\mathbf{x}}) = -\sum_{\mu:\,q_{\mathbf{x},\mu}>0} q_{\mathbf{x},\mu}\log q_{\mathbf{x},\mu} \le h_2\bigl(\varepsilon(\mathbf{x})\bigr) + \varepsilon(\mathbf{x})\, n\log d_{\min},
\label{eq:S_dephase_entropy}
\end{equation}
where $h_2(u) := -u\log u - (1-u)\log(1-u)$. Indeed, specifying the group label $\mu$ requires one binary flag indicating whether the term belongs to $R_{\mathbf{x}}$ (entropy $h_2(\varepsilon(\mathbf{x}))$), followed, only when discarded (probability $\varepsilon(\mathbf{x})$), by an index taking at most $d_{\min}^n$ values. Averaging $\tau_{\mathbf{x}}$ over $\mathbf{x}$ with weights $P(\mathbf{x})$ gives a valid reference state in $\mathcal{C}_{K_n}$. Joint convexity of $D$ and concavity of $h_2$ therefore give
\begin{equation}
E_{K_n}(\rho^{\otimes n}) \le h_2(\delta_n) + \delta_n\, n\log d_{\min},
\qquad
\delta_n := \sum_{\mathbf{x}} P(\mathbf{x})\varepsilon(\mathbf{x}) = \Pr(U_n > nt).
\label{eq:S_dephase_bound}
\end{equation}

For any fixed $t > \bar{e}$, Chebyshev's inequality gives $\delta_n \le v/[n(t - \bar{e})^2] = O(n^{-1})$, whence $E_{K_n}(\rho^{\otimes n}) = O(1) = o(n)$. Hoeffding's inequality (Theorem~2 of Ref.~\cite{Hoeffding1963JASA}) strengthens this to exponential decay,
\begin{equation}
\delta_n \le \exp\!\left[-\frac{2n(t - \bar{e})^2}{(z_{\max} - z_{\min})^2}\right] \qquad (z_{\max} > z_{\min}),
\label{eq:S_hoeff_dephase}
\end{equation}
with $\delta_n = 0$ when $z_{\max} = z_{\min}$, giving $E_{K_n}(\rho^{\otimes n}) = O(n e^{-c' n}) \to 0$ for a constant $c' > 0$. Dividing by $n$ shows that the asymptotic profile $e_\rho(t)$ (proved to exist in Section~\ref{sec:S4.1}) vanishes for every $t > \bar{e}$, hence $t_0(\rho) \le \bar{e}$. Taking the infimum over all finite pure-state decompositions of $\rho$ (an optimal finite decomposition exists by Carath\'{e}odory's theorem) proves directly that
\begin{equation}
t_0(\rho) \le E_F(\rho).
\label{eq:S_t0_EF_direct}
\end{equation}
The same argument extends directly to heterogeneous resource blocks $\Gamma_n = \bigotimes_{i=1}^M g_i^{\otimes m_i(n)}$ with $m_i(n)/n \to r_i$. Using the pure-state decomposition Eq.~\eqref{eq:S_ens_decomp} of mean entanglement $s_i$ for each generator $i$ and assigning one independent copy of $Z$ to each copy of $g_i$ gives total mean $\sum_i m_i(n) s_i = n\bar{s} + o(n)$ (with $\bar{s} := \sum_{i=1}^M r_i s_i$), total variance $O(n)$, and block logarithmic dimension $O(n)$. For every fixed $t > \bar{s}$, the margin $nt - \sum_i m_i(n) s_i$ eventually exceeds $n(t - \bar{s})/2$, so Chebyshev's inequality and Eq.~\eqref{eq:S_dephase_bound} yield $E_{K_n}((\Gamma_n)_{AB}) = O(1)$.

\section{Monotonicity, Continuity, and Vanishing-Error Rates}
\label{sec:S3}

Having established the operational model and single-state bounds, we now derive the structural properties of $E_K$ and $F_K$ that govern tripartite LOCC protocols under vanishing error. Section~\ref{sec:S3.1} proves compactness of $\mathcal{C}_K$ and full-rank smoothing of relative-entropy distances without assuming commutation, justifying the full-rank infimum in Eq.~(3). Section~\ref{sec:S3.2} proves average LOCC monotonicity of $F_K$ and its entropy-compensation law through direct-sum channels, then derives a $K$-independent uniform continuity bound for compact convex reference sets containing the maximally mixed state. Section~\ref{sec:S3.3} expresses the mixed-output functional $G_K$ as a single shifted relative-entropy distance on $ABC$ and derives cut conservation, formation-loss floors, and continuity-based error floors. Section~\ref{sec:S3.4} proves Eq.~(4) and its multi-resource generalization under vanishing error, preparing the complementary redistribution bound and unified fixed-error lifting developed in Section~\ref{sec:S6}.

\subsection{Compactness and Full-Rank Smoothing}
\label{sec:S3.1}

On the bipartite space $\mathcal{H}_{AB} = \mathcal{H}_A \otimes \mathcal{H}_B$ of dimension $d_{AB} = d_A d_B$, fixing local computational bases identifies each unit vector $|\phi\rangle \in \mathcal{H}_{AB}$ with a $d_A \times d_B$ coefficient matrix $C_\phi$ satisfying $\mathrm{Tr}(C_\phi^\dagger C_\phi) = 1$. The Schmidt-rank constraint $\operatorname{SR}(|\phi\rangle) = \operatorname{rank}(C_\phi) \le K$ is equivalent to the vanishing of all $(K + 1) \times (K + 1)$ minors of $C_\phi$, which are continuous polynomials in the matrix entries (automatically satisfied when $K \ge d_{\min}$). Unit vectors of Schmidt rank at most $K$ therefore form a closed subset of the compact unit sphere, hence a compact set. Their continuous image under $|\phi\rangle \mapsto |\phi\rangle\langle\phi|$ is compact in the finite-dimensional space of Hermitian operators, so Carath\'{e}odory's theorem ensures compactness of its convex hull $\mathcal{C}_K(A:B)$.

More generally, let $\mathcal{S}$ be any compact convex set of density operators on a $d$-dimensional Hilbert space $\mathcal{H}$ containing the maximally mixed state $\mathbb{I}/d$. Define its relative-entropy distance by
\begin{equation}
E_{\mathcal{S}}(\rho) := \inf_{\sigma \in \mathcal{S}} D(\rho\|\sigma).
\label{eq:S_ES_def}
\end{equation}
Testing $\sigma = \mathbb{I}/d$ yields $D(\rho\|\mathbb{I}/d) = \log d - S(\rho)$, giving the universal range bound
\begin{equation}
0 \le E_{\mathcal{S}}(\rho) \le \log d - S(\rho) \le \log d.
\label{eq:S_ES_range}
\end{equation}
Now let $\sigma \in \mathcal{S}$ satisfy $D(\rho\|\sigma) < \infty$, so that $\operatorname{supp}(\rho) \subseteq \operatorname{supp}(\sigma)$. For any $u \in (0, 1)$, form the full-rank mixture $\sigma_u := (1 - u)\sigma + u\mathbb{I}/d \in \mathcal{S}$. Even when $\rho$ and $\sigma$ do not commute, $\sigma$ and $\sigma_u$ share the same eigenbasis $\{|j\rangle\}$ with respective eigenvalues $\zeta_j \ge 0$ and $(1 - u)\zeta_j + u/d > 0$, giving
\begin{equation}
\mathrm{Tr}(\rho\log\sigma_u)
= \sum_{j} \langle j|\rho|j\rangle\log\!\left[(1-u)\zeta_j + \frac{u}{d}\right].
\label{eq:S_smooth}
\end{equation}
Whenever $\zeta_j = 0$, the eigenvector $|j\rangle$ lies in $\ker(\sigma) \subseteq \ker(\rho)$, so $\langle j|\rho|j\rangle = 0$ and that summand vanishes identically before taking $u \downarrow 0$. Every remaining summand with $\zeta_j > 0$ converges continuously to $\langle j|\rho|j\rangle\log\zeta_j$. Hence $D(\rho\|\sigma_u) \to D(\rho\|\sigma)$ as $u \downarrow 0$, without assuming $[\rho, \sigma] = 0$ or claiming that an optimal reference has full rank. Setting $\mathcal{S} = \mathcal{C}_K(A:B)$ gives $0 \le E_K(\rho) \le \log d_{AB}$ uniformly in $K$ and justifies restricting the infimum in Eq.~(3) to full-rank $\sigma > 0$.

\subsection{Average LOCC Monotonicity and Continuity}
\label{sec:S3.2}

We now prove single-round average monotonicity of $F_K(\psi) := S(C)_\psi + E_K(\psi_{AB})$ under the pure-branch refinement of Section~\ref{sec:S1.2}. Suppose laboratory $A$ applies a single-Kraus instrument $\{A_y\}$ with $A_y : \mathcal{H}_A \to \mathcal{H}_{A'_y}$ (operations at $B$ behave identically, multiplying the coefficient matrix from the right by $B_y^\top$). Multiplying a pure-state coefficient matrix $C_\phi$ from the left by $A_y$ satisfies $\operatorname{rank}(A_y C_\phi) \le \operatorname{rank}(C_\phi)$, so every pure state of Schmidt rank at most $K$ maps either to zero or to a pure state of Schmidt rank at most $K$. Acting on any full-rank reference $\sigma \in \mathcal{C}_K(A:B)$ yields outcome probabilities $\tilde{p}_y := \mathrm{Tr}[(A_y^\dagger A_y \otimes \mathbb{I}_B)\sigma]$ that are strictly positive whenever $p_y > 0$, because $p_y > 0$ forces $A_y \neq 0$ and $\sigma > 0$. For every outcome with $\tilde{p}_y > 0$, the normalized conditional state
\begin{equation}
\sigma_y := \frac{1}{\tilde{p}_y}(A_y \otimes \mathbb{I}_B)\sigma(A_y^\dagger \otimes \mathbb{I}_B)
\label{eq:S_sigma_y_def}
\end{equation}
belongs to $\mathcal{C}_K(A'_y:B)$ for the same integer $K$.

Because local output dimensions $d_{A'_y}$ may vary with $y$, we package all branches and their outcome labels into one trace-preserving channel into the direct-sum space $\bigoplus_y (\mathcal{H}_{A'_y} \otimes \mathcal{H}_B)$,
\begin{equation}
\mathcal{M}(\rho) := \bigoplus_{y} (A_y \otimes \mathbb{I}_B)\rho(A_y^\dagger \otimes \mathbb{I}_B).
\label{eq:S_direct_sum}
\end{equation}
Applying data processing of quantum relative entropy \cite{Lieb1973JMP,Lindblad1975CMP} under $\mathcal{M}$ and evaluating the logarithm block by block gives
\begin{align}
D(\psi_{AB} \| \sigma)
&\ge D\bigl(\mathcal{M}(\psi_{AB}) \,\|\, \mathcal{M}(\sigma)\bigr)
= D(p \| \tilde{p}) + \sum_{y:\,p_y>0} p_y D\bigl(\psi_{A'_y B}^{(y)} \,\|\, \sigma_y\bigr) \nonumber \\
&\ge \sum_{y:\,p_y>0} p_y E_K\bigl(\psi_{A'_y B}^{(y)}\bigr).
\label{eq:S_AB_mono}
\end{align}
Taking the infimum over full-rank $\sigma \in \mathcal{C}_K(A:B)$ yields $E_K(\psi_{AB}) \ge \sum_{y:\,p_y>0} p_y E_K(\psi_{A'_y B}^{(y)})$. Because operations at $A$ or $B$ leave the average reduced state on $C$ unchanged, $\psi_C = \sum_{y:\,p_y>0} p_y \psi_C^{(y)}$, concavity of $S$ gives $S(C)_\psi \ge \sum_{y:\,p_y>0} p_y S(C)_{\psi^{(y)}}$ and hence $F_K(\psi) \ge \sum_{y:\,p_y>0} p_y F_K(\psi^{(y)})$.

When laboratory $C$ acts, global purity of $|\psi\rangle$ and of every refined branch implies $S(C)_\psi = S(\psi_{AB})$ and $S(C)_{\psi^{(y)}} = S(\psi_{AB}^{(y)})$. Adding $S(\psi_{AB})$ cancels $-S(\psi_{AB})$ inside $D(\psi_{AB}\|\sigma)$, reducing $F_K(\psi)$ to Eq.~(3),
\begin{equation}
Q_K(\rho) := S(\rho) + E_K(\rho) = \inf_{\sigma \in \mathcal{C}_K,\,\sigma > 0} \bigl[-\mathrm{Tr}(\rho\log\sigma)\bigr].
\label{eq:S_QK_def}
\end{equation}
Being an infimum of linear functionals of $\rho$, $Q_K$ is concave on bipartite states. Because an operation at $C$ leaves the average marginal $\psi_{AB} = \sum_{y:\,p_y>0} p_y \psi_{AB}^{(y)}$ unchanged, concavity of $Q_K$ gives
\begin{equation}
F_K(\psi) = Q_K(\psi_{AB}) \ge \sum_{y:\,p_y>0} p_y Q_K\bigl(\psi_{AB}^{(y)}\bigr) = \sum_{y:\,p_y>0} p_y F_K\bigl(\psi^{(y)}\bigr).
\label{eq:S_C_mono}
\end{equation}
Rearranging Eq.~\eqref{eq:S_C_mono} yields the entropy-compensation law
\begin{equation}
\sum_{y:\,p_y>0} p_y E_K\bigl(\psi_{AB}^{(y)}\bigr) - E_K(\psi_{AB}) \le S(C)_\psi - \sum_{y:\,p_y>0} p_y S(C)_{\psi^{(y)}}.
\label{eq:S_comp_repeat}
\end{equation}
Iterating across all rounds proves average LOCC monotonicity of $F_K$ for every fixed integer $K \ge 1$.

To control finite-error outputs in asymptotic protocols, we next derive mixing and uniform continuity bounds for any compact convex set $\mathcal{S}$ containing $\mathbb{I}/d$ on a $d$-dimensional space $\mathcal{H}$. For any finite convex combination $\bar{\rho} = \sum_x p_x \rho_x$, denote the Shannon entropy by $H(\{p_x\}) := -\sum_x p_x \log p_x$ and the Holevo mixing entropy by $\chi := S(\bar{\rho}) - \sum_x p_x S(\rho_x) \in [0, H(\{p_x\})]$. Joint convexity of $D$ yields $E_{\mathcal{S}}(\bar{\rho}) \le \sum_x p_x E_{\mathcal{S}}(\rho_x)$. Conversely, for every full-rank $\sigma \in \mathcal{S}$, expanding the trace and using linearity in $\bar{\rho}$ gives Donald's identity \cite{Donald1987MPCPS},
\begin{equation}
\sum_x p_x D(\rho_x\|\sigma) = D(\bar{\rho}\|\sigma) + \chi.
\label{eq:S_donald}
\end{equation}
Taking the infimum over full-rank $\sigma \in \mathcal{S}$ proves
\begin{equation}
0 \le \sum_x p_x E_{\mathcal{S}}(\rho_x) - E_{\mathcal{S}}(\bar{\rho}) \le \chi \le H(\{p_x\}).
\label{eq:S_mixing}
\end{equation}
At $\mathcal{S} = \mathcal{C}_K(A:B)$, Eq.~\eqref{eq:S_mixing} explains why $E_K$ is immune to entanglement locking \cite{Horodecki2005PRL}. Disclosing a classical key of entropy $H(\{p_x\})$ increases the average $E_K$ by at most $H(\{p_x\})$ bits, in sharp contrast to $E_F$ and $E_C$ (whereas appending or discarding a $d_Q$-dimensional quantum register changes $E_K$ by at most $2\log d_Q$, proved in Section~\ref{sec:S6.1}). Applying Winter's Jordan-decomposition coupling (Lemma~7 of Ref.~\cite{Winter2016CMP}, see also Ref.~\cite{SynakRadtke2006JPA}) yields the general uniform continuity lemma.

\begin{lemma}[Uniform continuity for convex reference sets]
\label{lem:S_cont}
Let $\mathcal{S}$ be any compact convex set of density operators on a $d$-dimensional Hilbert space containing $\mathbb{I}/d$, and define $\beta(\epsilon) := (1+\epsilon)\, h_2(\epsilon/(1+\epsilon))$ with $\beta(0) = 0$. For any two density operators $\rho, \tau$ on this space at trace distance $\epsilon = T(\rho, \tau)$,
\begin{equation}
\bigl|E_{\mathcal{S}}(\rho) - E_{\mathcal{S}}(\tau)\bigr| \le \epsilon\log d + \beta(\epsilon).
\label{eq:S_ES_cont}
\end{equation}
\end{lemma}

\begin{proof}
At $\epsilon = 0$ both sides vanish. For $\epsilon > 0$, split the traceless Hermitian operator $\rho - \tau$ into its positive and negative Jordan parts, each of trace $\epsilon$. Normalizing these parts defines orthogonal-support density operators $\delta_+$ and $\delta_-$ obeying $\rho - \tau = \epsilon(\delta_+ - \delta_-)$. They form a shared intermediate state
\begin{equation}
\sigma_{\mathrm{mid}} := \frac{1}{1+\epsilon}\,\rho + \frac{\epsilon}{1+\epsilon}\,\delta_-
= \frac{1}{1+\epsilon}\,\tau + \frac{\epsilon}{1+\epsilon}\,\delta_+.
\label{eq:S_tau_couple}
\end{equation}
Applying the upper bound of Eq.~\eqref{eq:S_mixing} to the first decomposition of $\sigma_{\mathrm{mid}}$ and convexity of $E_{\mathcal{S}}$ to the second gives
\begin{equation}
\frac{E_{\mathcal{S}}(\rho) + \epsilon E_{\mathcal{S}}(\delta_-)}{1+\epsilon} - h_2\!\left(\frac{\epsilon}{1+\epsilon}\right)
\le E_{\mathcal{S}}(\sigma_{\mathrm{mid}})
\le \frac{E_{\mathcal{S}}(\tau) + \epsilon E_{\mathcal{S}}(\delta_+)}{1+\epsilon}.
\label{eq:S_winter}
\end{equation}
Multiplying by $(1+\epsilon)$ and inserting Eq.~\eqref{eq:S_ES_range} yields
\begin{equation}
E_{\mathcal{S}}(\rho) - E_{\mathcal{S}}(\tau)
\le \epsilon\bigl[E_{\mathcal{S}}(\delta_+) - E_{\mathcal{S}}(\delta_-)\bigr] + \beta(\epsilon)
\le \epsilon\log d + \beta(\epsilon).
\label{eq:S_winter_finish}
\end{equation}
Exchanging $\rho$ and $\tau$ establishes Eq.~\eqref{eq:S_ES_cont}.
\end{proof}

Specializing Lemma~\ref{lem:S_cont} to $\mathcal{S} = \mathcal{C}_K(A:B)$ gives the $K$-independent bipartite estimate
\begin{equation}
\bigl|E_K(\rho) - E_K(\tau)\bigr| \le \epsilon'\log d_{AB} + \beta(\epsilon')
\qquad \bigl(\epsilon' = T(\rho, \tau)\bigr).
\label{eq:S_EK_cont}
\end{equation}
Applying the same coupling to $-S$ on dimension $d$ (range width $\log d$, see also Audenaert \cite{Audenaert2007JPA}) yields $|S(\rho) - S(\tau)| \le \epsilon\log d + \beta(\epsilon)$. For the conditional entropy $S(Y|\bar{Y})_\omega := S(\omega_{ABC}) - S(\omega_{\bar{Y}})$, whose range width is at most $2\log d_Y$, forgetting a classical ensemble label $X$ changes the conditional entropy by
\begin{equation}
I(Y:X|\bar{Y}) = S(X|\bar{Y}) - S(X|Y\bar{Y}) \in \bigl[0, H(X)\bigr],
\label{eq:S_cond_mix}
\end{equation}
by strong subadditivity \cite{Lieb1973JMP} and nonnegativity of conditional entropy for a classical register $X$. Repeating the coupling argument yields Winter's Lemma~2 \cite{Winter2016CMP},
\begin{equation}
\bigl|S(Y|\bar{Y})_\omega - S(Y|\bar{Y})_u\bigr| \le 2\epsilon\log d_Y + \beta(\epsilon)
\qquad \bigl(Y \in \{A, B, C\},\; \epsilon = T(\omega, u)\bigr).
\label{eq:S_cond_cont}
\end{equation}

\subsection{Mixed-Output Bound, Cut Conservation, and Losses}
\label{sec:S3.3}

The monotonicity bound of Section~\ref{sec:S3.2} governs pure-branch averages, whereas the unconditioned output $\omega = \Lambda(v)$ of an LOCC channel is generally mixed. To bridge this gap cleanly on the tripartite space $\mathcal{H}_{ABC}$ of dimension $d_{ABC} = d_A d_B d_C$, introduce the compact convex reference set
\begin{equation}
\mathcal{S}_K := \left\{\sigma_{AB} \otimes \frac{\mathbb{I}_C}{d_C} : \sigma_{AB} \in \mathcal{C}_K(A:B)\right\},
\label{eq:S_SK_def}
\end{equation}
which contains the tripartite maximally mixed state $\mathbb{I}_{ABC}/d_{ABC}$. Writing the mixed-output functional as a single shifted relative-entropy distance to $\mathcal{S}_K$ yields both convexity and $K$-independent uniform continuity directly from Lemma~\ref{lem:S_cont}. Because full-rank smoothing in Section~\ref{sec:S3.1} preserves the product form $\sigma_u \otimes (\mathbb{I}_C/d_C)$, the infimum in $E_{\mathcal{S}_K}(\omega)$ can be restricted to full-rank $\sigma_{AB} \in \mathcal{C}_K(A:B)$. Using the product logarithm identity
\begin{equation}
\log\!\left(\sigma_{AB} \otimes \frac{\mathbb{I}_C}{d_C}\right) = (\log\sigma_{AB}) \otimes \mathbb{I}_C - (\log d_C)\,\mathbb{I}_{ABC},
\label{eq:S_prod_log}
\end{equation}
we expand the relative entropy directly as
\begin{align}
D\!\left(\omega \,\Big\|\, \sigma_{AB} \otimes \frac{\mathbb{I}_C}{d_C}\right)
&= -S(\omega_{ABC}) - \mathrm{Tr}(\omega_{AB}\log\sigma_{AB}) + \log d_C \nonumber \\
&= D(\omega_{AB}\|\sigma_{AB}) - S(C|AB)_\omega + \log d_C.
\label{eq:S_GK_single_div}
\end{align}
Taking the infimum over full-rank $\sigma_{AB} \in \mathcal{C}_K(A:B)$ defines the mixed-output functional
\begin{equation}
G_K(\omega) := E_{\mathcal{S}_K}(\omega) - \log d_C = E_K(\omega_{AB}) - S(C|AB)_\omega.
\label{eq:S_GK_def}
\end{equation}
Because $E_{\mathcal{S}_K}$ is the infimum of the jointly convex relative entropy over the convex set $\mathcal{S}_K$, $G_K$ is convex on tripartite states. On every pure tripartite state $\psi$, global purity gives $S(\psi_{ABC}) = 0$ and $S(\psi_{AB}) = S(C)_\psi$, so $G_K(\psi) = F_K(\psi)$. Because the constant shift $\log d_C$ cancels in differences on a fixed output space, Lemma~\ref{lem:S_cont} applied to $\mathcal{S}_K$ immediately gives the $K$-independent continuity bound
\begin{equation}
\bigl|G_K(\omega) - G_K(u)\bigr| \le \epsilon\log d_{ABC} + \beta(\epsilon)
\qquad \bigl(\epsilon = T(\omega, u)\bigr).
\label{eq:S_GK_cont}
\end{equation}

Now let $\Lambda \in \overline{\mathrm{LOCC}}$ map a pure input $v$ to $\omega = \Lambda(v)$ on a retained output space $\mathcal{H}_{ABC}^{\mathrm{out}}$ of total dimension $d_{\mathrm{out}} := d_A^{\mathrm{out}} d_B^{\mathrm{out}} d_C^{\mathrm{out}}$. Approximating $\Lambda$ by finite-round protocols $\Lambda_m^{\mathrm{fin}}$ whose outputs decompose into refined pure leaves $\omega_m^{\mathrm{fin}} = \sum_b p_{m,b} |\xi_{m,b}\rangle\langle\xi_{m,b}|$ yields, by convexity of $G_K$ and average monotonicity of $F_K$,
\begin{equation}
G_K(\omega_m^{\mathrm{fin}})
\le \sum_b p_{m,b}\, G_K(\xi_{m,b})
= \sum_b p_{m,b}\, F_K(\xi_{m,b})
\le F_K(v).
\label{eq:S_GK_step}
\end{equation}
Letting $m \to \infty$ and applying Eq.~\eqref{eq:S_GK_cont} on the fixed output space gives $G_K(\omega) \le F_K(v)$. Here $G_K$ acts solely as a convex lower bound on pure-branch averages starting from a pure input. Unrestricted mixed-input LOCC monotonicity does not hold, since resetting an independent maximally mixed $C$ tensored with a product $AB$ state to a pure state increases $G_K$ from $-\log d_C$ to $0$.

For any pure target $u$ at trace distance $\epsilon := T(\omega, u)$, combining $G_K(u) = F_K(u)$, $G_K(\omega) \le F_K(v)$, and Eq.~\eqref{eq:S_GK_cont} produces the finite-error LOCC inequality
\begin{equation}
F_K(u) - F_K(v) \le G_K(u) - G_K(\omega) \le \epsilon\log d_{\mathrm{out}} + \beta(\epsilon),
\label{eq:S_linear_err}
\end{equation}
uniformly in $K$ and independent of discarded auxiliary dimensions, with $0 \le \beta(\epsilon) \le 2$. Along any vanishing-error formation sequence Eq.~\eqref{eq:S_form} (without assuming recovery), dividing Eq.~\eqref{eq:S_linear_err} by $n_k$ for any fixed $t \ge 0$ with $K_{n_k}(t) = \lfloor 2^{n_k t}\rfloor$ yields the asymptotic transfer bound
\begin{equation}
\frac{E_{K_{n_k}(t)}(\psi_{AB}^{\otimes n_k})}{n_k}
\le \frac{E_{K_{n_k}(t)}\bigl((\Gamma_{n_k})_{AB}\bigr)}{n_k} + \bar{S}_C - S(C)_\psi + o(1),
\label{eq:S_transfer_rate}
\end{equation}
where $\bar{S}_Y := \sum_{i=1}^M r_i S(Y)_{g_i}$ ($Y = A, B, C$).

Applying the same convex-averaging step to $H_Y(\omega) := -S(Y|\bar{Y})_\omega$ ($Y \in \{A, B, C\}$), which is convex by strong subadditivity and reduces to $S(Y)_\psi$ on pure states, yields the cut-entropy bound. On refined pure branches, $S(Y)$ is nonincreasing on average because $S(Y) = S(\bar{Y})$ on every pure branch and $S$ is concave in the unchanged average marginal of the unmeasured side. Equation~\eqref{eq:S_cond_cont} therefore gives
\begin{equation}
S(Y)_u - S(Y)_v \le 2\epsilon\log d_Y^{\mathrm{out}} + \beta(\epsilon).
\label{eq:S_cut_err}
\end{equation}
Along the formation sequence Eq.~\eqref{eq:S_form}, $\log d_Y^{\mathrm{out}} = n_k\log d_Y = O(n_k)$ and $\epsilon_k \to 0$, so dividing Eq.~\eqref{eq:S_cut_err} by $n_k$ gives $S(Y)_\psi \le \bar{S}_Y$. Along the recovery sequence Eq.~\eqref{eq:S_rec}, the output logarithmic dimension obeys
\begin{equation}
\log d_Y^{\mathrm{out}} = \sum_{i=1}^{M} \tilde{m}_i(\tilde{n}_k)\log d_Y^{(i)} = O(\tilde{n}_k),
\label{eq:S_rec_logdim}
\end{equation}
with $\tilde{\epsilon}_k \to 0$, so dividing Eq.~\eqref{eq:S_cut_err} by $\tilde{n}_k$ gives $\bar{S}_Y \le S(Y)_\psi$. Combining both directions proves cut-entropy conservation $\bar{S}_Y = S(Y)_\psi$ for $Y \in \{A, B, C\}$ \cite{Bennett2000PRA}.

Next consider vanishing-error formation Eq.~\eqref{eq:S_form} of $|\chi_p\rangle$ without requiring recovery Eq.~\eqref{eq:S_rec}. Since $|\chi_p\rangle$ has cut-entropy triple $(S(A), S(B), S(C)) = (1, 1, h_2(p))$, cut conservation relaxes to nonnegative excess cut entropies
\begin{equation}
L_Y := \bar{S}_Y - S(Y)_{\chi_p} \ge 0 \qquad (Y = A, B, C).
\label{eq:S_LY_def}
\end{equation}
Let $\tau_i := t_0((g_i)_{AB})$ and $\bar{\tau} := \sum_{i=1}^M r_i \tau_i$. Let $\eta_{\mathcal{G}} \in (0, 1]$ be the finite-list constant defined in Section~\ref{sec:S4.1}, which obeys $\tau_i \le S(A)_{g_i} - \eta_{\mathcal{G}} I(A:C)_{g_i}$ for every $i$ and $n_k^{-1} E_{K_{n_k}(t)}((\Gamma_{n_k})_{AB}) \to 0$ for every fixed $t > \bar{\tau}$. Weighting $\tau_i \le S(A)_{g_i} - \eta_{\mathcal{G}} I(A:C)_{g_i}$ by $r_i \ge 0$ and substituting $\bar{S}_Y = S(Y)_{\chi_p} + L_Y$ yields
\begin{equation}
\bar{\tau} \le t_{\mathrm{s}} + (1 - \eta_{\mathcal{G}}) L_A + \eta_{\mathcal{G}} L_B - \eta_{\mathcal{G}} L_C,
\qquad
t_{\mathrm{s}} := 1 - \eta_{\mathcal{G}} h_2(p),
\label{eq:S_tau_losses}
\end{equation}
where $t_{\mathrm{s}}$ is the source threshold bound. Across the excluded region $R_{A|C}(\chi_p) < \eta_{\mathcal{G}}$ (Section~\ref{sec:S4.1}), rearranging gives $0 < t_{\mathrm{s}} < c(p)$. Since $t_0(\omega_p) = c(p)$ (Sections~\ref{sec:S4.2} and \ref{sec:S4.4}), we have $e_{\omega_p}(t_{\mathrm{s}}) > 0$. Under vanishing-error formation, Eq.~\eqref{eq:S_transfer_rate} gives $L_C \ge e_{\omega_p}(t)$ for every $t > \bar{\tau}$, hence $L_C \ge e_{\omega_p}(\bar{\tau})$ by continuity. From Eq.~\eqref{eq:S_tau_losses} and $\eta_{\mathcal{G}} L_C \ge 0$, we obtain
\begin{equation}
[\bar{\tau} - t_{\mathrm{s}}]_+ \le (1 - \eta_{\mathcal{G}}) L_A + \eta_{\mathcal{G}} L_B,
\label{eq:S_tau_slack}
\end{equation}
where $[x]_+ := \max\{x, 0\}$. Using monotonicity of $e_{\omega_p}$ when $\bar{\tau} \le t_{\mathrm{s}}$ and the $1$-Lipschitz bound Eq.~\eqref{eq:S_lipschitz} when $\bar{\tau} > t_{\mathrm{s}}$ gives
\begin{equation}
e_{\omega_p}(t_{\mathrm{s}}) \le e_{\omega_p}(\bar{\tau}) + [\bar{\tau} - t_{\mathrm{s}}]_+.
\label{eq:S_lip_combine}
\end{equation}
Inserting Eq.~\eqref{eq:S_tau_slack} and $L_C \ge e_{\omega_p}(\bar{\tau})$ into Eq.~\eqref{eq:S_lip_combine} proves the positive excess cut-entropy floor
\begin{equation}
L_A + L_B + L_C
\ge (1 - \eta_{\mathcal{G}}) L_A + \eta_{\mathcal{G}} L_B + L_C
\ge [\bar{\tau} - t_{\mathrm{s}}]_+ + e_{\omega_p}(\bar{\tau})
\ge e_{\omega_p}(t_{\mathrm{s}}) > 0.
\label{eq:S_exact_loss}
\end{equation}
Here $L_A + L_B + L_C$ sums the excess cut entropies across three overlapping bipartitions in bits per target copy, and individual cuts need not each carry positive excess. The closed-form profile Eq.~(7) (proved in Section~\ref{sec:S4.3}) evaluates $e_{\omega_p}(t_{\mathrm{s}})$ directly. Alternatively, substituting the fourth-moment bound $L_C \ge e_{\omega_p}(\bar{\tau}) \ge [1 - \bar{\tau} - p\log 9]_+/2$ (Section~\ref{sec:S4.4}) into Eq.~\eqref{eq:S_tau_losses} gives
\begin{equation}
(1 - \eta_{\mathcal{G}}) L_A + \eta_{\mathcal{G}} L_B + (2 - \eta_{\mathcal{G}}) L_C \ge \eta_{\mathcal{G}} h_2(p) - p\log 9.
\label{eq:S_bool_loss_step}
\end{equation}
Dividing Eq.~\eqref{eq:S_bool_loss_step} by $2 - \eta_{\mathcal{G}} \ge 1$ yields the explicit analytical lower bound
\begin{equation}
L_A + L_B + L_C \ge \frac{[\eta_{\mathcal{G}} h_2(p) - p\log 9]_+}{2 - \eta_{\mathcal{G}}}.
\label{eq:S_bool_loss_explicit}
\end{equation}

If we instead allow nonvanishing formation error $\epsilon_{n_k}$ along a diverging sequence $n_k \to \infty$ at cut-matched input rates ($L_A = L_B = L_C = 0$), Eq.~\eqref{eq:S_tau_losses} gives $\bar{\tau} \le t_{\mathrm{s}}$, while the three-qubit output obeys $\log d_{\mathrm{out}} = 3n_k$. Applying Eq.~\eqref{eq:S_linear_err} at any fixed $t \in (t_{\mathrm{s}}, c(p))$ together with $E_{K_{n_k}(t)}((\Gamma_{n_k})_{AB}) = o(n_k)$ gives
\begin{equation}
E_{K_{n_k}(t)}(\omega_p^{\otimes n_k}) - o(n_k) \le 3 n_k \epsilon_{n_k} + \beta(\epsilon_{n_k}).
\label{eq:S_err_step}
\end{equation}
Since $0 \le \beta(\epsilon_{n_k}) \le 2$ for every $\epsilon_{n_k} \in [0, 1]$, we have $\beta(\epsilon_{n_k})/n_k \to 0$ without assuming $\epsilon_{n_k} \to 0$. Dividing Eq.~\eqref{eq:S_err_step} by $n_k$, taking $\liminf_{k\to\infty}$, and then letting $t \downarrow t_{\mathrm{s}}$ by right continuity of $e_{\omega_p}$ yields the continuity-based error floor
\begin{equation}
\liminf_{k\to\infty} \epsilon_{n_k} \ge \frac{e_{\omega_p}(t_{\mathrm{s}})}{3} > 0,
\label{eq:S_exact_err}
\end{equation}
valid throughout $R_{A|C}(\chi_p) < \eta_{\mathcal{G}}$. Section~\ref{sec:S6.3} establishes $\lim_{k\to\infty} \epsilon_{n_k} = 1$ via a separate tripartite hypothesis-testing argument rather than sharpening the finite-block continuity modulus.

\subsection{Vanishing-Error Conversion Rates}
\label{sec:S3.4}

We conclude this section by proving Eq.~(4), the reversible profile conservation law, and their multi-resource generalization under vanishing error, complementing prior multipartite rate bounds derived from state merging and entanglement combing \cite{Streltsov2020PRL}. Section~\ref{sec:S6.1} derives the complementary lower bound of Eq.~(5) via quantum state redistribution, and Section~\ref{sec:S6.3} lifts both sides of Eq.~(5) to fixed errors strictly below unity for pure product blocks under separable channels.

Suppose deterministic channels $\Lambda_k \in \overline{\mathrm{LOCC}}$ convert $n_k \to \infty$ copies of a tripartite pure state $|\varphi\rangle$ into $m_k$ copies of a tripartite pure state $|\psi\rangle$ at limiting rate $m_k/n_k \to r > 0$, with vanishing joint trace-distance error $\epsilon_k := T(\Lambda_k(\varphi^{\otimes n_k}), \psi^{\otimes m_k}) \to 0$. Fix any budget $t \ge 0$, and define positive integers
\begin{equation}
K_k := \lfloor 2^{n_k t}\rfloor,
\qquad
\tilde{K}_k := \lfloor 2^{m_k t/r}\rfloor.
\label{eq:S_rate_Ks}
\end{equation}
Applying Eq.~\eqref{eq:S_linear_err} with $v = \varphi^{\otimes n_k}$, $u = \psi^{\otimes m_k}$, and the common integer budget $K = K_k$ (noting $\log d_{\mathrm{out}} = m_k\log d_{ABC} = O(n_k)$ and $\epsilon_k \to 0$) yields
\begin{equation}
m_k S(C)_\psi + E_{K_k}(\psi_{AB}^{\otimes m_k})
\le n_k S(C)_\varphi + E_{K_k}(\varphi_{AB}^{\otimes n_k}) + o(n_k).
\label{eq:S_rate_pre}
\end{equation}
Because an output of approximately $r n_k$ copies shares a total budget of $n_k t$ ebits, its per-copy budget is $t/r$. To replace $K_k$ by $\tilde{K}_k$ on the left-hand side, observe that $\lfloor x\rfloor \in [x/2, x]$ for every $x \ge 1$. This bounds the ratio of the two integer budgets by
\begin{equation}
\frac{\max(K_k, \tilde{K}_k)}{\min(K_k, \tilde{K}_k)}
\le 2\cdot 2^{n_k t |1 - m_k/(r n_k)|}.
\label{eq:S_rate_ratio}
\end{equation}
Combining $\lceil y\rceil \le 2y$ ($y \ge 1$) with the finite-block Schmidt-partition bound Eq.~\eqref{eq:S_EK_EL} (proved independently in Section~\ref{sec:S4.1}) gives
\begin{equation}
\bigl|E_{K_k}(\psi_{AB}^{\otimes m_k}) - E_{\tilde{K}_k}(\psi_{AB}^{\otimes m_k})\bigr|
\le \log\!\left\lceil \frac{\max(K_k, \tilde{K}_k)}{\min(K_k, \tilde{K}_k)} \right\rceil
\le 2 + n_k t\left|1 - \frac{m_k}{r n_k}\right| = o(n_k).
\label{eq:S_rate_shift}
\end{equation}
Substituting Eq.~\eqref{eq:S_rate_shift} into Eq.~\eqref{eq:S_rate_pre}, dividing by $n_k$, and letting $k \to \infty$ (using existence of the full limits $e_{\varphi_{AB}}(t)$ and $e_{\psi_{AB}}(t/r)$ proved in Section~\ref{sec:S4.1}) establishes Eq.~(4),
\begin{equation}
r\bigl[S(C)_\psi + e_{\psi_{AB}}(t/r)\bigr]
\le S(C)_\varphi + e_{\varphi_{AB}}(t)
\qquad (\forall t \ge 0),
\label{eq:S_gen_rate}
\end{equation}
together with the two analogous families obtained by cyclic permutation of $A$, $B$, and $C$.

If $|\varphi\rangle$ and $|\psi\rangle$ are reversibly interconvertible at rate $r > 0$, we apply Eq.~\eqref{eq:S_gen_rate} in reverse at rate $1/r$ and budget $t' = t/r$, obtaining
\begin{equation}
\frac{1}{r}\bigl[S(C)_\varphi + e_{\varphi_{AB}}(t)\bigr] \le S(C)_\psi + e_{\psi_{AB}}(t/r).
\label{eq:S_gen_rate_rev}
\end{equation}
Combining Eqs.~\eqref{eq:S_gen_rate} and \eqref{eq:S_gen_rate_rev} with cut-entropy conservation $S(C)_\varphi = r S(C)_\psi$ proves exact conservation of the rescaled profile,
\begin{equation}
e_{\varphi_{AB}}(t) = r\, e_{\psi_{AB}}(t/r) \quad (\forall t \ge 0),
\qquad
t_0(\varphi_{AB}) = r\, t_0(\psi_{AB}).
\label{eq:S_rev_profile}
\end{equation}
Sections~\ref{sec:S6.1} and \ref{sec:S6.3} show that the same profile equality Eq.~\eqref{eq:S_rev_profile} already follows from a single cut-preserving conversion direction without requiring recovery, even at fixed error below $1$.

The same subadditivity argument extends Eq.~\eqref{eq:S_gen_rate} to heterogeneous multi-species resource blocks without assuming additivity on the generators.

\begin{proposition}[Multi-resource profile bound]
\label{prop:S_inf_conv}
Suppose deterministic channels $\Lambda_k \in \overline{\mathrm{LOCC}}$ convert $\Gamma_{n_k}$ of Eq.~\eqref{eq:S_form} ($m_i(n_k)/n_k \to r_i \ge 0$) into $\psi^{\otimes n_k}$ with vanishing joint trace-distance error, and let $L_C := \sum_{i=1}^M r_i S(C)_{g_i} - S(C)_\psi$. Then for every $t \ge 0$,
\begin{equation}
e_{\psi_{AB}}(t)
\le L_C + \inf\Bigl\{\sum_{i=1}^M r_i e_{(g_i)_{AB}}(t_i) : t_i \ge 0,\; \sum_{i=1}^M r_i t_i \le t\Bigr\}.
\label{eq:S_inf_conv}
\end{equation}
\end{proposition}

\begin{proof}
Fix $t \ge 0$ and any nonnegative allocations $t_1, \dots, t_M \ge 0$ satisfying $\sum_{i=1}^M r_i t_i \le t$. For any $\eta > 0$, choose $\delta > 0$ small enough that $\sum_{i=1}^M r_i(t_i + \delta) < t + \eta$, and define $K_{i,k} := \lfloor 2^{m_i(n_k)(t_i + \delta)}\rfloor \ge 1$. For all sufficiently large $k$, we have $\prod_{i=1}^M K_{i,k} \le K_{n_k}(t + \eta)$. Tensor-product subadditivity of $E_K$ and Eq.~\eqref{eq:S_transfer_rate} at budget $t + \eta$ give (controlling zero-rate generators through Eq.~\eqref{eq:S_ES_range} as in Section~\ref{sec:S4.1})
\begin{equation}
e_{\psi_{AB}}(t + \eta)
\le L_C + \sum_{i=1}^M r_i e_{(g_i)_{AB}}(t_i + \delta)
\le L_C + \sum_{i=1}^M r_i e_{(g_i)_{AB}}(t_i).
\label{eq:S_inf_conv_step}
\end{equation}
Letting $\eta \downarrow 0$ by continuity of $e_{\psi_{AB}}$ and taking the infimum over all admissible allocations proves Eq.~\eqref{eq:S_inf_conv}.
\end{proof}

\section{Profile Regularity, Matrix-Norm Duality, and Counting Law}
\label{sec:S4}

Building on the finite-block monotonicity and continuity results of Section~\ref{sec:S3}, this section develops the asymptotic entanglement profile and establishes Theorems~2 and 3, the vanishing-error counting proof of Theorem~1, and Corollary~1. Section~\ref{sec:S6.3} subsequently lifts the counting law to fixed errors below unity and mixed generators. Section~\ref{sec:S4.1} proves existence, convexity, $1$-Lipschitz regularity, and the Legendre duality Eq.~(2) of $e_\rho(t)$, explains why a vanishing divergence rate alone does not imply $t_0(\rho) = E_C(\rho)$, and derives threshold subadditivity together with the weighted-average ratio bound. Section~\ref{sec:S4.2} uses tensorized $\ell^\nu \to \ell^2$ matrix norms to prove Theorem~2 and determine both LOCC exponential strong-converse thresholds for all finite-dimensional maximally correlated states. Section~\ref{sec:S4.3} solves the exact profile of binary Bell mixtures in Theorem~3 with a continuity-based matching upper bound, proves heterogeneous additivity and asymptotic linear independence of $b_p(s)$, and completes the vanishing-error counting proof of Theorem~1 alongside its continuum-cardinality corollary. Section~\ref{sec:S4.4} analyzes the scalar threshold ratio in Fig.~\ref{fig:S1_ratio}, derives the explicit rare-flip cutoff $p_*(\mathcal{G}) = e^{-2/\eta_{\mathcal{G}}}$, and records independent alternative proofs of the qubit threshold and rare-flip exclusion. Section~\ref{sec:S4.5} extends the obstruction to genuine $N$-partite GHZ-class families and verifies local-unitary convergence to $|\mathrm{GHZ}_N\rangle$, proving Corollary~1.

\subsection{Profile Regularity, Legendre Dual, and Threshold Bound}
\label{sec:S4.1}

Let $\rho$ be any density operator on $\mathcal{H}_{AB}$ and fix a budget $t \ge 0$. Because $\mathcal{C}_K \otimes \mathcal{C}_L \subseteq \mathcal{C}_{KL}$ and quantum relative entropy is additive on tensor products, the budget-dependent divergence obeys
\begin{equation}
E_{KL}(\rho \otimes \omega) \le E_K(\rho) + E_L(\omega) \qquad (\forall K, L \ge 1).
\label{eq:S_EK_prod_sub}
\end{equation}
With the floor schedule $K_n(t) := \lfloor 2^{nt}\rfloor$, the product $K_{n_1}(t) K_{n_2}(t)$ is an integer bounded above by $2^{(n_1+n_2)t}$, so $K_{n_1}(t) K_{n_2}(t) \le K_{n_1+n_2}(t)$. Monotonicity of $E_K$ in $K$ then shows that $e_n := E_{K_n(t)}(\rho^{\otimes n})$ is subadditive,
\begin{equation}
e_{n_1 + n_2}
= E_{K_{n_1+n_2}(t)}(\rho^{\otimes(n_1+n_2)})
\le E_{K_{n_1}(t) K_{n_2}(t)}(\rho^{\otimes n_1} \otimes \rho^{\otimes n_2})
\le e_{n_1} + e_{n_2}.
\label{eq:S_subadd}
\end{equation}
By Fekete's lemma \cite{Fekete1923MZ}, the full limit
\begin{equation}
e_\rho(t) := \lim_{n\to\infty} \frac{e_n}{n} = \inf_{n\ge 1} \frac{e_n}{n}
\label{eq:S_profile_lim}
\end{equation}
exists for every $t \ge 0$. At zero budget it reduces to $e_\rho(0) = E_R^\infty(\rho) := \lim_{n\to\infty} E_1(\rho^{\otimes n})/n$. For $t \ge \log\min\{d_A, d_B\}$, the set $\mathcal{C}_{K_n(t)}$ contains all states on $\mathcal{H}_{AB}^{\otimes n}$, giving $e_\rho(t) = 0$.

To establish $1$-Lipschitz regularity and equivalence of subexponential schedules, let $1 \le K \le L$ be integers and set $N_{\mathrm{blk}} := \lceil L/K \rceil$. Partition any unit vector $|\phi\rangle$ of Schmidt rank at most $L$ along its Schmidt decomposition into $N_{\mathrm{blk}}$ pairwise orthogonal unnormalized vectors $|\phi\rangle = \sum_{j=1}^{N_{\mathrm{blk}}} |\phi_j\rangle$ (allowing zero vectors if fewer groups suffice), each having Schmidt rank at most $K$. Because these groups are pairwise orthogonal and sum to $|\phi\rangle$, their squared norms sum to unity. Hence the convex mixture
\begin{equation}
\tau_\phi := \sum_{j :\,|\phi_j\rangle \neq 0} \langle\phi_j|\phi_j\rangle \frac{|\phi_j\rangle\langle\phi_j|}{\langle\phi_j|\phi_j\rangle}
= \sum_{j=1}^{N_{\mathrm{blk}}} |\phi_j\rangle\langle\phi_j|
\label{eq:S_tau_phi}
\end{equation}
belongs to $\mathcal{C}_K$. For every test vector $|\chi\rangle$, Cauchy-Schwarz yields
\begin{equation}
|\langle\chi|\phi\rangle|^2
= \Bigl|\sum_{j=1}^{N_{\mathrm{blk}}} \langle\chi|\phi_j\rangle\Bigr|^2
\le N_{\mathrm{blk}} \sum_{j=1}^{N_{\mathrm{blk}}} |\langle\chi|\phi_j\rangle|^2
= N_{\mathrm{blk}} \langle\chi|\tau_\phi|\chi\rangle,
\label{eq:S_part_op}
\end{equation}
establishing the operator inequality $|\phi\rangle\langle\phi| \le N_{\mathrm{blk}}\,\tau_\phi$. Taking convex combinations shows that every $\sigma_L \in \mathcal{C}_L$ obeys $\sigma_L \le N_{\mathrm{blk}}\,\tau_K$ for some $\tau_K \in \mathcal{C}_K$. For any $u \in (0, 1)$, their full-rank smoothings satisfy
\begin{equation}
(1 - u)\sigma_L + u\frac{\mathbb{I}}{d_{AB}} \le N_{\mathrm{blk}}\!\left[(1 - u)\tau_K + u\frac{\mathbb{I}}{d_{AB}}\right].
\label{eq:S_smooth_blk}
\end{equation}
Applying operator monotonicity of the logarithm to Eq.~\eqref{eq:S_smooth_blk}, letting $u \downarrow 0$, and taking the infimum over finite-divergence $\sigma_L \in \mathcal{C}_L$ proves
\begin{equation}
0 \le E_K(\rho) - E_L(\rho) \le \log\left\lceil \frac{L}{K} \right\rceil.
\label{eq:S_EK_EL}
\end{equation}
Two properties follow directly. Setting $K = 1$ and $L = K_n \ge 1$ on $\rho^{\otimes n}$ shows that every subexponential schedule $\log K_n = o(n)$ converges to $E_R^\infty(\rho)$. For $0 \le t_1 \le t_2$, setting $K = \lfloor 2^{n t_1}\rfloor$ and $L = \lfloor 2^{n t_2}\rfloor$ obeys $\lceil L/K\rceil \le 4\cdot 2^{n(t_2 - t_1)}$, so dividing Eq.~\eqref{eq:S_EK_EL} by $n$ proves that $e_\rho(t)$ is nonincreasing and $1$-Lipschitz,
\begin{equation}
0 \le e_\rho(t_1) - e_\rho(t_2) \le t_2 - t_1 \qquad (0 \le t_1 \le t_2).
\label{eq:S_lipschitz}
\end{equation}
For rational weights $\theta = a/(a + b)$ with positive integers $a$ and $b$, block sharing obeys $K_{ak}(t_1) K_{bk}(t_2) \le K_{(a+b)k}(\theta t_1 + (1 - \theta)t_2)$. Passing to the limit gives
\begin{equation}
e_\rho\bigl(\theta t_1 + (1 - \theta)t_2\bigr) \le \theta e_\rho(t_1) + (1 - \theta)e_\rho(t_2).
\label{eq:S_prof_convex}
\end{equation}
Continuity Eq.~\eqref{eq:S_lipschitz} extends Eq.~\eqref{eq:S_prof_convex} to all $\theta \in [0, 1]$, establishing convexity of $e_\rho(t)$.

To compare full profile shapes below their thresholds rather than threshold values alone, define for each slope parameter $s \in (0, 1)$ the finite-block functional
\begin{equation}
B_s(\rho) := \min_{K \ge 1}\bigl\{E_K(\rho) + s\log K\bigr\}.
\label{eq:S_Bs_def}
\end{equation}
Since $E_K(\rho) = 0$ for all $K \ge d_{\min}$, the minimum is attained on $1 \le K \le d_{\min}$. Selecting optimal ranks $K$ for $\rho$ and $L$ for $\omega$ gives
\begin{equation}
B_s(\rho \otimes \omega) \le E_{KL}(\rho \otimes \omega) + s\log(KL) \le B_s(\rho) + B_s(\omega),
\label{eq:S_Bs_subadd}
\end{equation}
so Fekete's lemma guarantees existence of the regularized supporting-line intercept $b_\rho(s) := \lim_{n\to\infty} n^{-1} B_s(\rho^{\otimes n})$. Evaluating $B_s(\rho^{\otimes n})$ at $K = \lfloor 2^{nt}\rfloor$ gives $b_\rho(s) \le e_\rho(t) + st$ for every $t \ge 0$, hence $b_\rho(s) \le \inf_{t \ge 0}\{e_\rho(t) + st\}$. Conversely, for any fixed integers $n, K \ge 1$, set $t := (\log K)/n$ so that $K_n(t) = K$ holds identically. The infimum representation Eq.~\eqref{eq:S_profile_lim} then gives
\begin{equation}
\inf_{u \ge 0}\bigl\{e_\rho(u) + su\bigr\}
\le e_\rho(t) + st
\le \frac{E_K(\rho^{\otimes n}) + s\log K}{n}.
\label{eq:S_Bs_leg_conv}
\end{equation}
Minimizing Eq.~\eqref{eq:S_Bs_leg_conv} over $K \ge 1$ and letting $n \to \infty$ proves Eq.~(2). Conversely, the entire curve $e_\rho(t)$ is recovered from $b_\rho(s)$ via the Legendre inversion
\begin{equation}
e_\rho(t) = \sup_{0 < s < 1}\bigl\{b_\rho(s) - st\bigr\} \qquad (\forall t \ge 0).
\label{eq:S_inversion}
\end{equation}
Indeed, convexity, monotonicity, and Eq.~\eqref{eq:S_lipschitz} imply that $e_\rho$ admits a supporting line of slope in $[-1, 0]$ at every $t > 0$ (without assuming differentiability), while slope $-1$ supports $e_\rho$ at $t = 0$. Since the minimization defining $b_\rho(s)$ restricts to the compact interval $t \in [0, \log d_{\min}]$ for all $s \in [0, 1]$, continuity in $s$ allows both endpoint slopes to be approached from the open interval $(0, 1)$.

Recall that the asymptotic entanglement cost $E_C(\rho_{AB})$ is the infimum rate of Bell pairs per copy needed to prepare $\rho_{AB}^{\otimes n}$ under bipartite LOCC with vanishing trace-distance error \cite{Hayden2001JPA,Buscemi2011PRL}. It can differ from the asymptotic zero-error entanglement cost $\lim_{n\to\infty} n^{-1}\log\operatorname{SN}(\rho^{\otimes n})$ defined via Eq.~\eqref{eq:S_SN_def}, whose single-copy version is strongly nonadditive \cite{Yue2019JMP}. Define the first zero $t_0(\rho) := \inf\{t \ge 0 : e_\rho(t) = 0\}$, which is attained by continuity. Equation~\eqref{eq:S_lipschitz} between $0$ and $t_0(\rho)$ gives $E_R^\infty(\rho) \le t_0(\rho)$. Conversely, for any $t > E_C(\rho)$, deterministic LOCC dilution from $\lfloor nt'\rfloor$ Bell pairs at an intermediate rate $t' \in (E_C(\rho), t)$ produces states in $\mathcal{C}_{K_n(t)}$ approaching $\rho^{\otimes n}$ in trace distance, so Eq.~\eqref{eq:S_EK_cont} forces $e_\rho(t) = 0$. Letting $t \downarrow E_C(\rho)$ yields
\begin{equation}
E_R^\infty(\rho) \le t_0(\rho) \le E_C(\rho) \le E_F(\rho),
\label{eq:S_t0_sandwich}
\end{equation}
while Section~\ref{sec:S2.2} proves $t_0(\rho) \le E_F(\rho)$ directly without dilution. Notice why proving the reverse inequality $t_0(\rho) \ge E_C(\rho)$ requires an independent converse rather than Pinsker's inequality. A vanishing divergence rate $n^{-1} E_{K_n(t)}(\rho^{\otimes n}) \to 0$ still permits sublinear divergence $D(\rho^{\otimes n}\|\sigma_n) = o(n)$ rather than vanishing total divergence. For instance, if a reference state assigns probability $1/n$ to an event carrying probability $1$ under the target, the total relative entropy is $\log n$ bits. Its per-copy rate $(\log n)/n$ vanishes even though the trace distance $1 - 1/n$ tends to $1$. Equating $t_0(\rho_{AB})$ with $E_C(\rho_{AB})$ for maximally correlated states in Section~\ref{sec:S4.2} therefore requires bounding coherent multi-copy overlaps directly.

We now prove threshold subadditivity and the weighted-average ratio bound used to certify an explicit rare-flip exclusion interval. Set $\tau_i := t_0((g_i)_{AB})$ and $\bar{\tau} := \sum_{i=1}^M r_i \tau_i$. Fix $t > \bar{\tau}$ and choose a slack $\delta > 0$ such that $\sum_{i=1}^M r_i(\tau_i + \delta) < t$. Along a formation sequence Eq.~\eqref{eq:S_form}, define $K_{i,k} := \lfloor 2^{m_i(n_k)(\tau_i + \delta)}\rfloor \ge 1$. For all sufficiently large $k$, we have $\prod_{i=1}^M K_{i,k} \le K_{n_k}(t)$, so subadditivity Eq.~\eqref{eq:S_EK_prod_sub} gives
\begin{equation}
\frac{E_{K_{n_k}(t)}\bigl((\Gamma_{n_k})_{AB}\bigr)}{n_k}
\le \sum_{i=1}^{M} \frac{E_{K_{i,k}}\bigl((g_i)_{AB}^{\otimes m_i(n_k)}\bigr)}{n_k}.
\label{eq:S_src_subadd}
\end{equation}
For each generator with $r_i > 0$, $m_i(n_k) \to \infty$ sends its summand to $r_i e_{(g_i)_{AB}}(\tau_i + \delta) = 0$. For each generator with $r_i = 0$, Eq.~\eqref{eq:S_ES_range} bounds its summand by $[m_i(n_k)/n_k]\log(d_A^{(i)} d_B^{(i)}) \to 0$. Since $M$ is finite,
\begin{equation}
\lim_{k\to\infty} \frac{E_{K_{n_k}(t)}\bigl((\Gamma_{n_k})_{AB}\bigr)}{n_k} = 0 \qquad (\forall t > \bar{\tau}).
\label{eq:S_src_vanish_tau}
\end{equation}
Under reversible generation, cut-entropy conservation ($\bar{S}_C = S(C)_\psi$) turns Eq.~\eqref{eq:S_transfer_rate} into $e_{\psi_{AB}}(t) = 0$ for every $t > \bar{\tau}$, proving $t_0(\psi_{AB}) \le \sum_{i=1}^M r_i \tau_i$ without assuming additivity on the generators \cite{Shor2004CMP,Hastings2009NP}. (Section~\ref{sec:S6.3} derives the identical bound under fixed errors below $1$.)

For any pure state with $I(A:C)_\psi > 0$, the difference $S(A)_\psi - t_0(\psi_{AB})$ measures the bipartite entanglement deficit on $AB$ that must be supported through correlations with $C$. Normalizing by $I(A:C)_\psi$ defines the rate-independent threshold ratio
\begin{equation}
R_{A|C}(\psi) := \frac{S(A)_\psi - t_0(\psi_{AB})}{I(A:C)_\psi}.
\label{eq:S_RAC_def}
\end{equation}
Combining Eqs.~\eqref{eq:S_J_pos} and \eqref{eq:S_t0_sandwich} gives $S(A)_{g_i} - \tau_i \ge J(A|C)_{g_i} > 0$ whenever $I(A:C)_{g_i} > 0$. Moreover, every separable state $\sigma = \sum_j \theta_j \alpha_j \otimes \beta_j \in \mathcal{C}_1(A^n:B^n)$ obeys $\sigma \le \mathbb{I}_{A^n} \otimes \sigma_{B^n}$ \cite{Horodecki1999PRA}. Applying operator monotonicity of the logarithm to full-rank separable states yields
\begin{align}
D\bigl((g_i)_{AB}^{\otimes n} \,\|\, \sigma\bigr)
&\ge -n S(C)_{g_i} - \mathrm{Tr}\!\left[(g_i)_{AB}^{\otimes n}\bigl(\mathbb{I}_{A^n} \otimes \log\sigma_{B^n}\bigr)\right] \nonumber \\
&= n\bigl[S(B)_{g_i} - S(C)_{g_i}\bigr] + D\bigl((g_i)_B^{\otimes n} \,\|\, \sigma_{B^n}\bigr)
\ge n\bigl[S(A)_{g_i} - I(A:C)_{g_i}\bigr],
\label{eq:S_red_lower}
\end{align}
using $S(B) - S(C) = S(A) - I(A:C)$ from Eq.~\eqref{eq:S_MI_pure}. Dividing by $n$ and invoking $E_R^\infty \le t_0$ proves $0 < J(A|C)_{g_i}/I(A:C)_{g_i} \le R_{A|C}(g_i) \le 1$ for every correlated generator, while $S(A)_{g_i} - \tau_i \ge 0$ holds for uncorrelated generators with $I(A:C)_{g_i} = 0$. Because cut-entropy conservation implies $\sum_{i=1}^M r_i I(A:C)_{g_i} = I(A:C)_\psi > 0$, at least one active generator satisfies $I(A:C)_{g_i} > 0$. Define the nonnegative weights $w_i := r_i I(A:C)_{g_i}/I(A:C)_\psi$ over correlated generators, which sum to $1$. Subtracting $t_0(\psi_{AB}) \le \sum_{i=1}^M r_i \tau_i$ from $S(A)_\psi = \sum_{i=1}^M r_i S(A)_{g_i}$ gives the weighted-average lower bound
\begin{equation}
R_{A|C}(\psi) \ge \sum_{i : I(A:C)_{g_i} > 0} w_i R_{A|C}(g_i) \ge \eta_{\mathcal{G}} > 0,
\qquad
\eta_{\mathcal{G}} := \min\!\left(\{1\} \cup \bigl\{R_{A|C}(g_i) : I(A:C)_{g_i} > 0\bigr\}\right) \in (0, 1].
\label{eq:S_weighted_avg}
\end{equation}
In addition, Eq.~\eqref{eq:S_weighted_avg} implies $\tau_i \le S(A)_{g_i} - \eta_{\mathcal{G}} I(A:C)_{g_i}$ for every generator $i$ (correlated or uncorrelated), justifying Eq.~\eqref{eq:S_tau_losses}.

\subsection{Proof of Theorem~2 and Strong-Converse Thresholds}
\label{sec:S4.2}

We now prove Theorem~2 and determine the LOCC exponential strong-converse distillation and formation thresholds for every finite-dimensional maximally correlated bipartite state
\begin{equation}
\rho_{AB} = \sum_{i,j=1}^{d} a_{ij}|ii\rangle\langle jj| = V a V^\dagger,
\qquad
V|j\rangle := |jj\rangle_{AB} \quad (j = 1, \dots, d),
\label{eq:S_mc_def}
\end{equation}
where $a = (a_{ij})$ is a $d \times d$ density matrix and $V : \mathbb{C}^d \to \mathbb{C}^d \otimes \mathbb{C}^d$ is the correlated-subspace isometry. Notice that $\rho_A = \rho_B = \Delta(a) := \sum_{j=1}^d a_{jj}|j\rangle\langle j|$ and $S(\rho_{AB}) = S(a)$, so the coherent information equals $S(\rho_A) - S(\rho_{AB}) = S(\Delta a) - S(a)$. The exponential overlap estimates in Eqs.~\eqref{eq:S_support_L} through \eqref{eq:S_bhatt_master} use natural logarithms via
\begin{equation}
D_{\mathrm{nat}}(\rho\|\sigma) := (\ln 2) D(\rho\|\sigma),
\qquad
H_{\mathrm{nat}}(|x|^2) := -\sum_{j=1}^{d} |x_j|^2 \ln |x_j|^2,
\label{eq:S_nats_conv}
\end{equation}
and convert back to bits when evaluating $E_K$, $e_{\rho_{AB}}$, and $t_0$.

\paragraph{Diagonal-amplitude norm bound.}
Consider any $n$-copy unit vector $|w\rangle \in (\mathbb{C}^d)^{\otimes n} \otimes (\mathbb{C}^d)^{\otimes n}$ of Schmidt rank at most $K$. Expanding $|w\rangle = \sum_{I,J=1}^{d_n} (C_w)_{IJ}|I\rangle_{A^n}|J\rangle_{B^n}$ with $d_n := d^n$, its $d_n \times d_n$ coefficient matrix $C_w$ satisfies $\|C_w\|_F := \sqrt{\mathrm{Tr}(C_w^\dagger C_w)} = 1$ and $k_0 := \operatorname{rank}(C_w) \le \min\{K, d_n\}$. Define the diagonal-amplitude vector
\begin{equation}
\mathbf{d} := (V^\dagger)^{\otimes n}|w\rangle = \bigl((C_w)_{11}, \dots, (C_w)_{d_n d_n}\bigr)^\top \in \mathbb{C}^{d_n}.
\label{eq:S_diag_vec_def}
\end{equation}
Even at small rank $K$, the vector $\mathbf{d}$ can be dense across all $d_n$ coordinates. Its Euclidean norm obeys $\|\mathbf{d}\|_2^2 = \sum_J |(C_w)_{JJ}|^2 \le \|C_w\|_F^2 = 1$. To bound $\|\mathbf{d}\|_1$, choose a diagonal unitary $U$ such that $U_{JJ} (C_w)_{JJ} = |(C_w)_{JJ}| \ge 0$ for every $J$. Writing the singular value decomposition $C_w = W \Sigma V_0^\dagger$ with nonzero singular values $\sigma_1 \ge \dots \ge \sigma_{k_0} > 0$, the unitary matrix $Y := V_0^\dagger U W$ satisfies $|Y_{kk}| \le 1$, so Cauchy-Schwarz gives the trace-norm bound
\begin{equation}
\|\mathbf{d}\|_1 = |\mathrm{Tr}(U C_w)| \le \sum_{k=1}^{k_0} |Y_{kk}|\sigma_k \le \sum_{k=1}^{k_0} \sigma_k = \|C_w\|_* \le \sqrt{k_0}\,\|C_w\|_F \le \sqrt{K}.
\label{eq:S_diag_l1}
\end{equation}
For any exponent $\nu \in [1, 2]$, set $\theta := 2/\nu - 1 \in [0, 1]$. For $\nu \in (1, 2)$, applying H\"{o}lder's inequality with conjugate exponents $1/(\nu\theta)$ and $2/[\nu(1 - \theta)]$ to $|d_J|^\nu = |d_J|^{\nu\theta}|d_J|^{\nu(1 - \theta)}$ interpolates the $\ell^\nu$ norm between $\|\mathbf{d}\|_1$ and $\|\mathbf{d}\|_2$ (with equality in the interpolation step at $\nu = 1$ and $\nu = 2$), yielding
\begin{equation}
\|\mathbf{d}\|_\nu^2 \le \|\mathbf{d}\|_1^{2\theta}\|\mathbf{d}\|_2^{2(1-\theta)} \le K^{2/\nu - 1} \qquad (1 \le \nu \le 2).
\label{eq:S_diag_lr}
\end{equation}
Equation~\eqref{eq:S_diag_lr} holds even when $|w\rangle$ has arbitrary support outside $\operatorname{ran}(V^{\otimes n})$.

\paragraph{Exact tensorization of induced $\ell^\nu \to \ell^2$ norms.}
For any finite complex matrix $X$ and $1 \le \nu \le 2$, define the induced norm
\begin{equation}
\|X\|_{\nu\to 2} := \sup_{x \neq 0} \frac{\|Xx\|_2}{\|x\|_\nu}.
\label{eq:S_induced_def}
\end{equation}
Multiplicativity of real $\ell^p \to \ell^q$ norms for $1 \le p \le q$ is proved in Theorem~4.11 of Ref.~\cite{Bhattiprolu2023SICOMP}. For completeness in the complex setting used here, let $X_1$ and $X_2$ be finite complex matrices. Reshape an input vector into a matrix $x_{ij}$ and set $y_{i\ell} := \sum_j (X_2)_{\ell j} x_{ij}$ and $z_{k\ell} := \sum_i (X_1)_{ki} y_{i\ell}$. Applying the norm bound of $X_1$ columnwise, Minkowski's inequality in $\ell^{2/\nu}$ (valid since $2/\nu \ge 1$) to $v_\ell^{(i)} := |y_{i\ell}|^\nu$, and the norm bound of $X_2$ rowwise yields
\begin{align}
\|z\|_2
&= \left(\sum_\ell \sum_k |z_{k\ell}|^2\right)^{1/2}
\le \|X_1\|_{\nu\to 2}\left[\sum_\ell \left(\sum_i |y_{i\ell}|^\nu\right)^{2/\nu}\right]^{1/2} \nonumber \\
&\le \|X_1\|_{\nu\to 2}\left[\sum_i \left(\sum_\ell |y_{i\ell}|^2\right)^{\nu/2}\right]^{1/\nu}
\le \|X_1\|_{\nu\to 2}\|X_2\|_{\nu\to 2}\|x\|_\nu.
\label{eq:S_tensor_norm}
\end{align}
Tensor products of single-factor norm maximizers attain the reverse inequality, proving $\|X_1 \otimes X_2\|_{\nu\to 2} = \|X_1\|_{\nu\to 2}\|X_2\|_{\nu\to 2}$. By induction,
\begin{equation}
\Bigl\|\bigotimes_{j=1}^{n} X_j\Bigr\|_{\nu\to 2} = \prod_{j=1}^{n} \|X_j\|_{\nu\to 2} \qquad (1 \le \nu \le 2,\; n \ge 1).
\label{eq:S_tensor_power}
\end{equation}
For any single-copy matrix $X$ on $\mathbb{C}^d$, define the positive weighted observable supported on $\operatorname{ran}(V^{\otimes n})$ by
\begin{equation}
W_n(X) := V^{\otimes n}(X^\dagger X)^{\otimes n}(V^\dagger)^{\otimes n}.
\label{eq:S_Wn_def}
\end{equation}
For every unit vector $|w\rangle$ of Schmidt rank at most $K$, combining Eqs.~\eqref{eq:S_diag_lr} and \eqref{eq:S_tensor_power} bounds $\langle w|W_n(X)|w\rangle = \|X^{\otimes n}\mathbf{d}\|_2^2$ above by $\|X\|_{\nu\to 2}^{2n} K^{2/\nu - 1}$. By convexity, every $\sigma \in \mathcal{C}_K$ obeys
\begin{equation}
\mathrm{Tr}\bigl[\sigma W_n(X)\bigr] \le \|X\|_{\nu\to 2}^{2n}\, K^{2/\nu - 1} \qquad (1 \le \nu \le 2).
\label{eq:S_WM_mixed}
\end{equation}

\paragraph{Unified Hoeffding-overlap bound and proof of Theorem~2.}
Let $L = \sum_{k=1}^d \lambda_k |\phi_k\rangle\langle\phi_k|$ be any Hermitian operator on $\mathbb{C}^d$ whose expectation never exceeds the correlated-basis entropy of pure states,
\begin{equation}
\langle x|L|x\rangle \le H_{\mathrm{nat}}(|x|^2) \qquad (\forall x \in \mathbb{C}^d,\; \|x\|_2 = 1),
\label{eq:S_support_L}
\end{equation}
with mean $\mu := \mathrm{Tr}(a L)$ under $a$ and spectral range $\Delta_L := \lambda_{\max}(L) - \lambda_{\min}(L)$. Fix any $\epsilon \in (0, 1]$ and set $\nu_\epsilon := 2/(1 + \epsilon) \in [1, 2)$, so $2/\nu_\epsilon - 1 = \epsilon$. For any unit vector $x \in \mathbb{C}^d$ with probabilities $q_j := |x_j|^2$, convexity of $\exp(\cdot)$ gives by Jensen's inequality
\begin{equation}
\sum_{j:\,q_j>0} q_j^{1/(1+\epsilon)}
= \sum_{j:\,q_j>0} q_j \exp\!\left(-\frac{\epsilon}{1+\epsilon}\ln q_j\right)
\ge \exp\!\left(\frac{\epsilon}{1+\epsilon} H_{\mathrm{nat}}(|x|^2)\right).
\label{eq:S_renyi_jensen}
\end{equation}
Taking natural logarithms and multiplying by $1 + \epsilon$ produces the denominator lower bound
\begin{equation}
\ln\|x\|_{\nu_\epsilon}^2 = (1+\epsilon)\ln\!\left(\sum_{j=1}^d q_j^{1/(1+\epsilon)}\right) \ge \epsilon H_{\mathrm{nat}}(|x|^2).
\label{eq:S_denom_exact}
\end{equation}
For the numerator, Hoeffding's lemma \cite{Hoeffding1963JASA} states that any real random variable $Y \in [\lambda_{\min}(L), \lambda_{\max}(L)]$ satisfies $\ln\mathbb{E}[e^{\eta Y}] \le \eta\mathbb{E}[Y] + \eta^2\Delta_L^2/8$ for all $\eta \in \mathbb{R}$. Applying this with $\eta = \epsilon$ to the spectral distribution of $L$ in state $|x\rangle\langle x|$ and combining with Eqs.~\eqref{eq:S_support_L} and \eqref{eq:S_denom_exact} cancels the linear term in $\epsilon$,
\begin{equation}
\ln\frac{\|e^{\epsilon L/2} x\|_2^2}{\|x\|_{\nu_\epsilon}^2}
= \ln\langle x|e^{\epsilon L}|x\rangle - \ln\|x\|_{\nu_\epsilon}^2
\le \epsilon\bigl[\langle x|L|x\rangle - H_{\mathrm{nat}}(|x|^2)\bigr] + \frac{\epsilon^2\Delta_L^2}{8}
\le \frac{\epsilon^2\Delta_L^2}{8}.
\label{eq:S_single_norm}
\end{equation}
Taking the supremum over unit vectors $x$ yields $2\ln\|e^{\epsilon L/2}\|_{\nu_\epsilon\to 2} \le \epsilon^2\Delta_L^2/8$. Setting $W_{\epsilon,n} := W_n(e^{\epsilon L/2})$, Eq.~\eqref{eq:S_WM_mixed} bounds every $\sigma \in \mathcal{C}_K$ by
\begin{equation}
\mathrm{Tr}(\sigma W_{\epsilon,n}) \le K^\epsilon \exp\!\left(\frac{n\epsilon^2\Delta_L^2}{8}\right).
\label{eq:S_Weps_mixed}
\end{equation}

Now measure $\rho_{AB}^{\otimes n}$ and any $\sigma \in \mathcal{C}_K$ using the projective measurement formed by the product eigenprojectors
\begin{equation}
\Pi_{\mathbf{k}} := V^{\otimes n}|\phi_{\mathbf{k}}\rangle\langle\phi_{\mathbf{k}}|(V^\dagger)^{\otimes n} \qquad \bigl(\mathbf{k} \in \{1, \dots, d\}^n\bigr)
\label{eq:S_meas_proj}
\end{equation}
together with the orthogonal complement $\mathbb{I} - \sum_{\mathbf{k}} \Pi_{\mathbf{k}}$, obtaining classical distributions $P$ and $Q$. Let $w_{\mathbf{k}} := \exp(\epsilon\sum_{j=1}^n \lambda_{k_j}) > 0$ be the eigenvalues of $W_{\epsilon,n}$ on $\operatorname{ran}(V^{\otimes n})$. Since $P$ vanishes on the orthogonal complement, the classical Bhattacharyya overlap $B(P, Q) := \sum_{\mathbf{k}} \sqrt{P_{\mathbf{k}} Q_{\mathbf{k}}}$ obeys by Cauchy-Schwarz
\begin{equation}
B(P, Q)^2
= \left(\sum_{\mathbf{k}} \sqrt{\frac{P_{\mathbf{k}}}{w_{\mathbf{k}}}}\sqrt{Q_{\mathbf{k}} w_{\mathbf{k}}}\right)^2
\le \left(\sum_{\mathbf{k}} \frac{P_{\mathbf{k}}}{w_{\mathbf{k}}}\right)\left(\sum_{\mathbf{k}} Q_{\mathbf{k}} w_{\mathbf{k}}\right)
= \bigl[\mathrm{Tr}(a e^{-\epsilon L})\bigr]^n \mathrm{Tr}(\sigma W_{\epsilon,n}).
\label{eq:S_bhatt_cs}
\end{equation}
Applying Hoeffding's lemma with $\eta = -\epsilon$ to the spectral distribution of $L$ under $a$ yields
\begin{equation}
\bigl[\mathrm{Tr}(a e^{-\epsilon L})\bigr]^n \le \exp\!\left(-n\epsilon\mu + \frac{n\epsilon^2\Delta_L^2}{8}\right).
\label{eq:S_hoeff_target}
\end{equation}
Combining Eqs.~\eqref{eq:S_Weps_mixed}, \eqref{eq:S_bhatt_cs}, and \eqref{eq:S_hoeff_target} gives the unified overlap bound for all $n, K \ge 1$ and $\epsilon \in (0, 1]$,
\begin{equation}
B(P, Q)^2 \le \exp\!\left[-\epsilon(n\mu - \ln K) + \frac{n\epsilon^2\Delta_L^2}{4}\right].
\label{eq:S_bhatt_master}
\end{equation}

Equation~\eqref{eq:S_bhatt_master} yields both parts of Theorem~2 directly. First, for relative entropy, data processing \cite{Lindblad1975CMP} and Jensen's inequality for $-\ln x$ give the variational bound
\begin{equation}
D_{\mathrm{nat}}(P\|Q) \ge \sum_{\mathbf{k}} P_{\mathbf{k}}\ln w_{\mathbf{k}} - \ln\sum_{\mathbf{k}} Q_{\mathbf{k}} w_{\mathbf{k}}.
\label{eq:S_var_D}
\end{equation}
Combining Eq.~\eqref{eq:S_var_D} with Eq.~\eqref{eq:S_Weps_mixed} yields the finite-block bound in bits
\begin{equation}
E_K(\rho_{AB}^{\otimes n})
\ge \epsilon\left[\frac{n\mu}{\ln 2} - \log K - \frac{n\epsilon\Delta_L^2}{8\ln 2}\right]_+
\qquad \bigl(n, K \ge 1,\; \epsilon \in (0, 1]\bigr).
\label{eq:S_mc_finite}
\end{equation}
Setting $K = \lfloor 2^{nt}\rfloor$, dividing by $n$, and letting $n \to \infty$ gives
\begin{equation}
e_{\rho_{AB}}(t) \ge \epsilon\left[\frac{\mu}{\ln 2} - t - \frac{\epsilon\Delta_L^2}{8\ln 2}\right]_+.
\label{eq:S_mc_prof_lo}
\end{equation}
Whenever $t < \mu/\ln 2$, choosing a sufficiently small fixed $\epsilon > 0$ makes $e_{\rho_{AB}}(t) > 0$, proving $t_0(\rho_{AB}) \ge \mu/\ln 2$. Second, for trace distance, data processing and $\min(u, v) \le \sqrt{uv}$ give
\begin{equation}
1 - T(\rho_{AB}^{\otimes n}, \sigma) \le 1 - T(P, Q) = \sum_{\mathbf{k}} \min(P_{\mathbf{k}}, Q_{\mathbf{k}}) \le B(P, Q).
\label{eq:S_td_bhatt}
\end{equation}
Whenever $0 \le t < \mu/\ln 2$ and $\sigma \in \mathcal{C}_{\lfloor 2^{nt}\rfloor}$, setting $\epsilon := \min\{1, 2(\mu - t\ln 2)/(\Delta_L^2 + 1)\} > 0$ bounds the exponent of $B(P, Q)^2$ in Eq.~\eqref{eq:S_bhatt_master} above by $-n\epsilon(\mu - t\ln 2)/2$ independently of $\sigma$. Taking square roots yields exponential convergence with $\gamma_0 := \epsilon(\mu - t\ln 2)/4 > 0$,
\begin{equation}
\inf_{\sigma \in \mathcal{C}_{\lfloor 2^{nt}\rfloor}} T(\rho_{AB}^{\otimes n}, \sigma) \ge 1 - e^{-\gamma_0 n}.
\label{eq:S_mc_exp_td}
\end{equation}

To identify the supremum over $L$ with $E_F(\rho_{AB})$, observe that every pure-state decomposition of $\rho_{AB} = V a V^\dagger$ is supported inside $\operatorname{ran} V$. Each pure component therefore has the form $V|x_\alpha\rangle = \sum_j (x_\alpha)_j |jj\rangle_{AB}$ with entanglement entropy $H_{\mathrm{nat}}(|x_\alpha|^2)/\ln 2$, giving
\begin{equation}
\mathcal{F}(a) := E_F(\rho_{AB})\ln 2
= \inf\Bigl\{\sum_\alpha p_\alpha H_{\mathrm{nat}}(|x_\alpha|^2) : a = \sum_\alpha p_\alpha |x_\alpha\rangle\langle x_\alpha|\Bigr\}.
\label{eq:S_roof_def}
\end{equation}
Let $\mathcal{D}_d$ be the compact convex set of $d \times d$ density matrices and $\mathcal{P}_d$ its compact subset of pure states $|x\rangle\langle x|$. Since $h(|x\rangle\langle x|) := H_{\mathrm{nat}}(|x|^2)$ is continuous on $\mathcal{P}_d$, its graph $\Gamma_h := \{(\pi, h(\pi)) : \pi \in \mathcal{P}_d\}$ is compact, and Carath\'{e}odory's theorem guarantees compactness of $\operatorname{conv}(\Gamma_h)$. Therefore the epigraph
\begin{equation}
\operatorname{epi}(\mathcal{F}) = \operatorname{conv}(\Gamma_h) + \bigl(\{0\} \times [0, \infty)\bigr)
\label{eq:S_epi_closed}
\end{equation}
is closed and convex, meaning $\mathcal{F}$ is convex and lower semicontinuous on $\mathcal{D}_d$. By Hahn-Banach separation (Fenchel-Moreau duality), $\mathcal{F}(a)$ equals the supremum of all affine functionals $\tau \mapsto \mathrm{Tr}(\tau A_0) + c_0$ lying below $\mathcal{F}$ on $\mathcal{D}_d$, equivalently below $h$ on $\mathcal{P}_d$. Absorbing $c_0$ into $L := A_0 + c_0\mathbb{I}$ establishes
\begin{equation}
E_F(\rho_{AB})\ln 2
= \sup\Bigl\{\mathrm{Tr}(a L) : L = L^\dagger,\; \langle x|L|x\rangle \le H_{\mathrm{nat}}(|x|^2)\ \forall \|x\|_2 = 1\Bigr\}.
\label{eq:S_convex_dual}
\end{equation}
Taking the supremum of $t_0(\rho_{AB}) \ge \mathrm{Tr}(a L)/\ln 2$ gives $t_0(\rho_{AB}) \ge E_F(\rho_{AB})$. Combining with Eq.~\eqref{eq:S_t0_sandwich} proves Eq.~(6), $t_0(\rho_{AB}) = E_C(\rho_{AB}) = E_F(\rho_{AB})$, strengthening the known equality $E_C = E_F$ for maximally correlated states \cite{Vidal2002PRL,Winter2016PRL}. For any fixed $0 \le t < E_F(\rho_{AB})$, Eq.~\eqref{eq:S_convex_dual} provides an admissible $L$ with $\mu = \mathrm{Tr}(a L) > t\ln 2$, completing the exponential strong converse of Theorem~2. Consequently, consider any bipartite LOCC dilution protocol using Schmidt-rank budgets $K_n$ obeying $\limsup_{n\to\infty} (\log K_n)/n < E_F(\rho_{AB})$. Picking any fixed $t \in (\limsup_n (\log K_n)/n,\, E_F(\rho_{AB}))$ shows that both $1 - T(\rho_{AB}^{\otimes n}, \sigma_n)$ and the squared Uhlmann fidelity $F(\rho, \sigma) := (\mathrm{Tr}\sqrt{\sqrt{\rho}\,\sigma\sqrt{\rho}})^2$ (reducing to Eq.~\eqref{eq:S_sq_fid_def} when one state is pure) \cite{Fuchs1999IEEE},
\begin{equation}
F(\rho_{AB}^{\otimes n}, \sigma_n) \le 1 - T(\rho_{AB}^{\otimes n}, \sigma_n)^2 \le 2\bigl[1 - T(\rho_{AB}^{\otimes n}, \sigma_n)\bigr],
\label{eq:S_uhlmann_exp}
\end{equation}
decay exponentially in $n$.

\paragraph{Exponential converse for distillation.}
Define the dephased separable state $\sigma_{\mathrm{dep}} := V\Delta(a)V^\dagger \in \mathcal{C}_1$. Because $a \ge 0$, every $2 \times 2$ principal minor obeys $|a_{jk}|^2 \le a_{jj} a_{kk}$, so any vanishing diagonal entry $a_{jj} = 0$ forces the entire $j$-th row and column of $a$ to vanish. Hence $\ker(\Delta(a)) \subseteq \ker(a)$ and
\begin{equation}
\operatorname{supp}(\rho_{AB}) \subseteq \operatorname{supp}(\sigma_{\mathrm{dep}}).
\label{eq:S_supp_dep}
\end{equation}
For every $\alpha \in (1, 2]$, the Petz R\'{e}nyi relative entropy
\begin{equation}
D_\alpha(\rho_{AB}\|\sigma_{\mathrm{dep}}) := \frac{1}{\alpha - 1}\log\mathrm{Tr}\bigl(\rho_{AB}^\alpha \sigma_{\mathrm{dep}}^{1-\alpha}\bigr)
\label{eq:S_petz_def}
\end{equation}
is finite (evaluating negative powers on $\operatorname{supp}(\sigma_{\mathrm{dep}})$), additive on tensor products, monotone under quantum channels \cite{Petz1986RMP}, and converges as $\alpha \downarrow 1$ to
\begin{equation}
D(\rho_{AB} \| \sigma_{\mathrm{dep}}) = D\bigl(a \,\|\, \Delta(a)\bigr) = S(\Delta a) - S(a) = S(\rho_A) - S(\rho_{AB}).
\label{eq:S_mc_relent}
\end{equation}
Consider any sequence of bipartite LOCC distillation protocols $\Lambda_n$ targeting maximally entangled states $\Phi_{M_n}$ of Schmidt rank $M_n$ at rate $\liminf_{n\to\infty} (\log M_n)/n > S(\rho_A) - S(\rho_{AB})$. Set $f_n := \mathrm{Tr}[\Phi_{M_n}\Lambda_n(\rho_{AB}^{\otimes n})]$ and $q_n := \mathrm{Tr}[\Phi_{M_n}\Lambda_n(\sigma_{\mathrm{dep}}^{\otimes n})]$. Since $S(\rho_A) - S(\rho_{AB}) \ge 0$, we have $M_n \ge 2$ for all sufficiently large $n$. Because $\Lambda_n(\sigma_{\mathrm{dep}}^{\otimes n})$ is separable, $q_n \le 1/M_n \le 1/2 < 1$. If $f_n = 0$, Eq.~\eqref{eq:S_mc_distill_sc} below holds trivially. If $f_n > 0$, finiteness of $n D_\alpha(\rho_{AB}\|\sigma_{\mathrm{dep}})$ forces $q_n > 0$ under data processing for the binary test $\{\Phi_{M_n}, \mathbb{I} - \Phi_{M_n}\}$. Dropping the nonnegative failure term $(1 - f_n)^\alpha (1 - q_n)^{1-\alpha}$ then gives
\begin{equation}
n D_\alpha(\rho_{AB} \| \sigma_{\mathrm{dep}})
\ge \frac{1}{\alpha - 1}\log\!\left(f_n^\alpha q_n^{1-\alpha}\right)
\ge \frac{\alpha}{\alpha - 1}\log f_n + \log M_n.
\label{eq:S_renyi_distill}
\end{equation}
Rearranging Eq.~\eqref{eq:S_renyi_distill} and applying Eq.~\eqref{eq:S_fvdg} recovers the exponential distillation converse \cite{OgawaNagaoka2000IEEE},
\begin{equation}
1 - T\!\left(\Lambda_n(\rho_{AB}^{\otimes n}),\, \Phi_{M_n}\right)
\le f_n
\le 2^{-\frac{\alpha - 1}{\alpha}\left[\log M_n - n D_\alpha(\rho_{AB} \| \sigma_{\mathrm{dep}})\right]}.
\label{eq:S_mc_distill_sc}
\end{equation}
Fixing $\alpha \in (1, 2]$ close enough to $1$ so that $D_\alpha(\rho_{AB}\|\sigma_{\mathrm{dep}}) < \liminf_{n\to\infty} (\log M_n)/n$ proves exponential decay of $f_n$ and $1 - T$. Since the hashing inequality achieves this distillation rate under one-way LOCC \cite{Devetak2005PRSA} (with matched second-order fixed-error expansions in Ref.~\cite{Fang2019IEEE}), while entanglement dilution achieves $E_F(\rho_{AB})$ \cite{Vidal2002PRL,Winter2016PRL}, the LOCC exponential strong-converse distillation and formation thresholds of every finite-dimensional maximally correlated state are
\begin{equation}
E_{d,\mathrm{LOCC}}^{\exp(\dagger)}(\rho_{AB}) = S(\rho_A) - S(\rho_{AB}),
\qquad
E_{c,\mathrm{LOCC}}^{\exp(\dagger)}(\rho_{AB}) = E_F(\rho_{AB}).
\label{eq:S_mc_strong_irrev}
\end{equation}
These two thresholds coincide on pure maximally correlated states and on fully dephased states, and separate strictly whenever $E_F(\rho_{AB}) > S(\rho_A) - S(\rho_{AB})$ \cite{Winter2016PRL,Kondra2026Preprint}. For the binary Bell mixture $\omega_p$, Section~\ref{sec:S4.4} verifies $1 - h_2(p) < c(p)$ throughout $(0, 1/2)$. Even though $\operatorname{supp}(\omega_p) = \operatorname{span}\{|00\rangle, |11\rangle\}$ contains the product state $|00\rangle$, causing the support-projector formation bound of Ref.~\cite{Kondra2026Preprint} to vanish identically, Eq.~\eqref{eq:S_mc_strong_irrev} establishes strict exponential separation across the entire interval.

\subsection{Exact Two-Qubit Profile and Counting Proof}
\label{sec:S4.3}

While Theorem~2 fixes the endpoint threshold $t_0(\omega_p) = c(p)$, separating linearly dependent rate vectors and bounding conversion rates below $c(p)$ require information about the interior profile shape (Section~\ref{sec:S6.4} also provides a shorter counting proof without solving the full interior curve). We now specialize Eq.~\eqref{eq:S_WM_mixed} to the binary Bell mixture $\omega_p = (1 - p)\Phi_+ + p\Phi_- = V a_p V^\dagger$ ($0 < p < 1/2$, with $a_p = (1 - p)|+\rangle\langle +| + p|-\rangle\langle -|$). We construct a matching reference state in $\mathcal{C}_{K_n(t)}$ via typical truncation, paired bit-flip dephasing, and uniform continuity, prove Theorem~3, and complete the vanishing-error counting proof of Theorem~1 via spectator substitution.

\paragraph{Exact evaluation of $b_p(s) := b_{\omega_p}(s)$.}
Fix $0 < p < 1/2$, set $\xi := 1 - 2p \in (0, 1)$, and fix any slope weight $s \in (0, 1)$. Define the norm exponent $\nu := 2/(1 + s) \in (1, 2)$, so $2/\nu - 1 = s$. Consider the scalar equation
\begin{equation}
z^{\nu - 1} = \frac{\xi - z}{1 - \xi z},
\qquad
z \in (0, \xi).
\label{eq:S_z_eq}
\end{equation}
On $(0, \xi)$, the left-hand side increases strictly from $0$ to $\xi^{\nu - 1}$ while the right-hand side decreases strictly from $\xi$ to $0$. Thus Eq.~\eqref{eq:S_z_eq} has a unique root $z \in (0, \xi)$, equivalently $\xi = (z + z^{\nu - 1})/(1 + z^\nu)$. Define
\begin{equation}
q := \frac{z^\nu}{1 + z^\nu} \in \left(0, \frac{1}{2}\right),
\qquad
\lambda := \frac{p}{1 - p}\left(\frac{1 + z}{1 - z}\right)^2.
\label{eq:S_q_lambda}
\end{equation}
Since $0 < z < 1$ and $0 < \nu - 1 < 1$, we have $z^{\nu - 1} > z$, which yields
\begin{equation}
\xi - \frac{2z}{1 + z^2}
= \frac{z + z^{\nu - 1}}{1 + z^\nu} - \frac{2z}{1 + z^2}
= \frac{(z^{\nu - 1} - z)(1 - z^2)}{(1 + z^\nu)(1 + z^2)} > 0.
\label{eq:S_lambda_lt_1}
\end{equation}
Rearranging Eq.~\eqref{eq:S_lambda_lt_1} gives $(1 - \xi)(1 + z)^2 < (1 + \xi)(1 - z)^2$, confirming $0 < \lambda < 1$. Define the single-qubit weight matrix (weighting $|\Phi_\pm\rangle$ asymmetrically) and $n$-copy observable
\begin{equation}
X_\lambda := |+\rangle\langle +| + \sqrt{\lambda}\,|-\rangle\langle -|,
\qquad
W_n(X_\lambda) := V^{\otimes n}(X_\lambda^2)^{\otimes n}(V^\dagger)^{\otimes n}.
\label{eq:S_Xlam_def}
\end{equation}
Set $|\Phi_0\rangle := |\Phi_+\rangle$ and $|\Phi_1\rangle := |\Phi_-\rangle$, and measure $\omega_p^{\otimes n}$ and any $\sigma \in \mathcal{C}_K$ in the occupied Bell-phase basis $|B_v\rangle := \bigotimes_{j=1}^n |\Phi_{v_j}\rangle$ ($v \in \{0, 1\}^n$) together with its orthogonal complement. Writing $|v|$ for the Hamming weight of $v$, this yields probabilities $P_v := p^{|v|}(1 - p)^{n - |v|}$ and $Q_v := \langle B_v|\sigma|B_v\rangle$. Data processing \cite{Lindblad1975CMP}, Jensen's inequality for $-\log x$, and Eq.~\eqref{eq:S_WM_mixed} yield
\begin{equation}
D(\omega_p^{\otimes n} \| \sigma)
\ge \sum_{v \in \{0,1\}^n} P_v\log\frac{P_v}{Q_v}
\ge n p\log\lambda - \log\mathrm{Tr}\bigl[\sigma W_n(X_\lambda)\bigr]
\ge n\bigl(p\log\lambda - 2\log\|X_\lambda\|_{\nu\to 2}\bigr) - s\log K.
\label{eq:S_bp_lower_step}
\end{equation}
Taking the infimum over $\sigma \in \mathcal{C}_K$, minimizing over $K \ge 1$, dividing by $n$, and letting $n \to \infty$ gives
\begin{equation}
b_p(s) \ge p\log\lambda - 2\log\|X_\lambda\|_{\nu\to 2}.
\label{eq:S_bp_lower}
\end{equation}

To evaluate $\|X_\lambda\|_{\nu\to 2}$ analytically, normalize any nonzero input vector up to symmetry as $(1, y e^{i\theta})^\top$ with $0 \le y \le 1$. Because $0 < \lambda < 1$, the squared output norm
\begin{equation}
\bigl\|X_\lambda(1, y e^{i\theta})^\top\bigr\|_2^2 = \frac{1}{2}\bigl[(1 + \lambda)(1 + y^2) + 2(1 - \lambda)y\cos\theta\bigr]
\label{eq:S_Xlam_phase}
\end{equation}
is maximized at $\cos\theta = 1$. Setting $\eta_\lambda := (1 - \lambda)/(1 + \lambda) \in (0, 1)$, we maximize the smooth ratio
\begin{equation}
G_{\lambda,\nu}(y) := \frac{(1 + y)^2 + \lambda(1 - y)^2}{2(1 + y^\nu)^{2/\nu}},
\qquad
\frac{1}{2}\frac{d}{dy}\ln G_{\lambda,\nu}(y) = \frac{\eta_\lambda(1 - y^\nu) - (y^{\nu - 1} - y)}{(1 + y^2 + 2\eta_\lambda y)(1 + y^\nu)}.
\label{eq:S_g_deriv}
\end{equation}
Define $\phi_\nu(y) := (y^{\nu - 1} - y)/(1 - y^\nu)$ on $(0, 1)$. Substituting $y = e^{-u}$ ($u > 0$) gives
\begin{equation}
\phi_\nu(e^{-u}) = \frac{\sinh[(2 - \nu)u/2]}{\sinh(\nu u/2)}.
\label{eq:S_phi_sinh}
\end{equation}
Because $(d/dw)(w\coth w) = (\sinh w\cosh w - w)/\sinh^2 w > 0$ for all $w > 0$ and $0 < (2 - \nu)/2 < \nu/2$, the logarithmic derivative of $\phi_\nu(e^{-u})$ with respect to $u$ is strictly negative. Hence $\phi_\nu(y)$ increases strictly on $(0, 1)$. Substituting $1 - p = (1 + \xi)/2$, $p = (1 - \xi)/2$, and $\xi = (z + z^{\nu - 1})/(1 + z^\nu)$ into $\eta_\lambda$ cancels the common factor $1 - z^2 > 0$ and yields $\eta_\lambda = \phi_\nu(z)$. Therefore $y = z$ is the unique global maximizer of $G_{\lambda,\nu}$ on $[0, 1]$, giving
\begin{equation}
\ell_\lambda^2 := \|X_\lambda\|_{\nu\to 2}^2 = G_{\lambda,\nu}(z) = \frac{(1 + z)^2}{2(1 - p)(1 + z^\nu)^{2/\nu}}.
\label{eq:S_L_exact}
\end{equation}
Inserting Eqs.~\eqref{eq:S_q_lambda} and \eqref{eq:S_L_exact} into Eq.~\eqref{eq:S_bp_lower} establishes the lower bound
\begin{equation}
b_p(s) \ge p\log\lambda - 2\log\ell_\lambda
= 1 - h_2(p) + \frac{2}{\nu}\log(1 + z^\nu) - 2(1 - p)\log(1 + z) - 2p\log(1 - z).
\label{eq:S_bp_formula_lo}
\end{equation}

We now construct a matching reference state in $\mathcal{C}_{K_n(t)}$ proving equality in Eq.~\eqref{eq:S_bp_formula_lo}. The norm optimizer carries two complementary probability laws in the Hadamard and computational bases. Define the normalized vectors
\begin{equation}
x := \frac{(1, z)^\top}{(1 + z^\nu)^{1/\nu}},
\qquad
y := \frac{X_\lambda x}{\ell_\lambda},
\label{eq:S_xy_opt}
\end{equation}
which satisfy $\|x\|_\nu = 1$ and $\|y\|_2 = 1$. Direct evaluation gives $\langle +|y\rangle = \sqrt{1 - p}$ and $\langle -|y\rangle = \sqrt{p}$. Let $H_{\mathrm{Had}}$ denote the single-qubit Hadamard matrix and set $|v_H\rangle := H_{\mathrm{Had}}^{\otimes n}|v\rangle$ ($v \in \{0, 1\}^n$), so that $V^{\otimes n}|v_H\rangle = |B_v\rangle$. After weighting, the product vector $y^{\otimes n}$ reproduces the exact target probabilities $|\langle v_H|y^{\otimes n}\rangle|^2 = P_v$. Before weighting, the $\nu$-th powers of the computational entries of $x^{\otimes n}$ define the product probability law $R_k := |(x^{\otimes n})_k|^\nu = q^{|k|}(1 - q)^{n - |k|}$ over $k \in \{0, 1\}^n$.

Fix any $\delta > 0$, define the typical computational set $T_n$ and integer Schmidt-number budget $K_n$ by
\begin{equation}
T_n := \Bigl\{k \in \{0, 1\}^n : 2^{-n[h_2(q) + \delta]} \le R_k \le 2^{-n[h_2(q) - \delta]}\Bigr\},
\qquad
K_n := \bigl\lfloor 2^{n[h_2(q) + 2\delta]}\bigr\rfloor,
\label{eq:S_Tn_def}
\end{equation}
and let $u_n$ denote the restriction of $x^{\otimes n}$ to $T_n$. By the weak law of large numbers, $R(T_n^c) \to 0$, so $\|u_n - x^{\otimes n}\|_\nu^\nu = R(T_n^c) \to 0$. Hence $T_n$ is nonempty and $\|u_n\|_2 > 0$ for all sufficiently large $n$. The support size obeys $|T_n| \le 2^{n[h_2(q) + \delta]} \le K_n$ for all sufficiently large $n$. Using $2/\nu = 1 + s$, the squared Euclidean norm of $u_n$ satisfies
\begin{equation}
\|u_n\|_2^2 = \sum_{k \in T_n} R_k^{2/\nu} = \sum_{k \in T_n} R_k^{1 + s} \le 2^{-ns[h_2(q) - \delta]}.
\label{eq:S_un_l2}
\end{equation}
Define $Y_n := X_\lambda^{\otimes n} u_n / \ell_\lambda^n$. By exact tensorization Eq.~\eqref{eq:S_tensor_power}, $\|Y_n - y^{\otimes n}\|_2 \le \|u_n - x^{\otimes n}\|_\nu \to 0$, so $\|Y_n\|_2 \to 1$. Define the normalized filtered Bell-phase distribution and Bell-diagonal state
\begin{equation}
\widehat{P}_v := \frac{|\langle v_H|Y_n\rangle|^2}{\|Y_n\|_2^2},
\qquad
\widehat{\omega}_n := \sum_{v \in \{0,1\}^n} \widehat{P}_v |B_v\rangle\langle B_v|.
\label{eq:S_omega_hat}
\end{equation}
Because $Y_n/\|Y_n\|_2 \to y^{\otimes n}$ in Euclidean norm and $|y^{\otimes n}\rangle\langle y^{\otimes n}|$ has Bell-phase diagonal $P_v$, contractivity of trace distance under dephasing gives $T(\widehat{\omega}_n, \omega_p^{\otimes n}) \to 0$. Since $|v|/n \in [0, 1]$, this implies $n^{-1}\sum_v \widehat{P}_v |v| \to p$.

Now form the normalized pure state $|\varphi_n\rangle := V^{\otimes n} u_n / \|u_n\|_2$, whose Schmidt rank is at most $|T_n| \le K_n$. For every binary string $\mathbf{w} \in \{0, 1\}^n$, the local unitary $(X_A \otimes X_B)^{\otimes \mathbf{w}}$ (applying Pauli $X$ to both qubits in positions with $w_j = 1$) preserves $\mathcal{C}_{K_n}$ and acts diagonally on Bell-phase vectors as
\begin{equation}
(X_A \otimes X_B)^{\otimes \mathbf{w}}|B_v\rangle = (-1)^{\mathbf{w}\cdot v}|B_v\rangle.
\label{eq:S_paired_flips}
\end{equation}
Averaging $|\varphi_n\rangle\langle\varphi_n|$ uniformly over $\mathbf{w} \in \{0, 1\}^n$ cancels all off-diagonal entries in the Bell-phase basis, yielding a Bell-diagonal state $\tilde{\sigma}_n \in \mathcal{C}_{K_n}$ that commutes with $\widehat{\omega}_n$ and has eigenvalues
\begin{equation}
\tilde{Q}_v = |\langle B_v|\varphi_n\rangle|^2 = \frac{|\langle v_H|u_n\rangle|^2}{\|u_n\|_2^2} = \frac{\ell_\lambda^{2n} \lambda^{-|v|} \|Y_n\|_2^2\,\widehat{P}_v}{\|u_n\|_2^2}.
\label{eq:S_Qtilde}
\end{equation}
Thus $\operatorname{supp}(\widehat{\omega}_n) = \operatorname{supp}(\tilde{\sigma}_n)$ automatically, and evaluating the commuting divergence directly gives
\begin{equation}
E_{K_n}(\widehat{\omega}_n)
\le D(\widehat{\omega}_n \| \tilde{\sigma}_n)
= \log\|u_n\|_2^2 - 2n\log\ell_\lambda - \log\|Y_n\|_2^2 + (\log\lambda)\sum_{v \in \{0,1\}^n} \widehat{P}_v |v|.
\label{eq:S_D_hat_direct}
\end{equation}
Because $T(\widehat{\omega}_n, \omega_p^{\otimes n}) \to 0$ on dimension $4^n$, uniform continuity Eq.~\eqref{eq:S_EK_cont} of the optimized functional $E_{K_n}$ gives $E_{K_n}(\omega_p^{\otimes n}) \le E_{K_n}(\widehat{\omega}_n) + o(n)$. Substituting Eq.~\eqref{eq:S_un_l2} into Eq.~\eqref{eq:S_D_hat_direct}, dividing by $n$, and letting $n \to \infty$ yields
\begin{equation}
e_{\omega_p}\bigl(h_2(q) + 2\delta\bigr) \le p\log\lambda - 2\log\ell_\lambda - s\bigl[h_2(q) - \delta\bigr].
\label{eq:S_profile_upper_delta}
\end{equation}
Letting $\delta \downarrow 0$ by continuity of $e_{\omega_p}$ gives $b_p(s) \le e_{\omega_p}(h_2(q)) + s h_2(q) \le p\log\lambda - 2\log\ell_\lambda$. Matching Eq.~\eqref{eq:S_bp_formula_lo} proves exact equality for both $b_p(s)$ and $e_{\omega_p}(h_2(q))$,
\begin{equation}
b_p(s) = 1 - h_2(p) + \frac{2}{\nu}\log(1 + z^\nu) - 2(1 - p)\log(1 + z) - 2p\log(1 - z),
\qquad
e_{\omega_p}\bigl(h_2(q)\bigr) = b_p(s) - s h_2(q).
\label{eq:S_bp_exact}
\end{equation}

\paragraph{Closed-form profile Eq.~(7), heterogeneous additivity, and $s \uparrow 1$ asymptotics.}
At fixed $z \in (0, 1)$, the left-hand side of Eq.~\eqref{eq:S_z_eq} decreases with $\nu$ while the right-hand side decreases with $z$, so the unique root $z$ increases strictly with $\nu$. Expressing $q = z(\xi - z)/(1 - z^2)$ yields $dq/dz = [\xi(1 + z^2) - 2z]/(1 - z^2)^2 > 0$ by Eq.~\eqref{eq:S_lambda_lt_1}. As $\nu$ increases continuously from $1$ to $2$, $z$ moves continuously from $0$ to the root of $\xi = 2z/(1 + z^2)$, so $q = z^\nu/(1 + z^\nu)$ sweeps $(0, 1/2 - \sqrt{p(1 - p)})$ and $t := h_2(q)$ covers the entire interior $(0, c(p))$. Eliminating $z^\nu = q/(1 - q)$ from $\xi = (z + z^\nu/z)/(1 + z^\nu)$ gives $(1 - q)z^2 - \xi z + q = 0$. Since $\nu < 2$ implies $z^2 < z^\nu = q/(1 - q)$, $z$ is the smaller positive root
\begin{equation}
z = \frac{2q}{\xi + \sqrt{\xi^2 - 4q(1 - q)}}.
\label{eq:S_z_quad}
\end{equation}
Using $h_2(q) = \log(1 + z^\nu) - q\nu\log z$ and $s = 2/\nu - 1$ transforms
\begin{equation}
\frac{2}{\nu}\log(1 + z^\nu) - s h_2(q)
= h_2(q) + \frac{2}{\nu}\bigl[\log(1 + z^\nu) - h_2(q)\bigr]
= t + 2q\log z.
\label{eq:S_elim_nu}
\end{equation}
Substituting Eq.~\eqref{eq:S_elim_nu} into Eq.~\eqref{eq:S_bp_exact} proves Eq.~(7) of Theorem~3,
\begin{equation}
e_{\omega_p}(t) = 1 - h_2(p) + t - 2(1 - p)\log(1 + z) - 2p\log(1 - z) + 2q\log z \qquad \bigl(0 < t < c(p)\bigr),
\label{eq:S_exact_profile_sm}
\end{equation}
with $e_{\omega_p}(0) = 1 - h_2(p)$ and $e_{\omega_p}(t) = 0$ for $t \ge c(p)$.

For any fixed finite list $\{p_j\}_{j=1}^J$ and heterogeneous witness product $\Omega_n := \bigotimes_{j=1}^J \omega_{p_j}^{\otimes m_j(n)}$ ($m_j(n)/n \to u_j \ge 0$), fix $s \in (0, 1)$ and let $X_{\lambda_j}$ be the optimal weight matrix for $p_j$ at the common exponent $\nu = 2/(1 + s)$ with norm $\ell_j := \|X_{\lambda_j}\|_{\nu\to 2}$. By heterogeneous norm tensorization Eq.~\eqref{eq:S_tensor_power},
\begin{equation}
\Bigl\|\bigotimes_{j=1}^{J} X_{\lambda_j}^{\otimes m_j(n)}\Bigr\|_{\nu\to 2} = \prod_{j=1}^{J} \ell_j^{m_j(n)}.
\label{eq:S_hetero_norm}
\end{equation}
Repeating Eq.~\eqref{eq:S_bp_lower_step} with the product observable $\bigotimes_{j=1}^J W_{m_j(n)}(X_{\lambda_j})$ yields $E_K(\Omega_n) \ge \sum_j m_j(n) b_{p_j}(s) - s\log K$ for every $K \ge 1$, hence $B_s(\Omega_n) \ge \sum_j m_j(n) b_{p_j}(s)$. Combining with subadditivity Eq.~\eqref{eq:S_Bs_subadd} (and controlling zero-rate species by Eq.~\eqref{eq:S_ES_range}) proves exact heterogeneous additivity on witness products,
\begin{equation}
\lim_{n\to\infty} \frac{1}{n} B_s(\Omega_n) = \sum_{j=1}^{J} u_j b_{p_j}(s) \qquad \bigl(\forall s \in (0, 1)\bigr).
\label{eq:S_hetero_add}
\end{equation}

Next, set $\delta := \nu - 1 = (1 - s)/(1 + s) \downarrow 0$ as $s \uparrow 1$, so $1/\delta = (1 + s)/(1 - s) = 2/(1 - s) - 1$. From Eq.~\eqref{eq:S_z_eq}, $z^\delta = (\xi - z)/(1 - \xi z) \le \xi$, so $z \le \xi^{1/\delta}$ decays exponentially in $1/\delta$. Taking natural logarithms gives $\ln z = \delta^{-1}\ln\xi + O(z/\delta)$, whence
\begin{equation}
z = \xi^{1/\delta}\bigl[1 + o(1)\bigr] = \xi^{-1}\xi^{2/(1 - s)}\bigl[1 + o(1)\bigr],
\qquad
z^\nu = z\frac{\xi - z}{1 - \xi z} = \xi z + O(z^2).
\label{eq:S_z_asymp}
\end{equation}
Expanding Eq.~\eqref{eq:S_bp_exact} in powers of $z$ gives $(2/\nu)\log(1 + z^\nu) = [2\xi/(\nu\ln 2)]z + O(z^2)$ and $-2(1 - p)\log(1 + z) - 2p\log(1 - z) = -(2\xi/\ln 2)z + O(z^2)$. Because $z$ decays exponentially in $1/(1 - s)$, we have $z^2 = o((1 - s)z)$. Collecting linear terms and using $2(1 - 1/\nu) = 1 - s$ cancels $\xi$ against $\xi^{-1}$ in Eq.~\eqref{eq:S_z_asymp}, yielding
\begin{equation}
1 - h_2(p) - b_p(s)
= \frac{2\xi}{\ln 2}\left(1 - \frac{1}{\nu}\right) z + O(z^2)
= \frac{1 - s}{\ln 2}(1 - 2p)^{2/(1 - s)}\bigl[1 + o(1)\bigr],
\label{eq:S_bp_asymp}
\end{equation}
completing the proof of Theorem~3.

\paragraph{Vanishing-error counting proof of Theorem~1.}
First observe that partial trace preserves $\mathcal{C}_K$. Discarding a second bipartite pair $A_2 B_2$ from a state $\sigma \in \mathcal{C}_K(A_1 A_2 : B_1 B_2)$ is equivalent to measuring $A_2$ and $B_2$ in local orthonormal bases and averaging the conditional states on $A_1 B_1$. Since each branch undergoes local Kraus operators that cannot raise pure-state Schmidt rank, $\mathrm{Tr}_{A_2 B_2}(\mathcal{C}_K) \subseteq \mathcal{C}_K(A_1 : B_1)$. Data processing of $D$ gives $E_K(\rho_1) \le E_K(\rho_1 \otimes \rho_2)$ for every $K \ge 1$, hence
\begin{equation}
B_s(\rho_1) \le B_s(\rho_1 \otimes \rho_2) \le B_s(\rho_1) + B_s(\rho_2).
\label{eq:S_Bs_mono_sub}
\end{equation}

Now suppose a finite list $\mathcal{G} = \{|g_1\rangle, \dots, |g_M\rangle\}$ reversibly generates $M + 1$ distinct witnesses $|\chi_{p_1}\rangle, \dots, |\chi_{p_{M+1}}\rangle$ ($0 < p_1 < \dots < p_{M+1} < 1/2$) at rate vectors $\mathbf{r}_1, \dots, \mathbf{r}_{M+1} \in \mathbb{R}_+^M$, possibly along independent diverging sequences in every direction. Combine all $N_{\mathrm{sp}} := 2M + 1$ species into the labeled tuple
\begin{equation}
\Psi = (\psi_1, \dots, \psi_{N_{\mathrm{sp}}}) := (g_1, \dots, g_M, \chi_{p_1}, \dots, \chi_{p_{M+1}}),
\label{eq:S_labeled_tuple}
\end{equation}
keeping separate coordinates even if a generator equals a witness. Set $\rho_\ell := (\psi_\ell)_{AB}$ and $D_\ell := \log(d_A^{(\ell)} d_B^{(\ell)})$. For any integer multiplicity vector $\mathbf{m} \in \mathbb{Z}_+^{N_{\mathrm{sp}}}$, define the heterogeneous marginal product
\begin{equation}
\rho(\mathbf{m}) := \bigotimes_{\ell=1}^{N_{\mathrm{sp}}} \rho_\ell^{\otimes m_\ell}.
\label{eq:S_rho_m_def}
\end{equation}
Because $0 \le B_s(\rho_\ell) \le E_1(\rho_\ell) \le D_\ell$, changing counts one copy at a time with Eq.~\eqref{eq:S_Bs_mono_sub} gives the Lipschitz estimate
\begin{equation}
\bigl|B_s\bigl(\rho(\mathbf{m})\bigr) - B_s\bigl(\rho(\mathbf{m}')\bigr)\bigr|
\le \sum_{\ell=1}^{N_{\mathrm{sp}}} D_\ell |m_\ell - m'_\ell|.
\label{eq:S_Bs_count_lip}
\end{equation}
For any proportion vector $\mathbf{x} \in \mathbb{R}_+^{N_{\mathrm{sp}}}$, set $\rho_n(\mathbf{x}) := \rho(\lfloor n\mathbf{x}\rfloor)$ with componentwise floor rounding. Replacing floors by ceilings yields subadditivity in $n$ via the ceiling inequality
\begin{equation}
\lceil(n_1 + n_2)x_\ell\rceil \le \lceil n_1 x_\ell\rceil + \lceil n_2 x_\ell\rceil
\label{eq:S_ceil_sub}
\end{equation}
and Eq.~\eqref{eq:S_Bs_mono_sub}. By Fekete's lemma and Eq.~\eqref{eq:S_Bs_count_lip}, the heterogeneous regularized intercept
\begin{equation}
\bar{b}_s(\mathbf{x}) := \lim_{n\to\infty} \frac{1}{n} B_s\bigl(\rho_n(\mathbf{x})\bigr)
\label{eq:S_bbar_def}
\end{equation}
exists for every $\mathbf{x} \in \mathbb{R}_+^{N_{\mathrm{sp}}}$ and $s \in (0, 1)$, is Lipschitz continuous, and agrees for every integer sequence obeying $\mathbf{m}(n) = n\mathbf{x} + o(n)$ (including along subsequences). Note the distinction among the three intercepts in Table~\ref{tab:S_notation}, where $B_s(\rho)$ is finite-block, $b_\rho(s)$ is the single-species limit, and $\bar{b}_s(\mathbf{x})$ is the heterogeneous marginal limit. Moreover, $\bar{b}_s$ is positively homogeneous, $\bar{b}_s(\gamma\mathbf{x}) = \gamma\bar{b}_s(\mathbf{x})$ for $\gamma \ge 0$, first for positive integers along subsequences $kn$, then for positive rationals, and finally for all real $\gamma \ge 0$ by continuity.

Pad each $\mathbf{r}_j \in \mathbb{R}_+^M$ with zeros on the $M + 1$ witness coordinates to embed it in $\mathbb{R}_+^{N_{\mathrm{sp}}}$, and let $\mathbf{e}_j \in \mathbb{R}_+^{N_{\mathrm{sp}}}$ select one copy of $|\chi_{p_j}\rangle$. Fix any $\mathbf{x} \in \mathbb{R}_+^{N_{\mathrm{sp}}}$ and $j \in \{1, \dots, M + 1\}$. Along the formation sequence $n_k \to \infty$ of $|\chi_{p_j}\rangle$, let $\Gamma_{n_k}^{(j)} := \bigotimes_{i=1}^M g_i^{\otimes m_i^{(j)}(n_k)}$ ($m_i^{(j)}(n_k)/n_k \to r_{j,i}$) be the supply converted into $\chi_{p_j}^{\otimes n_k}$ by $\Lambda_k \in \overline{\mathrm{LOCC}}$. Append an untouched tensor factor (spectator block),
\begin{equation}
\Gamma_{n_k}^{\mathrm{sp}}(\mathbf{x}) := \bigotimes_{\ell=1}^{N_{\mathrm{sp}}} \psi_\ell^{\otimes \lfloor n_k x_\ell \rfloor},
\label{eq:S_spectator_blk}
\end{equation}
and apply $\mathrm{id} \otimes \Lambda_k \in \overline{\mathrm{LOCC}}$ to $v_k := \Gamma_{n_k}^{\mathrm{sp}}(\mathbf{x}) \otimes \Gamma_{n_k}^{(j)}$. This approximates $u_k := \Gamma_{n_k}^{\mathrm{sp}}(\mathbf{x}) \otimes \chi_{p_j}^{\otimes n_k}$ with unchanged vanishing trace-distance error $\epsilon_k \to 0$ and output logarithmic dimension $O(n_k)$. Choosing $K_*$ minimizing $B_s((v_k)_{AB})$, adding $s\log K_*$ to both sides of Eq.~\eqref{eq:S_linear_err}, and noting that $S(C)$ of the untouched spectators cancels identically while $S(C)_{\Gamma_{n_k}^{(j)}} - n_k S(C)_{\chi_{p_j}} = o(n_k)$ by cut conservation gives
\begin{equation}
B_s\bigl((u_k)_{AB}\bigr) \le B_s\bigl((v_k)_{AB}\bigr) + o(n_k).
\label{eq:S_Bs_spectator}
\end{equation}
Dividing by $n_k$ and letting $k \to \infty$ yields $\bar{b}_s(\mathbf{x} + \mathbf{e}_j) \le \bar{b}_s(\mathbf{x} + \mathbf{r}_j)$. Repeating the same argument along the independent recovery sequence $\tilde{n}_k \to \infty$ of $|\chi_{p_j}\rangle$ gives $\bar{b}_s(\mathbf{x} + \mathbf{r}_j) \le \bar{b}_s(\mathbf{x} + \mathbf{e}_j)$. Positive homogeneity establishes the spectator substitution identity
\begin{equation}
\bar{b}_s(\mathbf{x} + \gamma\mathbf{e}_j) = \bar{b}_s(\mathbf{x} + \gamma\mathbf{r}_j) \qquad (\forall \mathbf{x} \in \mathbb{R}_+^{N_{\mathrm{sp}}},\; \gamma \ge 0),
\label{eq:S_bbar_replace}
\end{equation}
requiring neither protocol synchronization nor additivity on the unknown generators. (Sections~\ref{sec:S6.1} and \ref{sec:S6.3} derive Eq.~\eqref{eq:S_bbar_replace} from a single cut-preserving direction and extend both reversible and unidirectional counting to fixed errors strictly below $1$.)

Since $M + 1$ vectors $\mathbf{r}_1, \dots, \mathbf{r}_{M+1}$ in $\mathbb{R}^M$ are linearly dependent, separating positive and negative coefficients produces distinct nonnegative vectors $\mathbf{u}, \mathbf{v} \in \mathbb{R}_+^{M+1}$ obeying
\begin{equation}
\sum_{j=1}^{M+1} u_j \mathbf{r}_j = \sum_{j=1}^{M+1} v_j \mathbf{r}_j =: \mathbf{y}.
\label{eq:S_lin_dep_uv}
\end{equation}
Applying Eq.~\eqref{eq:S_bbar_replace} sequentially to replace each witness term by its generator supply yields
\begin{equation}
\bar{b}_s\!\left(\sum_{j=1}^{M+1} u_j \mathbf{e}_j\right) = \bar{b}_s(\mathbf{y}) = \bar{b}_s\!\left(\sum_{j=1}^{M+1} v_j \mathbf{e}_j\right) \qquad \bigl(\forall s \in (0, 1)\bigr).
\label{eq:S_bbar_equal}
\end{equation}
By heterogeneous additivity Eq.~\eqref{eq:S_hetero_add}, Eq.~\eqref{eq:S_bbar_equal} reduces to
\begin{equation}
\sum_{j=1}^{M+1} (u_j - v_j)\, b_{p_j}(s) = 0 \qquad \bigl(\forall s \in (0, 1)\bigr).
\label{eq:S_lin_indep_eq}
\end{equation}
Taking $s \uparrow 1$ gives $b_{p_j}(s) \to 1 - h_2(p_j)$, so $\sum_{j=1}^{M+1} (u_j - v_j)[1 - h_2(p_j)] = 0$. Subtracting Eq.~\eqref{eq:S_lin_indep_eq} leaves
\begin{equation}
\sum_{j=1}^{M+1} (u_j - v_j)\bigl[1 - h_2(p_j) - b_{p_j}(s)\bigr] = 0 \qquad \bigl(\forall s \in (0, 1)\bigr).
\label{eq:S_lin_indep_sub}
\end{equation}
By Eq.~\eqref{eq:S_bp_asymp}, the $j$-th bracket scales as $[(1 - s)/\ln 2](1 - 2p_j)^{2/(1 - s)}[1 + o(1)]$ with strictly decreasing bases $1 - 2p_1 > \dots > 1 - 2p_{M+1} > 0$. Dividing Eq.~\eqref{eq:S_lin_indep_sub} by $[(1 - s)/\ln 2](1 - 2p_1)^{2/(1 - s)}$ and letting $s \uparrow 1$ forces $u_1 = v_1$. Repeating inductively forces $u_j = v_j$ for every $j$, contradicting $\mathbf{u} \neq \mathbf{v}$. Storing the $M$ chosen targets attains the bound, proving sharpness. Moreover, if two products of witness states at rate vectors $\mathbf{u}$ and $\mathbf{v}$ are reversibly interconvertible, Eq.~\eqref{eq:S_lin_indep_eq} forces $u_j = v_j$ for every distinct parameter $p_j$. Finally, suppose an infinite library $\mathcal{G}$ of cardinality $\kappa$ generates a nontrivial interval of witnesses under the convention that each target uses a fixed finite subset of $\mathcal{G}$. Because an infinite set of cardinality $\kappa$ has exactly $\kappa$ finite subsets, each covering only finitely many witnesses, the library can cover at most $\kappa$ distinct parameters. Covering any nontrivial subinterval of $(0, 1/2)$ under fixed finite resource subsets therefore requires at least continuum cardinality $|\mathcal{G}| \ge 2^{\aleph_0}$ (attained by storing the interval itself), ruling out every countable library.

\begin{figure}[t]
\centering
\includegraphics[width=0.57\columnwidth]{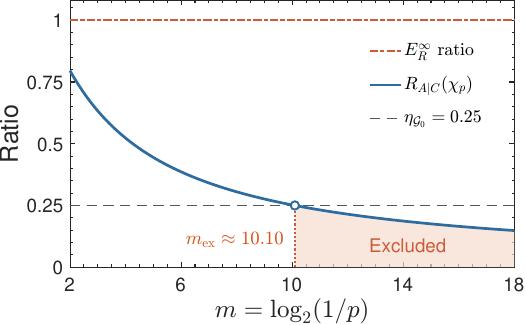}
\caption{Scalar threshold ratio $R_{A|C}(\chi_p) = [1 - c(p)]/h_2(p)$ (solid blue) versus $m = \log_2(1/p)$ for the cut-matched resource set $\mathcal{G}_0 = \{|\Phi_+\rangle_{AB}|0\rangle_C,\, |\chi_{p_0}\rangle\}$ with $R_{A|C}(\chi_{p_0}) = 0.25$ ($\eta_{\mathcal{G}_0} = 0.25$, dashed gray). Targets with $m < m_{\mathrm{ex}} \approx 10.10$ fail nonnegative cut matching, $m = m_{\mathrm{ex}}$ (open circle) lies inside $\mathcal{G}_0$, and every $m > m_{\mathrm{ex}}$ matches all cuts and pairwise separable or PPT relative entropies (normalized zero-budget ratio $[S(A) - E_R^\infty(\omega_p)]/I(A:C)$ identically $1$, dash-dotted orange) yet is excluded by Eq.~\eqref{eq:S_weighted_avg} (shaded region).}
\label{fig:S1_ratio}
\end{figure}

\subsection{Scalar Threshold Ratio, Fig.~\ref{fig:S1_ratio}, and Alternative Proofs}
\label{sec:S4.4}

Although the interior profile proves the sharp at-most-$M$ bound across all of $(0, 1/2)$, the scalar threshold ratio Eq.~\eqref{eq:S_weighted_avg} provides an explicit rare-flip cutoff $p_*(\mathcal{G}) = e^{-2/\eta_{\mathcal{G}}}$ and a transparent test on cut-matched candidate sets. We verify explicit single-qubit tangent operators, the GHZ-distillation meaning of $R_{A|C}(\chi_p)$, the strict entropy gap $1 - h_2(p) < c(p)$, and the two-resource benchmark in Fig.~\ref{fig:S1_ratio}. We then record two independent alternative proofs of the qubit threshold and rare-flip exclusion.

\paragraph{Explicit qubit tangent operators and $p_*(\mathcal{G}) = e^{-2/\eta_{\mathcal{G}}}$.}
On $\omega_p = V a_p V^\dagger$, Wootters' formula \cite{Wootters1998PRL} and the Hadamard decomposition $|\xi_\pm\rangle := \sqrt{1 - p}|\Phi_+\rangle \pm \sqrt{p}|\Phi_-\rangle$ give $E_F(\omega_p) = c(p) := h_2(1/2 - \sqrt{p(1 - p)})$ \cite{Vidal2002PRL,Winter2016PRL}, so Theorem~2 yields $t_0(\omega_p) = c(p)$. Set $\tilde{c}(p) := c(p)\ln 2$ and $P_- := |-\rangle\langle -|$, so $\mathrm{Tr}(a_p P_-) = p$. Parameterizing $u_2 := 2\sqrt{p(1 - p)} = \tanh w$ ($w > 0$) gives $1 - 2p = \operatorname{sech} w$ and
\begin{equation}
\tilde{c}'(p)
= -\frac{1 - 2p}{u_2}\ln\frac{1 + u_2}{1 - u_2}
= -\frac{2w}{\sinh w} \in (-2, 0) \qquad \left(0 < p < \frac{1}{2}\right).
\label{eq:S_ctilde_deriv}
\end{equation}
Integrating $-\tilde{c}'(p)/\ln 2 < 2/\ln 2$ from $0$ to $p$ yields $1 - c(p) < 2p/\ln 2$ on $(0, 1/2)$, while $h_2(p) > p\log(1/p)$. Dividing proves $R_{A|C}(\chi_p) < 2/\ln(1/p)$ and certifies the sufficient cutoff $p_*(\mathcal{G}) := e^{-2/\eta_{\mathcal{G}}} < 1/2$ excluding every $0 < p < p_*(\mathcal{G})$ via Eq.~\eqref{eq:S_weighted_avg}. For example, at $\eta_{\mathcal{G}} = 0.25$, $e^{-2/\eta_{\mathcal{G}}} = e^{-8} \approx 0.0003355$, whereas the exact ratio crossing lies at $p_0 \approx 0.0009137$. Expanding $h_2((1 - u)/2) = 1 - u^2/(2\ln 2) + O(u^4)$ at $u = u_2$ confirms $1 - c(p) = 2p/\ln 2 + O(p^2)$ and $R_{A|C}(\chi_p) \sim 2/\ln(1/p)$ as $p \downarrow 0$.

Because $w/\sinh w$ decreases strictly with $w > 0$, $\tilde{c}(p)$ is strictly convex on $(0, 1/2)$. Defining the tangent operator
\begin{equation}
L_p := \tilde{c}(p)\mathbb{I}_2 + \tilde{c}'(p)\bigl(P_- - p\mathbb{I}_2\bigr)
\label{eq:S_Lp_def}
\end{equation}
gives $\mathrm{Tr}(a_p L_p) = \tilde{c}(p)$. For any unit vector $x = (\sqrt{1 - u},\, e^{i\theta}\sqrt{u})^\top$, its minus-state probability satisfies
\begin{equation}
p_-(x) := \langle x|P_-|x\rangle = \frac{1}{2} - \sqrt{u(1 - u)}\cos\theta \ge p_{\min}(u) := \frac{1}{2} - \sqrt{u(1 - u)}.
\label{eq:S_pminus_min}
\end{equation}
Since $\tilde{c}'(p) < 0$ and $\tilde{c}$ is convex, Eq.~\eqref{eq:S_pminus_min} yields
\begin{equation}
\langle x|L_p|x\rangle
\le \tilde{c}(p) + \tilde{c}'(p)\bigl(p_{\min}(u) - p\bigr)
\le \tilde{c}\bigl(p_{\min}(u)\bigr)
= H_{\mathrm{nat}}(|x|^2).
\label{eq:S_Lp_valid}
\end{equation}
Inserting $L_p$ into Eq.~\eqref{eq:S_mc_finite} proves $t_0(\omega_p) \ge c(p)$ directly without convex duality. Likewise, the fixed tangent $L_0 := (\ln 2)\mathbb{I}_2 - 2P_-$ gives $t_0(\omega_p) \ge [1 - 2p/\ln 2]_+$, directly certifying $p_*(\mathcal{G}) = e^{-2/\eta_{\mathcal{G}}}$.

\paragraph{Single-copy correlations and GHZ distillation ratio.}
Tracing out $B$ in $|\chi_p\rangle = (|00\rangle|c_+(p)\rangle + |11\rangle|c_-(p)\rangle)/\sqrt{2}$ leaves the classical-quantum marginal
\begin{equation}
(\chi_p)_{AC} = \frac{1}{2}|0\rangle\langle 0|_A \otimes |c_+(p)\rangle\langle c_+(p)|_C + \frac{1}{2}|1\rangle\langle 1|_A \otimes |c_-(p)\rangle\langle c_-(p)|_C,
\label{eq:S_chi_AC}
\end{equation}
whose quantum mutual information is $h_2(p)$. Measuring $C$ in $\{|\pm\rangle\}$ induces a binary symmetric channel of crossover probability $1/2 - \sqrt{p(1 - p)}$ and classical mutual information $1 - c(p)$. By Eq.~\eqref{eq:S_KW_def} and $E_F(\omega_p) = c(p)$, the Hadamard readout attains $J(A|C)_{\chi_p} = 1 - c(p)$. By Theorems~2 and 9 and Example~10 of Smolin, Verstraete, and Winter \cite{Smolin2005PRA}, one-way classical broadcast from $C$ distills at the optimal rate $D_{\mathrm{GHZ}}^{C\to AB}(\chi_p) = 1 - c(p)$ GHZ states per copy (simultaneously with $c(p)$ Bell pairs on $AB$), whereas unrestricted LOCC distills $D_{\mathrm{GHZ}}^{\mathrm{LOCC}}(\chi_p) = h_2(p)$ GHZ states alone. Moreover, Section~\ref{sec:S6.2} proves that $1 - c(p)$ also equals the optimal unrestricted two-way LOCC GHZ rate under the full-yield constraint $g + b = 1$. Thus
\begin{equation}
R_{A|C}(\chi_p) = \frac{1 - c(p)}{h_2(p)} = \frac{D_{\mathrm{GHZ}}^{C\to AB}(\chi_p)}{D_{\mathrm{GHZ}}^{\mathrm{LOCC}}(\chi_p)} = \frac{g_{\max}^{\,g + b = 1}}{D_{\mathrm{GHZ}}^{\mathrm{LOCC}}(\chi_p)}.
\label{eq:S_ghz_dist_ratio}
\end{equation}

\paragraph{Separable and PPT relative entropies and strict gap $1 - h_2(p) < c(p)$.}
Define the relative entropy with respect to normalized positive-partial-transpose (PPT) states \cite{Horodecki1999PRA,Rains1999PRA,ChenYang2002} by
\begin{equation}
E_{\mathrm{PPT}}(\rho) := \inf\Bigl\{D(\rho\|\sigma) : \sigma \ge 0,\; \mathrm{Tr}\,\sigma = 1,\; \sigma^{T_B} \ge 0\Bigr\}.
\label{eq:S_EPPT_def}
\end{equation}
Testing $\omega_p^{\otimes n}$ against the separable Bell-diagonal state $\sigma_0^{\otimes n} := [(\Phi_+ + \Phi_-)/2]^{\otimes n}$ yields
\begin{equation}
E_{\mathrm{PPT}}(\omega_p^{\otimes n}) \le E_1(\omega_p^{\otimes n}) \le D(\omega_p^{\otimes n}\|\sigma_0^{\otimes n}) = n\bigl[1 - h_2(p)\bigr].
\label{eq:S_EPPT_upper}
\end{equation}
Conversely, the map $Y \mapsto \mathbb{I}\mathrm{Tr}(Y) - Y^\top$ (the composition of transposition with the reduction map) is completely positive since its Choi matrix is $\mathbb{I} - \mathrm{SWAP} \ge 0$ \cite{Horodecki1999PRA}. Applying this map on $A^n$ after partial transposition on $A^n$ shows that every normalized PPT state obeys $\sigma \le \mathbb{I}_{A^n} \otimes \sigma_{B^n}$. Repeating Eq.~\eqref{eq:S_red_lower} on full-rank PPT states yields
\begin{equation}
E_{\mathrm{PPT}}(\omega_p^{\otimes n}) = E_1(\omega_p^{\otimes n}) = n\bigl[1 - h_2(p)\bigr],
\qquad
E_R^\infty(\omega_p) = 1 - h_2(p).
\label{eq:S_EPPT_exact}
\end{equation}
This reduction-criterion proof is self-contained and avoids relying on the general fixed-diagonal pure-ensemble lemma of Ref.~\cite{ChenYang2002}, which fails in four dimensions. For example, taking the rank-$2$ Gram matrix of $(1, 0), (0, 1), (1, 1)/\sqrt{2}, (1, i)/\sqrt{2}$ divided by $4$ gives a uniform diagonal, whereas any range vector $(a, b, (a+b)/\sqrt{2}, (a - ib)/\sqrt{2})^\top$ with equal nonzero moduli would force both real and imaginary parts of $a^* b$ to vanish.

To prove $1 - h_2(p) < c(p)$ on $(0, 1/2)$, expand $g_0(u) := 1 - h_2((1 - u)/2)$ on $[0, 1)$,
\begin{equation}
g_0(u) = \frac{(1 + u)\ln(1 + u) + (1 - u)\ln(1 - u)}{2\ln 2} = \sum_{k=1}^{\infty} \kappa_k u^{2k},
\qquad
\kappa_k := \frac{1}{2k(2k - 1)\ln 2} > 0.
\label{eq:S_f_series}
\end{equation}
Because $\sum_{k=1}^\infty \kappa_k = 1$, every $u \in (0, 1)$ satisfies $g_0(u) < u^2$, equivalently $h_2((1 - u)/2) > 1 - u^2$. Evaluating at $u_1 := 1 - 2p$ and $u_2 := 2\sqrt{p(1 - p)}$ (for which $u_1^2 + u_2^2 = 1$) gives $h_2(p) > u_2^2$ and $c(p) > u_1^2$, so $h_2(p) + c(p) > 1$.

\paragraph{Cut-matched resource set $\mathcal{G}_0$ and Fig.~\ref{fig:S1_ratio}.}
Let $p_0 := 2^{-m_{\mathrm{ex}}}$ be the unique root of $R_{A|C}(\chi_{p_0}) = 0.25$ ($p_0 \approx 0.00091369$, $m_{\mathrm{ex}} \approx 10.096007$, $H_0 := h_2(p_0) \approx 0.010542$), and set $\mathcal{G}_0 = \{|\Phi_+\rangle_{AB}|0\rangle_C,\, |\chi_{p_0}\rangle\}$, so $\eta_{\mathcal{G}_0} = 0.25$. Matching $(1, 1, H)$ fixes $r_\chi = H/H_0$ and $r_{\mathrm{Bell}} = 1 - H/H_0$. For $m < m_{\mathrm{ex}}$, $r_{\mathrm{Bell}} < 0$, so nonnegative cut matching fails. At $m = m_{\mathrm{ex}}$, the target lies inside $\mathcal{G}_0$. For every $m > m_{\mathrm{ex}}$, both rates lie in $(0, 1)$, matching all cuts. On $AB$, comparing $\Phi_+^{\otimes m_{\mathrm{Bell}}} \otimes \omega_{p_0}^{\otimes m_\chi}$ against $\sigma_0^{\otimes(m_{\mathrm{Bell}} + m_\chi)}$ and applying the PPT reduction bound gives
\begin{equation}
E_{\mathrm{PPT}}\bigl(\Phi_+^{\otimes m_{\mathrm{Bell}}} \otimes \omega_{p_0}^{\otimes m_\chi}\bigr)
= E_1\bigl(\Phi_+^{\otimes m_{\mathrm{Bell}}} \otimes \omega_{p_0}^{\otimes m_\chi}\bigr)
= m_{\mathrm{Bell}} + m_\chi(1 - H_0),
\label{eq:S_G0_EPPT}
\end{equation}
matching the limiting separable and normalized PPT relative entropies $(1 - H, 0, 0)$ across $(AB, AC, BC)$ of $|\chi_p\rangle$. Yet Eq.~\eqref{eq:S_weighted_avg} excludes every $m > m_{\mathrm{ex}}$, as plotted in Fig.~\ref{fig:S1_ratio}. Setting $\zeta := u_2^2 = 4p(1 - p) \in (0, 1)$ and $Q_0(\zeta) := g_0(\sqrt{\zeta}) = \sum_{k=1}^\infty \kappa_k \zeta^k$ writes
\begin{equation}
R_{A|C}(\chi_p) = \frac{1 - c(p)}{h_2(p)} = \frac{Q_0(\zeta)/\zeta}{\bigl[1 - Q_0(1 - \zeta)\bigr]/\zeta}.
\label{eq:S_Rs_mono}
\end{equation}
Since $\kappa_k > 0$, $Q_0(\zeta)/\zeta$ increases strictly with $\zeta$, while $1 - Q_0(1 - \zeta)$ is strictly concave and vanishes at $\zeta = 0$, so $[1 - Q_0(1 - \zeta)]/\zeta$ decreases strictly. Hence $R_{A|C}(\chi_p)$ decreases strictly with $m = \log(1/p)$ from $1$ to $0$. At the bracketing integers, $R_{A|C}(\chi_{2^{-10}}) \approx 0.2521 > 0.25$ and $R_{A|C}(\chi_{2^{-11}}) \approx 0.2319 < 0.25$, certifying $m = 11$ as the smallest integer excluded by Eq.~\eqref{eq:S_weighted_avg}.

\paragraph{Alternative proof of $t_0(\omega_p) = c(p)$ via hypercube uncertainty.}
One can also obtain $t_0(\omega_p) = c(p)$ from the hypercube uncertainty principle of Polyanskiy and Samorodnitsky \cite{Polyanskiy2019JFA} (see also Ref.~\cite{Kirshner2021IEEE} for Hamming-sphere moment bounds) by first truncating the potentially dense diagonal vector of a pure state of Schmidt rank at most $K$ to a sparse support. Fix $0 \le t < c(p)$, pick $\vartheta \in (p, 1/2)$ with $t < c(\vartheta)$, and choose $q \in (0, 1/2)$ satisfying $t < h_2(q)$ and $h_2(q) < c(\vartheta)$, where the second inequality is equivalent to $(1 - 2q)^2 + (1 - 2\vartheta)^2 > 1$. For any unit vector $|w\rangle$ of Schmidt rank at most $K = \lfloor 2^{nt}\rfloor$, its diagonal amplitude vector $\mathbf{d}$ obeys $\|\mathbf{d}\|_2 \le 1$ and $\|\mathbf{d}\|_1 \le \sqrt{K}$ by Eq.~\eqref{eq:S_diag_l1}. Retaining its $N_q := \lfloor 2^{n h_2(q)}\rfloor$ largest entries in magnitude yields $\mathbf{d}'$. Since every discarded entry has magnitude at most $\|\mathbf{d}\|_1/N_q$,
\begin{equation}
\|\mathbf{d} - \mathbf{d}'\|_2^2 \le \frac{\|\mathbf{d}\|_1^2}{N_q} \le \frac{K}{N_q} = 2^{-\Omega(n)}.
\label{eq:S_dense_trunc}
\end{equation}
Let $U_H$ be the unitary Walsh-Hadamard transform and $\Pi_{\vartheta,n}$ project onto strings with at most $\vartheta n$ minus signs. Since $2^{n h_2(q)} = e^{n h_2(q)\ln 2}$ matches the natural-entropy support bound in Theorem~9 of Ref.~\cite{Polyanskiy2019JFA}, that theorem gives $\|\Pi_{\vartheta,n} U_H \mathbf{d}'\|_2 \le e^{-\kappa_1 n}\|\mathbf{d}'\|_2$ ($\kappa_1 > 0$). By the triangle inequality and Eq.~\eqref{eq:S_dense_trunc}, $\|\Pi_{\vartheta,n} U_H \mathbf{d}\|_2 = e^{-\Omega(n)}$. Squaring and averaging over pure components bounds acceptance of every $\sigma \in \mathcal{C}_K$ by $v_n \le e^{-\kappa_2 n}$ ($\kappa_2 > 0$), while $\omega_p^{\otimes n}$ achieves $u_n \ge 1 - e^{-\kappa_3 n}$ ($\kappa_3 > 0$). Binary data processing yields
\begin{equation}
E_K(\omega_p^{\otimes n})
\ge u_n\log\frac{1}{v_n} - h_2(u_n)
\ge \bigl(1 - e^{-\kappa_3 n}\bigr)\frac{\kappa_2 n}{\ln 2} - 1,
\label{eq:S_hypercube_dpi}
\end{equation}
whence $e_{\omega_p}(t) \ge \kappa_2/\ln 2 > 0$ and $t_0(\omega_p) = c(p)$. Unlike Sections~\ref{sec:S4.2} and \ref{sec:S4.3}, this route imports an external hypercube theorem and does not treat general maximally correlated states or the full interior profile.

\paragraph{Short two-dimensional and Boolean fourth-moment proofs of rare-flip exclusion.}
For $X_{1/3} = |+\rangle\langle +| + |-\rangle\langle -|/\sqrt{3}$ and $y = a|+\rangle + b|-\rangle$, expanding fourth powers gives
\begin{equation}
\|X_{1/3} y\|_4^4
= \frac{1}{4}\bigl(|a + b/\sqrt{3}|^4 + |a - b/\sqrt{3}|^4\bigr)
= \frac{1}{2}\Bigl[\bigl(|a|^2 + |b|^2/3\bigr)^2 + \frac{4}{3}\bigl(\mathrm{Re}\,\bar{a} b\bigr)^2\Bigr]
\le \frac{1}{2}\|y\|_2^4,
\label{eq:S_2d_fourth}
\end{equation}
with equality at $b = 0$. Duality and self-adjointness yield $\|X_{1/3}\|_{4/3\to 2}^2 = 2^{-1/2}$. Inserting $s = 1/2$ and $\lambda = 1/3$ into Eq.~\eqref{eq:S_bp_lower_step} immediately proves Eq.~\eqref{eq:S_soft_bound} below without solving the full profile.

Alternatively, one can derive Eq.~\eqref{eq:S_soft_bound} without induced matrix-norm tensorization using Bonami's inequality \cite{Bonami1970AIF,ODonnell2014Book}. Define the contraction
\begin{equation}
W_n := \left(\Phi_+ + \frac{1}{3}\Phi_-\right)^{\otimes n} = \sum_{k \in \{0,1\}^n} 3^{-|k|}|B_k\rangle\langle B_k|.
\label{eq:S_Wn_bool}
\end{equation}
Take any unit vector $|v\rangle \in \mathcal{H}_{A^n B^n}$ with $\alpha_k := \langle B_k|v\rangle$ ($\sum_k |\alpha_k|^2 \le 1$). Mapping $x \in \{0, 1\}^n$ to $z(x) := ((-1)^{x_1}, \dots, (-1)^{x_n}) \in \{-1, +1\}^n$, define
\begin{equation}
f(z) := \sum_{k \in \{0,1\}^n} \alpha_k \prod_{j : k_j = 1} z_j,
\qquad
(\mathcal{T}_\lambda f)(z) := \sum_{k \in \{0,1\}^n} \lambda^{|k|} \alpha_k \prod_{j : k_j = 1} z_j.
\label{eq:S_bool_def}
\end{equation}
Under the uniform average $\mathbb{E}$ on $\{-1, +1\}^n$, set $\|h\|_q := (\mathbb{E}|h|^q)^{1/q}$. Expanding $|u\rangle := W_n^{1/2}|v\rangle$ in the computational basis gives
\begin{equation}
|u\rangle = 2^{-n/2}\sum_{x \in \{0,1\}^n} \bigl(\mathcal{T}_{1/\sqrt{3}} f\bigr)\bigl(z(x)\bigr)|x\rangle_A |x\rangle_B.
\label{eq:S_bool_u}
\end{equation}
By induction on $n$, every complex function $f$ on $\{-1, +1\}^n$ obeys $\|\mathcal{T}_{1/\sqrt{3}} f\|_4 \le \|f\|_2$. Equality holds at $n = 0$. For $n \ge 1$, split $f(z', z_n) = g(z') + z_n h(z')$ and write $\mathcal{T}$ for $\mathcal{T}_{1/\sqrt{3}}$ on the first $n - 1$ coordinates. For any $\alpha_0, \beta_0 \in \mathbb{C}$,
\begin{equation}
\mathbb{E}_{z_n}\bigl|\alpha_0 + z_n \beta_0/\sqrt{3}\bigr|^4
= \bigl(|\alpha_0|^2 + |\beta_0|^2/3\bigr)^2 + \frac{4}{3}\bigl[\mathrm{Re}(\bar{\alpha}_0 \beta_0)\bigr]^2
\le \bigl(|\alpha_0|^2 + |\beta_0|^2\bigr)^2.
\label{eq:S_bonami_step}
\end{equation}
Applying Eq.~\eqref{eq:S_bonami_step} to $\alpha_0 = (\mathcal{T} g)(z')$ and $\beta_0 = (\mathcal{T} h)(z')$, averaging over $z'$, and applying Cauchy-Schwarz yields
\begin{equation}
\|\mathcal{T}_{1/\sqrt{3}} f\|_4^4 \le \bigl(\|\mathcal{T} g\|_4^2 + \|\mathcal{T} h\|_4^2\bigr)^2,
\label{eq:S_bonami_ind}
\end{equation}
so taking square roots and invoking the induction hypothesis proves $\|\mathcal{T}_{1/\sqrt{3}} f\|_4 \le \|f\|_2$. Hence $u_{A^n} := \mathrm{Tr}_{B^n}(|u\rangle\langle u|)$ obeys $\mathrm{Tr}(u_{A^n}^2) = 2^{-n}\|\mathcal{T}_{1/\sqrt{3}} f\|_4^4 \le 2^{-n}$. For any unit vector $|w\rangle$ of Schmidt rank at most $K$ with local support projector $Q$ on $A^n$ ($\operatorname{rank} Q \le K$), Cauchy-Schwarz gives
\begin{equation}
\bigl|\langle w|W_n^{1/2}|v\rangle\bigr|^2
\le \mathrm{Tr}(Q u_{A^n})
\le \sqrt{\mathrm{Tr}(Q^2)\mathrm{Tr}(u_{A^n}^2)}
\le \sqrt{\frac{K}{2^n}}.
\label{eq:S_bool_overlap}
\end{equation}
Maximizing over unit $|v\rangle$ yields $\langle w|W_n|w\rangle \le \sqrt{K/2^n}$, extending by convexity to $\mathrm{Tr}(\sigma W_n) \le \sqrt{K/2^n}$ for all $\sigma \in \mathcal{C}_K$. Measuring in $\{|B_k\rangle\}$ with data processing and Jensen's inequality proves
\begin{equation}
E_K(\omega_p^{\otimes n}) \ge \frac{1}{2}\bigl[n - \log K - np\log 9\bigr]_+ \qquad (\forall n, K \ge 1),
\label{eq:S_soft_bound}
\end{equation}
so $t_0(\omega_p) \ge 1 - p\log 9$, contradicting Eq.~\eqref{eq:S_weighted_avg} for every $0 < p < 9^{-1/\eta_{\mathcal{G}}}$.

\subsection{Multipartite GHZ-Class Embedding for Corollary~1}
\label{sec:S4.5}

Fix $N \ge 3$ and group laboratories $A_1, \dots, A_N$ into $A = A_1$, $B = A_2$, and $C = A_3 \cdots A_N$, which only enlarges the allowed LOCC operations. For each $p \in (0, 1/2)$, choose the unique parameter $q_N := [1 - (1 - 2p)^{1/(N-2)}]/2 \in (0, 1/2)$ obeying $(1 - 2q_N)^{N-2} = 1 - 2p$. With $|c_\pm(q_N)\rangle := \sqrt{1 - q_N}|0\rangle \pm \sqrt{q_N}|1\rangle$, form the product record states $|u_\pm\rangle_C := |c_\pm(q_N)\rangle^{\otimes(N-2)}$ on grouped $C$, whose inner product equals $\langle u_-|u_+\rangle = (1 - 2q_N)^{N-2} = 1 - 2p$. Define the orthonormal vectors
\begin{equation}
|e_0\rangle_C := \frac{|u_+\rangle_C + |u_-\rangle_C}{2\sqrt{1 - p}},
\qquad
|e_1\rangle_C := \frac{|u_+\rangle_C - |u_-\rangle_C}{2\sqrt{p}},
\label{eq:S_e0e1}
\end{equation}
which reconstruct $|u_\pm\rangle_C = \sqrt{1 - p}|e_0\rangle_C \pm \sqrt{p}|e_1\rangle_C$. The local isometry $W_C : \mathbb{C}^2 \to (\mathbb{C}^2)^{\otimes(N-2)}$ defined by $W_C|0\rangle := |e_0\rangle_C$ and $W_C|1\rangle := |e_1\rangle_C$ maps $|\chi_p\rangle$ onto
\begin{equation}
\bigl(\mathbb{I}_{A_1} \otimes \mathbb{I}_{A_2} \otimes W_C\bigr)|\chi_p\rangle
= \frac{1}{\sqrt{2}}\Bigl(|00\rangle_{A_1 A_2}|u_+\rangle_C + |11\rangle_{A_1 A_2}|u_-\rangle_C\Bigr)
=: |\tilde{\chi}_{q_N}^{(N)}\rangle.
\label{eq:S_WC_map}
\end{equation}
Its encoding channel $\mathcal{W}_C(\rho) := W_C \rho W_C^\dagger$ admits the deterministic trace-preserving left-inverse decoding channel
\begin{equation}
\mathcal{D}_C(\rho) := W_C^\dagger \rho W_C + \mathrm{Tr}\!\left[\bigl(\mathbb{I}_C - W_C W_C^\dagger\bigr)\rho\right]|0\rangle\langle 0|.
\label{eq:S_WC_inv}
\end{equation}
By contractivity of trace distance, appending $(\mathrm{id}_{A_1 A_2} \otimes \mathcal{D}_C)^{\otimes n_k}$ to any $N$-party formation protocol for $|\tilde{\chi}_{q_N}^{(N)}\rangle$ and preceding recovery by $(\mathrm{id}_{A_1 A_2} \otimes \mathcal{W}_C)^{\otimes \tilde{n}_k}$ converts reversible $N$-party generation into reversible tripartite generation of $|\chi_p\rangle$ at identical rates without increasing error. Both vanishing-error and fixed-error criteria are preserved. Since $p \mapsto q_N$ is strictly increasing and injective, Theorem~1 transfers directly to $\{|\tilde{\chi}_{q_N}^{(N)}\rangle : 0 < q_N < 1/2\}$.

To certify membership in the $N$-qubit GHZ SLOCC class, define on each qubit $A_j$ ($j = 3, \dots, N$) the invertible matrix
\begin{equation}
L(q_N) := \frac{1}{2}\begin{pmatrix} (1 - q_N)^{-1/2} & q_N^{-1/2} \\ (1 - q_N)^{-1/2} & -q_N^{-1/2} \end{pmatrix},
\qquad
\det L(q_N) = -\frac{1}{2\sqrt{q_N(1 - q_N)}} \neq 0,
\label{eq:S_Lq_filter}
\end{equation}
which maps $|c_+(q_N)\rangle \mapsto |0\rangle$ and $|c_-(q_N)\rangle \mapsto |1\rangle$. Direct multiplication gives $L(q_N)^\dagger L(q_N) = \operatorname{diag}(1/[2(1 - q_N)],\, 1/(2q_N))$ with $\|L(q_N)\|_\infty = (2q_N)^{-1/2}$ ($0 < q_N < 1/2$), while $L(q_N)^{-1}$ has singular values $\sqrt{2(1 - q_N)}$ and $\sqrt{2q_N}$. Rescaling defines the forward and reverse physical Kraus operators
\begin{equation}
M_{\mathrm{f}}(q_N) := \sqrt{2q_N}\, L(q_N),
\qquad
M_{\mathrm{f}}^{\mathrm{rev}}(q_N) := \frac{L(q_N)^{-1}}{\sqrt{2(1 - q_N)}},
\label{eq:S_Mf_def}
\end{equation}
which satisfy $M_{\mathrm{f}}^\dagger M_{\mathrm{f}} \le \mathbb{I}_2$ and $(M_{\mathrm{f}}^{\mathrm{rev}})^\dagger M_{\mathrm{f}}^{\mathrm{rev}} \le \mathbb{I}_2$. Applying $M_{\mathrm{f}}(q_N)$ on $A_3, \dots, A_N$ converts $|\tilde{\chi}_{q_N}^{(N)}\rangle$ into the standard $N$-qubit GHZ state
\begin{equation}
|\mathrm{GHZ}_N\rangle := \frac{1}{\sqrt{2}}\bigl(|0\rangle^{\otimes N} + |1\rangle^{\otimes N}\bigr)
\label{eq:S_GHZN_def}
\end{equation}
with probability $(2q_N)^{N-2} > 0$. Applying $M_{\mathrm{f}}^{\mathrm{rev}}(q_N)$ converts $|\mathrm{GHZ}_N\rangle$ back to $|\tilde{\chi}_{q_N}^{(N)}\rangle$ with probability $[2(1 - q_N)]^{-(N-2)} > 0$. Local isometric embeddings into fixed local dimensions at least two extend both filters by the identity on unused subspaces.

Finally, examine the limit $p \to 1/2$, where $q_N \to 1/2$. The single-qubit entropies are $S(A_1) = S(A_2) = 1$ and $S(A_j) = h_2(q_N) \to 1$ for $j = 3, \dots, N$. Notice that in the computational basis of Eq.~\eqref{eq:S_WC_map}, $|c_\pm(1/2)\rangle = |\pm\rangle$, so at $N = 3$ the endpoint state $|\chi_{1/2}\rangle = (|00\rangle|+\rangle + |11\rangle|-\rangle)/\sqrt{2}$ is orthogonal to $|\mathrm{GHZ}_3\rangle$. Applying the fixed local Hadamard unitary $U_N := \mathbb{I}_{A_1 A_2} \otimes H_{\mathrm{Had}}^{\otimes (N-2)}$ rotates $|c_+(q_N)\rangle$ and $|c_-(q_N)\rangle$ toward $|0\rangle$ and $|1\rangle$, yielding the exact squared overlap
\begin{equation}
\bigl|\langle\mathrm{GHZ}_N| U_N |\tilde{\chi}_{q_N}^{(N)}\rangle\bigr|^2
= \left[\frac{(\sqrt{1 - q_N} + \sqrt{q_N})^2}{2}\right]^{N-2} \longrightarrow 1 \qquad \left(q_N \to \frac{1}{2}\right).
\label{eq:S_GHZN_overlap}
\end{equation}
Choosing $p$ in a subinterval sufficiently close to $1/2$ therefore keeps all single-qubit entropies arbitrarily close to $1$ bit and places $|\tilde{\chi}_{q_N}^{(N)}\rangle$ arbitrarily close to $|\mathrm{GHZ}_N\rangle$ up to the fixed local unitary $U_N$, completing Corollary~1.

\section{Sublinear Assistance and Returned Catalysts}
\label{sec:S5}

To map the operational boundary where finite reversibility can return, this section analyzes assisted conversions under vanishing primary error, while Section~\ref{sec:S6.3} determines which assisted regimes persist under fixed errors below unity and derives the exact correlated-catalyst error threshold. Section~\ref{sec:S5.1} proves that independent consumable auxiliary states with sublinear single-party entropies (and arbitrarily large finite dimensions) leave cut conservation, Eq.~(4), spectator substitution, Theorem~1, and Corollary~1 unchanged. Section~\ref{sec:S5.2} reduces classically routed sublinear quantum communication, under both worst-case and expected-cost budgets, to this auxiliary-state model via teleportation. Section~\ref{sec:S5.3} proves a fixed-marginal continuity bound for $G_K$ and shows through sequential catalyst reuse that the vanishing-error counting law survives arbitrarily large finite catalysts returned with an unchanged marginal, even when correlations remain between the primary outputs and the catalyst.

\subsection{Auxiliary States with Sublinear Entropies}
\label{sec:S5.1}

Consider either conversion direction of an $N$-party protocol ($N \ge 3$ fixed, grouped across $A:B:C$ as in Corollary~1), where $n$ counts target copies. Supplement the pure primary input $v_n$ by a finite-dimensional auxiliary state $\tau_{\mathrm{aux},n}$ whose single-party reduced entropies obey
\begin{equation}
S(Y_{\mathrm{aux}})_{\tau_{\mathrm{aux},n}} = o(n) \qquad (Y = A, B, C).
\label{eq:S_aux_entropy_cond}
\end{equation}
For fixed $N > 3$, subadditivity bounds the entropy of grouped $C = A_3 \cdots A_N$ by the sum of the $N - 2$ individual auxiliary entropies, so sublinear single-party entropies at all $N$ laboratories imply Eq.~\eqref{eq:S_aux_entropy_cond}. Because the primary input $v_n$ is pure, any joint state with marginal $v_n$ factors automatically as $v_n \otimes \tau_{\mathrm{aux},n}$ (when the primary input is mixed, as in Section~\ref{sec:S6.3}, independence of $\tau_{\mathrm{aux},n}$ from the primary input is assumed explicitly). Meanwhile, $\tau_{\mathrm{aux},n}$ itself may be arbitrarily entangled across laboratories and have arbitrarily large finite dimension. Write a pure-state ensemble decomposition
\begin{equation}
\tau_{\mathrm{aux},n} = \sum_{\gamma} p_\gamma |\tau_{n,\gamma}\rangle\langle\tau_{n,\gamma}|,
\label{eq:S_aux_decomp}
\end{equation}
whose classical label $\gamma$ need not be known to the parties.

Every bipartite state $\rho_{AB}$ obeys the separable-distance bound
\begin{equation}
E_1(\rho_{AB}) \le \min\bigl\{S(A)_\rho,\, S(B)_\rho\bigr\}.
\label{eq:S_E1_minS}
\end{equation}
Indeed, expanding $\rho_{AB} = \sum_\mu q_\mu |\phi_\mu\rangle\langle\phi_\mu|$ spectrally and dephasing each eigenstate in its Schmidt basis gives separable states $\sigma_\mu \in \mathcal{C}_1$ with $D(\phi_\mu\|\sigma_\mu) = S((\phi_\mu)_A) = S((\phi_\mu)_B)$. Convexity of $E_1$ and concavity of $S$ yield $E_1(\rho_{AB}) \le \sum_\mu q_\mu S((\phi_\mu)_A) \le S(A)_\rho$, and exchanging $A$ and $B$ proves Eq.~\eqref{eq:S_E1_minS}.

On each pure input component $v_n \otimes \tau_{n,\gamma}$, using $\mathcal{C}_K \otimes \mathcal{C}_1 \subseteq \mathcal{C}_K$, Eq.~\eqref{eq:S_EK_prod_sub}, and Eq.~\eqref{eq:S_E1_minS} gives
\begin{align}
E_K\!\left((v_n)_{AB} \otimes (\tau_{n,\gamma})_{AB}\right)
&\le E_K\bigl((v_n)_{AB}\bigr) + E_1\bigl((\tau_{n,\gamma})_{AB}\bigr) \nonumber \\
&\le E_K\bigl((v_n)_{AB}\bigr) + \min\bigl\{S(A_{\mathrm{aux}})_{\tau_{n,\gamma}},\, S(B_{\mathrm{aux}})_{\tau_{n,\gamma}}\bigr\}.
\label{eq:S_aux_EK}
\end{align}
Additivity of entropy on tensor products gives
\begin{equation}
S(Y)_{v_n \otimes \tau_{n,\gamma}} = S(Y)_{v_n} + S(Y_{\mathrm{aux}})_{\tau_{n,\gamma}} \qquad (Y = A, B, C).
\label{eq:S_aux_ent_add}
\end{equation}
Adding the $C$-cut entropy from Eq.~\eqref{eq:S_aux_ent_add} to Eq.~\eqref{eq:S_aux_EK} yields
\begin{equation}
F_K(v_n \otimes \tau_{n,\gamma})
\le F_K(v_n) + S(C_{\mathrm{aux}})_{\tau_{n,\gamma}} + \min\bigl\{S(A_{\mathrm{aux}})_{\tau_{n,\gamma}},\, S(B_{\mathrm{aux}})_{\tau_{n,\gamma}}\bigr\}.
\label{eq:S_aux_FK}
\end{equation}

Refine any finite-round protocol $\Lambda_n^{\mathrm{fin}}$ (absorbing auxiliary discarding into the pure-branch refinement of Section~\ref{sec:S1.2}) so that input component $\gamma$ produces pure leaves $|\xi_{\gamma,b}\rangle$ with conditional probabilities $p_{b|\gamma}$ and unconditional output
\begin{equation}
\omega_n^{\mathrm{fin}} = \sum_{\gamma,b} p_\gamma p_{b|\gamma}\,|\xi_{\gamma,b}\rangle\langle\xi_{\gamma,b}|.
\label{eq:S_aux_leaves}
\end{equation}
Convexity of $G_K$, average monotonicity of $F_K$, concavity of the pointwise minimum, and concavity of $S$ yield
\begin{align}
G_K(\omega_n^{\mathrm{fin}})
&\le \sum_\gamma p_\gamma \sum_b p_{b|\gamma}\, F_K(\xi_{\gamma,b})
\le \sum_\gamma p_\gamma\, F_K(v_n \otimes \tau_{n,\gamma}) \nonumber \\
&\le F_K(v_n) + S(C_{\mathrm{aux}})_{\tau_{\mathrm{aux},n}} + \min\bigl\{S(A_{\mathrm{aux}})_{\tau_{\mathrm{aux},n}},\, S(B_{\mathrm{aux}})_{\tau_{\mathrm{aux},n}}\bigr\}.
\label{eq:S_aux_GK}
\end{align}
Applying the same convex-averaging step to $H_Y(\omega) = -S(Y|\bar{Y})_\omega$ gives
\begin{equation}
H_Y(\omega_n^{\mathrm{fin}}) \le S(Y)_{v_n} + S(Y_{\mathrm{aux}})_{\tau_{\mathrm{aux},n}} \qquad (Y = A, B, C).
\label{eq:S_aux_HY}
\end{equation}
Passing to $\overline{\mathrm{LOCC}}$ by continuity on the fixed retained output space preserves both bounds for $\omega_n = \Lambda_n(v_n \otimes \tau_{\mathrm{aux},n})$. Since Eqs.~\eqref{eq:S_cond_cont} and \eqref{eq:S_GK_cont} depend solely on the retained output registers and not on discarded auxiliary dimensions, Eq.~\eqref{eq:S_aux_entropy_cond} contributes only a $K$-independent $o(n)$ term. Cut conservation, Eq.~(4), spectator substitution Eq.~\eqref{eq:S_bbar_replace}, Theorem~1, and Corollary~1 therefore all persist.

\subsection{Sublinear Quantum Communication}
\label{sec:S5.2}

Consider a classically routed $N$-party protocol ($N \ge 3$ fixed) transmitting at most $c_n = o(n)$ qubits in total across all links on every protocol branch \cite{Bennett2000PRA,Thapliyal2003PRA} (covering classically determined routing rather than coherently controlled quantum routing). Pre-share $c_n$ independent Bell pairs on each of the $\binom{N}{2}$ pairwise links connecting the $N$ laboratories. Every transmitted qubit (even if entangled with other registers) is simulated exactly by quantum teleportation \cite{Bennett1993PRL} using one pre-shared Bell pair and classical communication. Because $N$ is fixed, the total auxiliary logarithmic dimension satisfies
\begin{equation}
\log d_{\mathrm{aux},n} = 2\binom{N}{2} c_n = N(N - 1) c_n = o(n),
\label{eq:S_tele_dim}
\end{equation}
implying Eq.~\eqref{eq:S_aux_entropy_cond} and reducing directly to Section~\ref{sec:S5.1}. Sublinear cat-state assistance as in Eq.~(21) of Ref.~\cite{Bennett2000PRA} is covered identically because each cat state carries one bit of local entropy per party, as is the communication-assisted setting of Refs.~\cite{Thapliyal2003PRA,Vrana2022IEEE}.

The same reduction holds on each prescribed input when only the expected number of transmitted qubits obeys $\bar{c}_n = o(n)$ with sender, recipient, and message size determined by the classical transcript. Define the sublinear cutoff $B_n := \lceil\sqrt{n(\bar{c}_n + 1)}\rceil = o(n)$, and modify the protocol so that any branch attempting to exceed $B_n$ transmitted qubits aborts and prepares a fixed product state instead. By Markov's inequality, the abort probability obeys
\begin{equation}
P_{\mathrm{abort}} := \Pr\bigl(\text{transmitted qubits} > B_n\bigr)
\le \frac{\bar{c}_n}{B_n}
\le \sqrt{\frac{\bar{c}_n}{n}} \to 0.
\label{eq:S_markov}
\end{equation}
Coupling the original and modified protocols until the first overflow writes their unconditional outputs as
\begin{equation}
\omega = (1 - P_{\mathrm{abort}})\rho_{\mathrm{ok}} + P_{\mathrm{abort}}\rho_{\mathrm{over}},
\qquad
\omega' = (1 - P_{\mathrm{abort}})\rho_{\mathrm{ok}} + P_{\mathrm{abort}}\rho_{\mathrm{abort}},
\label{eq:S_abort_couple}
\end{equation}
for $0 < P_{\mathrm{abort}} < 1$ (with $P_{\mathrm{abort}} \in \{0, 1\}$ immediate). Subtracting yields
\begin{equation}
T(\omega, \omega') = P_{\mathrm{abort}}\, T(\rho_{\mathrm{over}}, \rho_{\mathrm{abort}}) \le P_{\mathrm{abort}} \to 0.
\label{eq:S_abort_td}
\end{equation}
Aborting overflow branches therefore enforces a worst-case budget of $B_n = o(n)$ transmitted qubits while adding vanishing trace-distance error, reducing directly to Eq.~\eqref{eq:S_tele_dim}.

\subsection{Returned Catalysts with Vanishing Primary Error}
\label{sec:S5.3}

Inspired by catalytic reuse constructions \cite{Jonathan1999PRL,vanDam2003PRA,Ganardi2024PRL,Ao2026Marginal}, we show that vanishing-error rate constraints and the at-most-$M$ reversible counting law survive arbitrarily large finite catalysts returned with an unchanged marginal, even when output correlations remain between the primary registers and the catalyst. This argument applies to pure primary inputs and targets and establishes the one-sided transfer inequality Eq.~\eqref{eq:S_transfer_rate} needed for reversible counting (it does not assert the complementary lower inequality of Section~\ref{sec:S6.1} under the same catalytic assistance).

Let $v_n$ and $u_n$ be the pure primary input and ideal target output of one conversion direction, with primary output logarithmic dimension $\log d_n = O(n)$. Append a finite-dimensional catalyst $\tau_n$ on shared registers $R$, denote the primary output registers by $P$, and define
\begin{equation}
\Omega_{PR} := \Lambda_n(v_n \otimes \tau_n),
\qquad
\epsilon_n := T(\Omega_P, u_n),
\qquad
\kappa_n := T(\Omega_R, \tau_n),
\qquad
a_n := \frac{1}{n}\max_{Y \in \{A, B, C\}} S(Y)_{\tau_n},
\label{eq:S_cat_params}
\end{equation}
after grouping into three laboratories if $N > 3$. We show that cut conservation, the profile transfer inequality, and the reversible counting law of Theorem~1 persist whenever
\begin{equation}
\epsilon_n \to 0,
\qquad
(1 + a_n)\kappa_n \to 0.
\label{eq:S_catreturn}
\end{equation}
In particular, an exact marginal return ($\kappa_n = 0$) permits arbitrary fixed finite catalysts as well as catalyst sequences of unboundedly growing dimension and entropy $a_n$, whereas catalyst sequences with $O(n)$ local entropies ($a_n = O(1)$) require only vanishing marginal return error $\kappa_n \to 0$.

\paragraph{Continuity for a fixed marginal.}
Let $\omega_{PZ}$ and $\omega'_{PZ}$ be arbitrary tripartite states on $P$ and additional tripartite registers $Z$ sharing the same marginal $\omega_Z = \omega'_Z$. Write $d_P$ for the total dimension of $P$ and $\eta := T(\omega_{PZ}, \omega'_{PZ})$. We prove that uniformly in $K$,
\begin{equation}
\bigl|G_K(\omega_{PZ}) - G_K(\omega'_{PZ})\bigr| \le 2\eta\log d_P + \beta(\eta).
\label{eq:S_correlated_cont}
\end{equation}
Indeed, for any state $\xi_{PZ}$, letting $\mathcal{S}_K$ denote the reference set Eq.~\eqref{eq:S_SK_def} on the indicated registers gives
\begin{equation}
0 \le E_{\mathcal{S}_K(PZ)}(\xi_{PZ}) - E_{\mathcal{S}_K(Z)}(\xi_Z)
\le \log d_P - S(P|Z)_\xi \le 2\log d_P.
\label{eq:S_margin_diff}
\end{equation}
Here the first inequality follows by data processing under partial trace over $P$. For the second inequality, tensor any full-rank reference in $\mathcal{S}_K(Z)$ with $\mathbb{I}_P/d_P$ (which lies in $\mathcal{S}_K(PZ)$ because the extra $AB$ factor is separable), expand the relative entropy, and take the infimum over references on $Z$. The final inequality follows from the Araki-Lieb bound $S(P|Z)_\xi \ge -\log d_P$. For $\eta > 0$, decompose $\omega_{PZ} - \omega'_{PZ} = \eta(\delta_+ - \delta_-)$ into normalized Jordan parts. Since $\mathrm{Tr}_P(\omega_{PZ} - \omega'_{PZ}) = 0$, the states $\delta_+$ and $\delta_-$ share an identical $Z$ marginal $\delta_Z$. By Eq.~\eqref{eq:S_margin_diff}, both $E_{\mathcal{S}_K(PZ)}(\delta_+)$ and $E_{\mathcal{S}_K(PZ)}(\delta_-)$ lie in $[E_{\mathcal{S}_K(Z)}(\delta_Z),\, E_{\mathcal{S}_K(Z)}(\delta_Z) + 2\log d_P]$, so their difference is at most $2\log d_P$. Substituting this bound into Eq.~\eqref{eq:S_winter_finish} and canceling the constant shift in $G_K$ establishes Eq.~\eqref{eq:S_correlated_cont}.

\paragraph{Reusing a single catalyst.}
Under Eq.~\eqref{eq:S_catreturn}, choose positive integers $L_n \to \infty$ such that $a_n/L_n \to 0$ and $L_n \kappa_n \to 0$. For instance, take $L_n = \lceil\sqrt{(1 + a_n)/\kappa_n}\rceil$ when $\kappa_n > 0$ and $L_n = \lceil n(1 + a_n)\rceil$ when $\kappa_n = 0$. Apply $\Lambda_n$ sequentially to $L_n$ fresh copies of $v_n$ reusing the same catalyst register $R$, while leaving all previously generated primary outputs untouched. This finite composition belongs to $\overline{\mathrm{LOCC}}$. By contractivity of trace distance, after $j$ uses ($1 \le j \le L_n$) the catalyst marginal lies within $j\kappa_n$ of $\tau_n$ irrespective of its correlations with earlier primary blocks. Hence each of the $L_n$ primary output marginals lies within $\delta_n := \epsilon_n + L_n \kappa_n = o(1)$ of the pure state $u_n$.

Now discard the catalyst register $R$, leaving a joint state $\Xi_n$ on $P_1 \cdots P_{L_n}$. Replace the primary outputs one block at a time by the ideal pure state $u_n$, while keeping the joint marginal on all other registers $Z$ fixed at each replacement. Suppose a tripartite state $\rho_{PZ}$ has $P$-marginal within $\delta_n$ of the pure state $u_n$, so $\langle u_n|\rho_P|u_n\rangle \ge 1 - \delta_n$. Let $|\Phi\rangle_{PZE}$ purify $\rho_{PZ}$, and project $P$ onto $|u_n\rangle$ to obtain the normalized state $|\tilde{\Phi}\rangle_{PZE} := |u_n\rangle_P |\theta\rangle_{ZE}$ with overlap at least $\sqrt{1 - \delta_n}$. By Eq.~\eqref{eq:S_fvdg} and contractivity, $T(\rho_{PZ}, u_n \otimes \theta_Z) \le \sqrt{\delta_n}$ and $T(\theta_Z, \rho_Z) \le \sqrt{\delta_n}$, whence by the triangle inequality
\begin{equation}
T(\rho_{PZ},\, u_n \otimes \rho_Z) \le 2\sqrt{\delta_n} =: \eta_n = o(1).
\label{eq:S_seq_replace}
\end{equation}
Applying Eq.~\eqref{eq:S_correlated_cont} to each of the $L_n$ fixed-marginal replacements gives, uniformly in $K$,
\begin{equation}
\bigl|G_K(\Xi_n) - F_K(u_n^{\otimes L_n})\bigr| \le L_n\bigl[2\eta_n \log d_n + \beta(\eta_n)\bigr] = o(n L_n).
\label{eq:S_cat_replace_total}
\end{equation}
If an untouched pure spectator state $\zeta_{\mathrm{sp}}$ is appended in parallel alongside the $L_n$ input blocks, including $\zeta_{\mathrm{sp}}$ inside $Z$ at every replacement yields the identical bound
\begin{equation}
\bigl|G_K(\Xi_n \otimes \zeta_{\mathrm{sp}}) - F_K(u_n^{\otimes L_n} \otimes \zeta_{\mathrm{sp}})\bigr| \le L_n\bigl[2\eta_n \log d_n + \beta(\eta_n)\bigr] = o(n L_n).
\label{eq:S_cat_replace_spec}
\end{equation}
Meanwhile, the initial catalyst is paid only once and contributes at most $2n a_n = o(n L_n)$ to the upper bound Eq.~\eqref{eq:S_aux_GK}. Dividing by $n L_n$ recovers the asymptotic transfer inequality Eq.~\eqref{eq:S_transfer_rate} at block size $n L_n$. Designating each laboratory $Y \in \{A, B, C\}$ in turn as the third party and choosing $K$ large enough to make $E_K$ vanish recovers cut conservation. Applying both directions independently with spectators $\zeta_{\mathrm{sp}} = \Gamma_{n L_n}^{\mathrm{sp}}(\mathbf{x})$ restores spectator substitution Eq.~\eqref{eq:S_bbar_replace} and the counting proof of Section~\ref{sec:S4.3}, without ever assuming that the $L_n$ primary outputs jointly approach a product state.

\section{Two-Sided Balance, Exact Boundaries, and Fixed Error}
\label{sec:S6}

This concluding section develops the complementary lower bound of Eq.~(5), derives the exact GHZ-and-Bell extremal rates and bidirectional exponential converses of Fig.~1 and Eq.~(8), and lifts the two-sided balance law and counting theorem to fixed errors below unity under separable channels. Section~\ref{sec:S6.1} uses fully quantum one-way state redistribution and coherent measurement registers to establish the complementary profile monotone and its vanishing-error two-sided balance, supplying the heterogeneous-block limit bridge. Section~\ref{sec:S6.2} derives the exact formation and simultaneous distillation corners, proves the general coherent ensemble-preparation protocol for arbitrary finite-dimensional purifications, introduces single-qubit filtering distillation, establishes Eq.~(8), and proves elementary bidirectional unit-rate exponential fidelity converses. Section~\ref{sec:S6.3} introduces the tripartite comparison set $\mathcal{T}_K$, proves the logarithmic spectral-grouping bound and general regularized full-separability identity (with an unconditional three-qubit nonadditivity proof), and lifts both sides of Eq.~(5) to fixed errors below unity via tripartite hypothesis testing and local singular-value truncation. It then proves the quantitative unidirectional compression floor $L_{\min} > 0$, extends Theorem~1 to mixed generators, and determines the exact correlated-catalyst error threshold $\delta_{\min}(p) = 1 - \sqrt{h_2(p)}$. Section~\ref{sec:S6.4} records a shorter counting proof using fixed-weight Hamming superpositions that covers both pure and mixed generators without evaluating the exact profile of Theorem~3.

\subsection{Complementary Balance via State Redistribution}
\label{sec:S6.1}

Equation~(4) bounds how much the marginal profile $e_{\psi_{AB}}(t)$ can increase under LOCC. We now derive the complementary lower bound limiting how much $e_{\psi_{AB}}(t)$ can decrease under vanishing error, establishing the local mechanism behind Eq.~(5) before lifting both sides to fixed errors below unity in Section~\ref{sec:S6.3}.

\paragraph{Subsystem addition and quantum state redistribution.}
Let $\rho_{ABQ}$ be any tripartite state with $Q$ of finite dimension $d_Q$, and fix any integer $K \ge 1$. For any $\sigma_{AB} \in \mathcal{C}_K(A:B)$, appending the local maximally mixed state yields $\sigma_{AB} \otimes (\mathbb{I}_Q/d_Q) \in \mathcal{C}_K(A:BQ)$ because local mixing does not raise Schmidt number. Expanding the product logarithm gives
\begin{equation}
E_K(A:BQ)_\rho
\le D\!\left(\rho_{ABQ} \,\Big\|\, \sigma_{AB} \otimes \frac{\mathbb{I}_Q}{d_Q}\right)
= D(\rho_{AB}\|\sigma_{AB}) + \log d_Q - S(Q|AB)_\rho.
\label{eq:S_add_Q_step}
\end{equation}
Taking the infimum over $\sigma_{AB} \in \mathcal{C}_K(A:B)$ and applying the Araki-Lieb lower bound $S(Q|AB)_\rho \ge -\log d_Q$ establishes the $K$-uniform subsystem-addition bound
\begin{equation}
E_K(A:BQ)_\rho - E_K(A:B)_\rho \le 2\log d_Q.
\label{eq:S_add_Q_bound}
\end{equation}

Now consider any tripartite state $\rho_{ABE}$ with purification $|\Psi\rangle_{ABER}$. In fully quantum one-way state redistribution \cite{DevetakYard2008PRL,YardDevetak2009IEEE} (using no unaccounted classical communication), a sender holding $E^m R^m$ transfers $E^m$ to a receiver holding $B^m$ while $A^m$ remains an untouched reference. The protocol achieves vanishing global trace-distance error $\delta_m \to 0$ using asymptotically $q_m = \frac{m}{2}I(A:E|B)_\rho + o(m)$ qubits of quantum communication plus preshared entanglement between sender and receiver. Track the residual entanglement $E_{K_m(t)}$ between $A^m$ and the receiver's systems at the fixed budget $K_m(t) = \lfloor 2^{mt}\rfloor$ throughout the protocol. Initially, the preshared entanglement between sender and receiver is independent of $A^m B^m E^m R^m$, so appending the receiver's share leaves $E_{K_m(t)}$ unchanged. Local operations by the sender do not alter the reduced state of $A^m$ and the receiver, and local operations by the receiver preserve $\mathcal{C}_{K_m(t)}$ and cannot increase $E_{K_m(t)}$. By Eq.~\eqref{eq:S_add_Q_bound}, transmitting $q_m$ qubits from sender to receiver raises $E_{K_m(t)}$ by at most $2q_m$ bits. Finally, $K$-independent uniform continuity Eq.~\eqref{eq:S_EK_cont} controls the vanishing redistribution error $\delta_m \to 0$ by $o(m)$, giving
\begin{equation}
E_{K_m(t)}\bigl(\rho_{A:BE}^{\otimes m}\bigr) \le E_{K_m(t)}\bigl(\rho_{A:B}^{\otimes m}\bigr) + 2q_m + o(m).
\label{eq:S_qsr_finite}
\end{equation}
Dividing Eq.~\eqref{eq:S_qsr_finite} by $m$ and letting $m \to \infty$ proves the conditional-information profile bound (extending zero-budget bounds \cite{BrandaoChristandlYard2011CMP,BertaTomamichel2024CMP} to every budget $t \ge 0$),
\begin{equation}
e_{\rho_{A:BE}}(t) - e_{\rho_{A:B}}(t) \le I(A:E|B)_\rho \qquad (\forall t \ge 0).
\label{eq:S_cmi_profile}
\end{equation}
An independent route to Eq.~\eqref{eq:S_cmi_profile} extends Proposition~6 of Ref.~\cite{BertaTomamichel2024CMP} by applying the rotated Petz recovery channel on $B^m \to B^m E^m$ (which preserves $\mathcal{C}_K$ locally) to permutation-invariant references and pinching with $O(\mathrm{poly}(m))$ spectral projectors.

\paragraph{State convexity and $t$-uniform continuity of $e_\rho(t)$.}
Before applying Eq.~\eqref{eq:S_cmi_profile} to adaptive LOCC, we establish two regularity properties of the regularized profile $e_\rho(t)$ as a function of the state $\rho$. First, for any finite convex combination $\rho = \sum_x p_x \rho_x$ on $\mathcal{H}_{AB}$, expanding
\begin{equation}
\rho^{\otimes m} = \sum_{\mathbf{x}} p_{\mathbf{x}} \bigotimes_{j=1}^{m} \rho_{x_j}
\label{eq:S_rho_m_expand}
\end{equation}
and letting $N_x(\mathbf{x})$ count occurrences of $x$ in $\mathbf{x}$ yields $\prod_x K_{N_x(\mathbf{x})}(t) \le K_m(t)$. By convexity of $E_{K_m(t)}$ and tensor subadditivity Eq.~\eqref{eq:S_EK_prod_sub},
\begin{equation}
E_{K_m(t)}(\rho^{\otimes m})
\le \sum_{\mathbf{x}} p_{\mathbf{x}} \sum_{x} E_{K_{N_x(\mathbf{x})}(t)}\bigl(\rho_x^{\otimes N_x(\mathbf{x})}\bigr).
\label{eq:S_state_conv_step}
\end{equation}
For any fixed $\delta > 0$, convergence of the finitely many limits $e_{\rho_x}(t)$ provides constants $C_x$ obeying $E_{K_k(t)}(\rho_x^{\otimes k}) \le k[e_{\rho_x}(t) + \delta] + C_x$ for all $k \ge 0$. Taking expectations with $\mathbb{E}[N_x] = m p_x$, dividing by $m$, letting $m \to \infty$, and then sending $\delta \downarrow 0$ proves convexity of $e_\rho(t)$ in $\rho$,
\begin{equation}
e_\rho(t) \le \sum_{x} p_x e_{\rho_x}(t) \qquad (\forall t \ge 0).
\label{eq:S_state_conv}
\end{equation}

Second, let $\rho$ and $\sigma$ be bipartite states on $\mathcal{H}_{AB}$ at trace distance $\epsilon := T(\rho, \sigma)$. For any fixed bipartite spectator state $\zeta$ and any $K \ge 1$, discarding $\rho$ and using $\mathcal{C}_1 \otimes \mathcal{C}_K \subseteq \mathcal{C}_K$ with Eq.~\eqref{eq:S_ES_range} gives
\begin{equation}
E_K(\zeta) \le E_K(\rho \otimes \zeta) \le E_K(\zeta) + E_1(\rho) \le E_K(\zeta) + \log d_{AB}.
\label{eq:S_spec_range}
\end{equation}
Applying the Jordan-decomposition coupling of Lemma~\ref{lem:S_cont} to the map $\tau \mapsto E_K(\tau \otimes \zeta)$ (whose range width is at most $\log d_{AB}$ independently of $\zeta$ and $K$) yields
\begin{equation}
\bigl|E_K(\rho \otimes \zeta) - E_K(\sigma \otimes \zeta)\bigr| \le \epsilon\log d_{AB} + \beta(\epsilon).
\label{eq:S_spec_lip}
\end{equation}
Replacing one factor of $\rho^{\otimes m}$ by $\sigma$ at a time in $E_{K_m(t)}(\rho^{\otimes m})$ with Eq.~\eqref{eq:S_spec_lip}, dividing by $m$, and letting $m \to \infty$ proves $t$-uniform continuity of the regularized profile,
\begin{equation}
\bigl|e_\rho(t) - e_\sigma(t)\bigr| \le \epsilon\log d_{AB} + \beta(\epsilon) \qquad \bigl(\forall t \ge 0,\; \epsilon = T(\rho, \sigma)\bigr).
\label{eq:S_reg_cont}
\end{equation}

\paragraph{Complementary LOCC monotone and vanishing-error two-sided balance.}
For any pure tripartite state $|\psi\rangle_{ABC}$ and fixed budget $t \ge 0$, define
\begin{equation}
L_t(\psi) := S(A)_\psi + S(B)_\psi - e_{\psi_{AB}}(t).
\label{eq:S_Lt_def}
\end{equation}
We prove that $L_t(\psi) \ge \sum_x p_x L_t(\psi^x)$ under any refined single-Kraus local measurement. When $C$ acts, $\psi_{AB} = \sum_x p_x \psi_{AB}^x$, so state convexity Eq.~\eqref{eq:S_state_conv} and concavity of $S(A)$ and $S(B)$ immediately give $L_t(\psi) \ge \sum_x p_x L_t(\psi^x)$. When $A$ acts (the case of $B$ follows by symmetry), form the coherent isometric dilation with two outcome registers $R$ and $R'$,
\begin{equation}
|\Omega\rangle_{A' R R' B C} := \sum_{x} \sqrt{p_x}\,|\psi^x\rangle_{A' B C}|x\rangle_R |x\rangle_{R'}.
\label{eq:S_coh_meas}
\end{equation}
Because $A \to A' R R'$ is a local isometry before either register is discarded, $e_{\psi_{A:B}}(t) = e_{\Omega_{B:A'RR'}}(t)$. Discarding $R'$ dephases $R$ into a classical flag $\Omega_{B A' R} = \sum_x p_x \psi^x_{B A'} \otimes |x\rangle\langle x|_R$, whose profile obeys $e_{\Omega_{B:A'R}}(t) \le \sum_x p_x e_{\psi^x_{A'B}}(t)$ by Eq.~\eqref{eq:S_state_conv} and local-isometry invariance. Applying Eq.~\eqref{eq:S_cmi_profile} across $B : A'R : R'$ therefore gives
\begin{equation}
e_{\psi_{AB}}(t) - \sum_{x} p_x e_{\psi^x_{A'B}}(t)
\le e_{\Omega_{B:A'RR'}}(t) - e_{\Omega_{B:A'R}}(t)
\le I(B : R' | A' R)_\Omega.
\label{eq:S_drop_cmi}
\end{equation}
Let $\delta_Y := S(Y)_\psi - \sum_x p_x S(Y)_{\psi^x} \ge 0$ denote the average entropy loss across cut $Y \in \{A, B, C\}$ (with $A'$ replacing $A$ on the output). Using global purity of $|\Omega\rangle$ and of each branch $|\psi^x\rangle$, we evaluate the conditional mutual information directly as
\begin{align}
I(B : R' | A' R)_\Omega
&= S(B | A' R)_\Omega - S(B | A' R R')_\Omega \nonumber \\
&= \sum_{x} p_x \bigl[S(C)_{\psi^x} - S(A')_{\psi^x}\bigr] - \bigl[S(C)_\psi - S(A)_\psi\bigr]
= \delta_A - \delta_C.
\label{eq:S_cmi_eval}
\end{align}
Thus Eq.~\eqref{eq:S_drop_cmi} gives the sharper local measurement bound $e_{\psi_{AB}}(t) - \sum_x p_x e_{\psi^x_{A'B}}(t) \le \delta_A - \delta_C$. Since $\delta_B \ge 0$ and $\delta_C \ge 0$, we have $\delta_A - \delta_C \le \delta_A + \delta_B$, proving average LOCC monotonicity $L_t(\psi) \ge \sum_x p_x L_t(\psi^x)$ for every fixed $t \ge 0$ (extending coherent-register balance \cite{Ishihara2026Preprint} to arbitrary budgets).

Now suppose channels $\Lambda_k \in \overline{\mathrm{LOCC}}$ convert $n_k \to \infty$ copies of $|\varphi\rangle$ into $m_k$ copies of $|\psi\rangle$ ($m_k/n_k \to r > 0$) with vanishing joint trace-distance error $\epsilon_k \to 0$. At each $k$, approximate $\Lambda_k$ within $1/n_k$ by a finite-round protocol whose refined pure leaves $\{p_b, |\xi_b\rangle\}$ satisfy $T(\sum_b p_b \xi_b, \psi^{\otimes m_k}) \le \epsilon'_k := \epsilon_k + 1/n_k \to 0$. By Eq.~\eqref{eq:S_fvdg}, the average leaf infidelity obeys
\begin{equation}
1 - \sum_{b} p_b \langle\psi^{\otimes m_k}|\xi_b|\psi^{\otimes m_k}\rangle \le \epsilon'_k.
\label{eq:S_leaf_infid}
\end{equation}
Concavity of $\sqrt{\cdot}$ and Eq.~\eqref{eq:S_fvdg} therefore give
\begin{equation}
\sum_{b} p_b T\bigl(\xi_b,\, \psi^{\otimes m_k}\bigr)
\le \sum_{b} p_b \sqrt{1 - \langle\psi^{\otimes m_k}|\xi_b|\psi^{\otimes m_k}\rangle}
\le \sqrt{\epsilon'_k} \to 0.
\label{eq:S_leaf_td_avg}
\end{equation}
Evaluate $L_{n_k t}$ at the total block budget $n_k t$, noting that $e_{\rho^{\otimes n}}(nt) = n e_\rho(t)$ directly from Eq.~\eqref{eq:S_profile_lim}. Applying average monotonicity of $L_{n_k t}$, the $t$-uniform continuity Eq.~\eqref{eq:S_reg_cont} on each leaf (and entropy continuity for $S(A)$ and $S(B)$), concavity of $\beta$, and Eq.~\eqref{eq:S_leaf_td_avg} yields
\begin{equation}
m_k\bigl[S(A)_\psi + S(B)_\psi\bigr] - e_{\psi_{AB}^{\otimes m_k}}(n_k t)
\le n_k\bigl[S(A)_\varphi + S(B)_\varphi - e_{\varphi_{AB}}(t)\bigr] + o(n_k).
\label{eq:S_two_sided_finite}
\end{equation}
By $1$-Lipschitz regularity Eq.~\eqref{eq:S_lipschitz}, the rescaled output profile satisfies
\begin{equation}
e_{\psi_{AB}^{\otimes m_k}}(n_k t) = m_k e_{\psi_{AB}}\!\left(\frac{n_k t}{m_k}\right) = m_k e_{\psi_{AB}}(t/r) + o(n_k).
\label{eq:S_rescale_out}
\end{equation}
Substituting Eq.~\eqref{eq:S_rescale_out} into Eq.~\eqref{eq:S_two_sided_finite}, dividing by $n_k$, and letting $k \to \infty$ gives
\begin{equation}
r\bigl[S(A)_\psi + S(B)_\psi - e_{\psi_{AB}}(t/r)\bigr]
\le S(A)_\varphi + S(B)_\varphi - e_{\varphi_{AB}}(t).
\label{eq:S_rev_bal}
\end{equation}
With $\Delta_Y := S(Y)_\varphi - r S(Y)_\psi$, combining Eq.~\eqref{eq:S_rev_bal} with Eq.~\eqref{eq:S_gen_rate} establishes the two-sided balance law Eq.~(5) under vanishing error,
\begin{equation}
-\Delta_A - \Delta_B \le r\, e_{\psi_{AB}}(t/r) - e_{\varphi_{AB}}(t) \le \Delta_C \qquad (\forall t \ge 0).
\label{eq:S_two_sided_sm}
\end{equation}

\paragraph{Heterogeneous-block limit bridge and lossless unidirectional counting.}
To apply $L_{n_k t}$ to heterogeneous product blocks $\rho(\mathbf{m})$ from Eq.~\eqref{eq:S_rho_m_def}, define the heterogeneous finite-block profile limit
\begin{equation}
P(\mathbf{x}, t) := \lim_{n\to\infty} \frac{1}{n} E_{K_n(t)}\bigl(\rho(\lfloor n\mathbf{x}\rfloor)\bigr) \qquad (\mathbf{x} \in \mathbb{R}_+^{N_{\mathrm{sp}}},\; t \ge 0).
\label{eq:S_Pxt_def}
\end{equation}
Replacing floors by ceilings yields subadditivity in $n$, while adding or discarding one copy of species $\ell$ changes $E_K$ by at most $D_\ell = \log(d_A^{(\ell)} d_B^{(\ell)})$. Hence Fekete's lemma guarantees that $P(\mathbf{x}, t)$ exists, is Lipschitz continuous in $\mathbf{x}$, and agrees for every sequence obeying $\mathbf{m}(n) = n\mathbf{x} + o(n)$. For any fixed $n$ and integer vector $\mathbf{m}(n)$, evaluating the block regularization along the subsequence of lengths $n\ell$ ($\ell = 1, 2, \dots$) gives
\begin{equation}
\frac{1}{n} e_{\rho(\mathbf{m}(n))}(nt)
= \lim_{\ell\to\infty} \frac{1}{n\ell} E_{\lfloor 2^{n\ell t}\rfloor}\bigl(\rho(\ell\mathbf{m}(n))\bigr)
= P\!\left(\frac{\mathbf{m}(n)}{n},\, t\right).
\label{eq:S_het_bridge}
\end{equation}
Whenever $\mathbf{m}(n)/n \to \mathbf{x}$, continuity of $P(\cdot, t)$ immediately yields $\lim_{n\to\infty} n^{-1} e_{\rho(\mathbf{m}(n))}(nt) = P(\mathbf{x}, t)$. Applying the leaf-continuity argument at total budget $n_k t$ to the spectator-augmented formation $v_k \to u_k$ of Section~\ref{sec:S4.3} cancels the untouched spectators' cut entropies and, via Eq.~\eqref{eq:S_het_bridge}, equates
\begin{equation}
P(\mathbf{x} + \mathbf{e}_j,\, t) = P(\mathbf{x} + \mathbf{r}_j,\, t) \qquad (\forall t \ge 0),
\label{eq:S_unidir_prof_eq}
\end{equation}
whenever unidirectional vanishing-error formation from $\mathcal{G}$ wastes no cut entropy ($\bar{S}_Y = S(Y)_{\chi_{p_j}}$ for $Y = A, B, C$). Taking the Legendre infimum over $t \ge 0$ (which equals $\bar{b}_s(\mathbf{x})$ by Eqs.~\eqref{eq:S_btilde_def} and \eqref{eq:S_f_legendre} together with $\mathcal{E}(\mathbf{x}, t) = \sum_\ell x_\ell S(C)_{\psi_\ell} + P(\mathbf{x}, t)$) and using homogeneity recovers Eq.~\eqref{eq:S_bbar_replace} without any recovery protocol. Section~\ref{sec:S6.3} lifts both Eq.~\eqref{eq:S_two_sided_sm} and this unidirectional obstruction to fixed errors below unity and derives the quantitative excess-entropy floor $L_{\min} > 0$.

\subsection{Exact GHZ-and-Bell Boundaries, Protocols, and Exponential Converses}
\label{sec:S6.2}

We now derive all exact extremal conversion rates, achievable protocols, and bidirectional exponential fidelity converses between $|\chi_p\rangle$ (and general maximally correlated purifications) and GHZ states plus Bell pairs on $AB$ shown in Fig.~1 and Eq.~(8). Throughout, write $H := h_2(p)$ and $a_0 := 1 - H$.

\paragraph{Source profile for GHZ states and Bell pairs.}
Consider any two-species block supplying $g_n$ copies of $|\mathrm{GHZ}\rangle$ and $b_n$ copies of $|\Phi_+\rangle_{AB}|0\rangle_C$,
\begin{equation}
|\Gamma_n\rangle := |\mathrm{GHZ}\rangle^{\otimes g_n} \otimes \bigl(|\Phi_+\rangle_{AB}|0\rangle_C\bigr)^{\otimes b_n},
\qquad
\frac{g_n}{n} \to g,
\qquad
\frac{b_n}{n} \to b.
\label{eq:S_glp_source}
\end{equation}
Its normalized cut-entropy triple converges to $(S(A), S(B), S(C)) = (g + b,\, g + b,\, g)$, and its $AC$ and $BC$ marginals are separable. On $AB$, $(\Gamma_n)_{AB} = \sigma_0^{\otimes g_n} \otimes \Phi_d$ with $d := 2^{b_n}$ and $|\Phi_d\rangle := d^{-1/2}\sum_{j=1}^d |jj\rangle$. Because appending or discarding $\sigma_0^{\otimes g_n}$ preserves $\mathcal{C}_K$ and PPT, data processing gives
\begin{equation}
E_K\bigl((\Gamma_n)_{AB}\bigr) = E_K(\Phi_d) = \bigl[\log d - \log K\bigr]_+ \qquad (\forall K \ge 1).
\label{eq:S_glp_EK}
\end{equation}
Indeed, testing $\{\Phi_d, \mathbb{I} - \Phi_d\}$ gives the lower bound since every pure state of Schmidt rank at most $K$ has squared overlap at most $\min\{K, d\}/d$ with $|\Phi_d\rangle$. For $K < d$, uniformly averaging the rank-$K$ states $|\phi_S\rangle := K^{-1/2}\sum_{j \in S}|jj\rangle$ over all $K$-element subsets $S \subset \{1, \dots, d\}$ produces a state in $\mathcal{C}_K$ having $|\Phi_d\rangle$ as an eigenvector of eigenvalue $K/d$ (while $\Phi_d \in \mathcal{C}_K$ directly for $K \ge d$), giving the matching upper bound. Dividing Eq.~\eqref{eq:S_glp_EK} by $n$ yields the exact asymptotic profile $[b - t]_+ := \max\{b - t, 0\}$. At the cut-matched choice $(b, g) = (1 - H, H)$ proposed in Refs.~\cite{Linden2005QIP,Groisman2005PRA}, source and target share identical cut entropies $(1, 1, H)$ and identical limiting separable and normalized PPT relative entropies $(1 - H, 0, 0)$ across $(AB, AC, BC)$. Yet the source profile $[1 - H - t]_+$ vanishes at $1 - H < c(p)$ ($0.5310$ versus $0.7219$ at $p = 0.1$), while $e_{\omega_{0.1}}(1 - H) \approx 0.09331449$, as plotted in Fig.~1(a).

\paragraph{Formation boundary and coherent-parity protocol.}
Consider formation of $|\chi_p\rangle$ from $g$ GHZ states and $b$ Bell pairs on $AB$ per target copy. Evaluating Proposition~\ref{prop:S_inf_conv} (or the fixed-error transfer law Eq.~\eqref{eq:S_Steintransfer} of Section~\ref{sec:S6.3}) at budget $t \ge 0$ gives $H + e_{\omega_p}(t) \le g + [b - t]_+$. On $[0, b]$, $e_{\omega_p}(t) - [b - t]_+ = e_{\omega_p}(t) + t - b$ is nondecreasing by the $1$-Lipschitz bound Eq.~\eqref{eq:S_lipschitz}, while on $[b, \infty)$ it equals $e_{\omega_p}(t)$ and is nonincreasing. Hence $t = b$ maximizes the difference globally, yielding the exact profile outer bound in Fig.~1(b),
\begin{equation}
g \ge H + e_{\omega_p}(b).
\label{eq:S_form_outer}
\end{equation}
Along the minimum cut-allowed GHZ line $g = H$, Eq.~\eqref{eq:S_form_outer} forces $e_{\omega_p}(b) = 0$, hence $b \ge c(p)$ by Theorem~2.

We next show that $(b, g) = (c(p), H)$ is achievable under asymptotic LOCC by coherent parity writing. First, $A$ and $B$ use pure-state entanglement dilution \cite{Bennett1996PRA_Conc} to prepare $m$ copies of the coherent Bell superposition
\begin{equation}
|\xi\rangle_{AB} := \sqrt{1 - p}\,|\Phi_+\rangle_{AB} + \sqrt{p}\,|\Phi_-\rangle_{AB},
\label{eq:S_coh_superpos}
\end{equation}
whose computational-basis Schmidt probabilities are $(\sqrt{1 - p} \pm \sqrt{p})^2/2 = 1/2 \pm \sqrt{p(1 - p)}$, so its entanglement entropy equals $c(p)$. Dilution consumes $m[c(p) + o(1)]$ Bell pairs on $AB$ with vanishing joint error. Expanding $|\xi\rangle^{\otimes m}$ in the Bell-phase basis yields $\sum_{v \in \{0,1\}^m} \sqrt{P_v}|B_v\rangle_{AB}$.

Next, one fresh GHZ state writes any chosen binary parity $u \cdot v \pmod 2$ ($u \in \{0, 1\}^m$) coherently into $C$ without disturbing the superposition amplitudes. Using their respective GHZ qubits as controls, $A$ and $B$ apply Pauli $X$ to every data qubit $j$ where $u_j = 1$. Since $(X_A \otimes X_B)|\Phi_\pm\rangle = \pm|\Phi_\pm\rangle$, each branch $|B_v\rangle$ kicks back the sign $(-1)^{u\cdot v}$ onto the GHZ state, transforming it into $(|000\rangle + (-1)^{u\cdot v}|111\rangle)/\sqrt{2}$. Laboratories $A$ and $B$ then measure their GHZ qubits in $\{|\pm\rangle\}$, obtaining bits $a, b \in \{0, 1\}$, and send $a, b$ to $C$. All four outcomes occur with exact probability $1/4$ independently of $v$, leaving $C$ in $(|0\rangle + (-1)^{u\cdot v + a + b}|1\rangle)/\sqrt{2}$. Applying Pauli $Z^{a+b}$ followed by a Hadamard gate at $C$ deterministically prepares $|u\cdot v\rangle_C$ with zero outcome-dependent relative phase, preserving coherence across all $v$.

Fix $\delta > 0$ with $H + 2\delta < 1$. Let $T_{\mathrm{ph}} \subset \{0, 1\}^m$ be the typical phase-string set of cardinality at most $2^{m(H + \delta)}$ and target probability $P(T_{\mathrm{ph}}) = 1 - o(1)$. To prove existence of a low-collision linear encoder, sample a binary parity-check matrix $H_{\mathrm{pc}}$ with $\ell_{\mathrm{pc}} := \lceil m(H + 2\delta)\rceil$ independent uniformly random rows \cite{Bennett1996PRA_Mixed}. For any fixed $v \in T_{\mathrm{ph}}$, each distinct $v' \in T_{\mathrm{ph}}$ collides ($H_{\mathrm{pc}} v' = H_{\mathrm{pc}} v$) with probability $2^{-\ell_{\mathrm{pc}}}$, so a union bound over $T_{\mathrm{ph}}$ bounds the expected collision probability of the sampled typical string by $2^{-m\delta}$. Fix one deterministic matrix $H_{\mathrm{pc}}$ achieving at most this average collision probability (the implemented protocol is then fully deterministic), and use $\ell_{\mathrm{pc}}$ GHZ states to write its $\ell_{\mathrm{pc}}$ parity bits coherently into $C$. At $C$, every syndrome having a unique preimage in $T_{\mathrm{ph}}$ is mapped to that $m$-bit string $|v\rangle_C$. The remaining basis states are mapped injectively to distinct unused $m$-bit strings (possible since $\ell_{\mathrm{pc}} < m$ for large $m$), defining a local isometry at $C$. Because the vectors $|B_v\rangle$ are orthonormal, the decoded pure state has overlap with $|\chi_p\rangle^{\otimes m}$ at least equal to the noncollision typical probability $1 - o(1)$. Contractivity of trace distance absorbs the initial dilution error. Letting $\delta \downarrow 0$ achieves $(b, g) = (c(p), H)$, proving the exact formation corner $b_{\min}^{\,g = H} = c(p)$.

In addition, one GHZ state alone deterministically prepares one copy of $|\chi_p\rangle$ at $(b, g) = (0, 1)$ (an instance of Theorem~3 of Ref.~\cite{Turgut2010PRA}). First apply a Hadamard gate at $C$ to obtain $|\chi_{1/2}\rangle = (|\Phi_+\rangle|0\rangle + |\Phi_-\rangle|1\rangle)/\sqrt{2}$, then perform on $C$ the two-outcome measurement with diagonal Kraus operators
\begin{equation}
K_0 := \operatorname{diag}\bigl(\sqrt{1 - p},\, \sqrt{p}\bigr),
\qquad
K_1 := \operatorname{diag}\bigl(\sqrt{p},\, \sqrt{1 - p}\bigr),
\label{eq:S_ghz_to_chi}
\end{equation}
which obey $K_0^\dagger K_0 + K_1^\dagger K_1 = \mathbb{I}_2$. Outcome $0$ directly produces $|\chi_p\rangle$, while outcome $1$ swaps the amplitudes of $|\Phi_+\rangle|0\rangle$ and $|\Phi_-\rangle|1\rangle$, restored by $Z_A \otimes X_C$. Time sharing $(c(p), H)$ with $(0, 1)$ achieves every point on and above the dashed blue boundary in Fig.~1(b).

\paragraph{General coherent ensemble preparation for arbitrary purifications.}
We next prove that for \emph{every} finite-dimensional tripartite pure state $|\psi\rangle_{ABC}$ with marginal $\rho := \psi_{AB}$, the resource pair $(b, g) = (E_C(\rho), S(\rho))$ is achievable under asymptotic LOCC. Fix $\delta > 0$. By definition of bipartite entanglement cost $E_C(\rho)$, for all large $n$ there exists a state $\sigma_n$ with $T(\sigma_n, \rho^{\otimes n}) \to 0$ admitting a pure-state decomposition $\sigma_n = \sum_\alpha p_\alpha |\phi_\alpha\rangle\langle\phi_\alpha|$ in which every component $|\phi_\alpha\rangle$ has Schmidt rank at most $K := 2^{\lceil n(E_C(\rho) + \delta)\rceil}$. Draw $M_{\mathrm{cb}} := 2^{\lceil n(S(\rho) + \delta)\rceil}$ indices $\alpha_1, \dots, \alpha_{M_{\mathrm{cb}}}$ independently from $\{p_\alpha\}$ and form the empirical average
\begin{equation}
\bar{\sigma}_n := \frac{1}{M_{\mathrm{cb}}}\sum_{i=1}^{M_{\mathrm{cb}}} |\phi_{\alpha_i}\rangle\langle\phi_{\alpha_i}|.
\label{eq:S_emp_avg}
\end{equation}
Let $\Pi$ be a typical spectral projector of $\rho^{\otimes n}$ of rank at most $2^{n(S(\rho) + \delta/2)}$ with $\mathrm{Tr}[(\mathbb{I} - \Pi)\rho^{\otimes n}] \to 0$, so $\eta_n := \mathrm{Tr}[(\mathbb{I} - \Pi)\sigma_n] \to 0$. Because the sampled terms are independent with mean $\sigma_n$, the expected squared Frobenius deviation inside $\Pi$ obeys
\begin{equation}
\mathbb{E}\bigl\|\Pi(\bar{\sigma}_n - \sigma_n)\Pi\bigr\|_F^2 \le \frac{1}{M_{\mathrm{cb}}},
\qquad
\mathbb{E}\bigl\|\Pi(\bar{\sigma}_n - \sigma_n)\Pi\bigr\|_1 \le \sqrt{\frac{\operatorname{rank}\Pi}{M_{\mathrm{cb}}}} \le 2^{-n\delta/4}.
\label{eq:S_emp_hs}
\end{equation}
Meanwhile, $\mathbb{E}\,\mathrm{Tr}[(\mathbb{I} - \Pi)\bar{\sigma}_n] = \eta_n \to 0$. Applying the gentle measurement bound to both $\bar{\sigma}_n$ and $\sigma_n$ (using $\Pi$ solely as an analytical error estimate without projecting the sampled vectors, which preserves their Schmidt-rank bound $K$) yields $\mathbb{E}\,T(\bar{\sigma}_n, \sigma_n) \to 0$. Hence there exists a deterministic codebook $\{|\phi_i\rangle\}_{i=1}^{M_{\mathrm{cb}}}$ of Schmidt rank at most $K$ whose average $\bar{\sigma}_n$ satisfies $T(\bar{\sigma}_n, \rho^{\otimes n}) \to 0$.

Now prepare this codebook coherently using $\log M_{\mathrm{cb}} = n[S(\rho) + \delta] + O(1)$ GHZ states and $\log K = n[E_C(\rho) + \delta] + O(1)$ Bell pairs on $AB$, which supply the shared coherent label and maximally entangled resource
\begin{equation}
|\mathrm{GHZ}_{M_{\mathrm{cb}}}\rangle_{A_1 B_1 C_1} = \frac{1}{\sqrt{M_{\mathrm{cb}}}}\sum_{i=1}^{M_{\mathrm{cb}}} |i\rangle_{A_1}|i\rangle_{B_1}|i\rangle_{C_1},
\qquad
|\Phi_K\rangle_{A_2 B_2} = \frac{1}{\sqrt{K}}\sum_{j=0}^{K-1} |j\rangle_{A_2}|j\rangle_{B_2}.
\label{eq:S_coh_prep_res}
\end{equation}
For each index $i \in \{1, \dots, M_{\mathrm{cb}}\}$, pad the squared Schmidt coefficients of $|\phi_i\rangle$ with zeros to a probability vector $\{w_{j|i}\}_{j=0}^{K-1}$. Conditioned on her label $|i\rangle_{A_1}$, Alice performs on $A_2$ the $K$-outcome diagonal measurement with Kraus operators
\begin{equation}
M_{\ell|i} := \sum_{j=0}^{K-1} \sqrt{w_{(j + \ell)\bmod K\,|\,i}}\,|j\rangle\langle j| \qquad (\ell = 0, \dots, K - 1),
\label{eq:S_cyclic_kraus}
\end{equation}
which satisfy $\sum_{\ell=0}^{K-1} M_{\ell|i}^\dagger M_{\ell|i} = \mathbb{I}_K$ for every $i$. On branch $i$, outcome $\ell$ occurs with probability
\begin{equation}
\bigl\|(M_{\ell|i} \otimes \mathbb{I}_{B_2})|\Phi_K\rangle\bigr\|_2^2
= \frac{1}{K}\sum_{j=0}^{K-1} w_{(j + \ell)\bmod K\,|\,i}
= \frac{1}{K},
\label{eq:S_cyclic_prob}
\end{equation}
strictly independent of $i$. Thus broadcasting $\ell$ from $A$ to $B$ leaks no information about the coherent label $i$. Both $A$ and $B$ apply the cyclic relabeling $|j\rangle \mapsto |(j + \ell)\bmod K\rangle$ on $A_2 B_2$, followed by the $i$-controlled local Schmidt unitaries mapping $\sum_j \sqrt{w_{j|i}}|jj\rangle$ to $|\phi_i\rangle$, producing $M_{\mathrm{cb}}^{-1/2}\sum_{i=1}^{M_{\mathrm{cb}}} |\phi_i\rangle_{A_2 B_2}|i\rangle_{A_1}|i\rangle_{B_1}|i\rangle_{C_1}$. Measuring $A_1$ and $B_1$ in the $M_{\mathrm{cb}}$-dimensional Fourier basis $|F_a\rangle := M_{\mathrm{cb}}^{-1/2}\sum_{i=1}^{M_{\mathrm{cb}}} e^{-2\pi i a i / M_{\mathrm{cb}}}|i\rangle$ with outcomes $a, b \in \{0, \dots, M_{\mathrm{cb}} - 1\}$ leaves a phase $e^{2\pi i(a + b)i / M_{\mathrm{cb}}}$ on $|i\rangle_{C_1}$, which $C$ cancels locally. The resulting pure state $M_{\mathrm{cb}}^{-1/2}\sum_{i=1}^{M_{\mathrm{cb}}} |\phi_i\rangle_{A_2 B_2}|i\rangle_{C_1}$ purifies $\bar{\sigma}_n$. Since $T(\bar{\sigma}_n, \rho^{\otimes n}) \to 0$, Uhlmann's theorem \cite{Uhlmann1976} guarantees a local isometry at $C$ (padding with an unused pure register if necessary) mapping it within vanishing trace distance of $|\psi\rangle^{\otimes n}$. Letting $\delta \downarrow 0$ achieves $(b, g) = (E_C(\rho), S(\rho))$.

\paragraph{Simultaneous distillation boundary, single-qubit filtering, and cycle loss.}
Now consider simultaneous distillation into GHZ states and Bell pairs on $AB$ at rates $g$ and $b$,
\begin{equation}
|\chi_p\rangle^{\otimes n} \longrightarrow |\mathrm{GHZ}\rangle^{\otimes ng + o(n)} \otimes \bigl(|\Phi_+\rangle_{AB}|0\rangle_C\bigr)^{\otimes nb + o(n)}.
\label{eq:S_sim_dist_task}
\end{equation}
Cut monotonicity gives $g \le H$ and $g + b \le 1$, with $\Delta_A = \Delta_B = 1 - g - b$. Applying the lower bound of Eq.~(5) at budget $t \ge 0$ (valid even at fixed error below $1$ under separable channels by Theorem~\ref{thm:S_fixed_two_sided} in Section~\ref{sec:S6.3}) yields $e_{\omega_p}(t) - [b - t]_+ \le 2(1 - g - b)$. Maximizing at $t = b$ gives the solid orange distillation outer bound in Fig.~1(b),
\begin{equation}
e_{\omega_p}(b) \le 2(1 - g - b),
\qquad
g \le \min\!\left\{H,\; 1 - b - \frac{1}{2}e_{\omega_p}(b)\right\}.
\label{eq:S_dist_outer}
\end{equation}
Imposing the full-yield constraint $g + b = 1$ preserving the $A$ and $B$ cut entropies forces $e_{\omega_p}(b) = 0$, hence $b \ge c(p)$ and $g \le 1 - c(p)$ by Theorem~2. Smolin, Verstraete, and Winter \cite{Smolin2005PRA} achieved $(c(p), 1 - c(p))$ and proved its optimality under one-way broadcast from $C$. Equation~\eqref{eq:S_dist_outer} proves that $g_{\max}^{\,g + b = 1} = 1 - c(p)$ remains exact under unrestricted two-way LOCC (and separable channels at fixed error below $1$), while converting distilled GHZ states into $AB$ Bell pairs covers the diagonal segment to $(1, 0)$.

For $0 \le b \le 1 - 2p$, consider the two-outcome local filter on $C$ with Kraus operators
\begin{equation}
L_0 := \operatorname{diag}\!\left(\sqrt{\frac{b}{1 - p}},\, 0\right),
\qquad
L_1 := \operatorname{diag}\!\left(\sqrt{\frac{1 - p - b}{1 - p}},\, 1\right),
\label{eq:S_dist_filter}
\end{equation}
which obey $L_0^\dagger L_0 + L_1^\dagger L_1 = \mathbb{I}_2$. Outcome $0$ occurs with probability $b$ and yields an exact Bell pair $|\Phi_+\rangle_{AB}|0\rangle_C$. Outcome $1$ occurs with probability $1 - b$ and steers the state into $|\chi_{p'}\rangle$ with $p' := p/(1 - b) \in [p, 1/2]$. Applying Eq.~\eqref{eq:S_dist_filter} independently to $n$ copies produces $nb + o(n)$ Bell pairs and $n(1 - b) + o(n)$ copies of $|\chi_{p'}\rangle$ with probability $1 - o(1)$, from which GHZ-only distillation \cite{Smolin2005PRA} extracts $h_2(p')$ GHZ states per copy, giving the strictly concave achievable curve
\begin{equation}
g_{\mathrm{filt}}(b) := (1 - b)\, h_2\!\left(\frac{p}{1 - b}\right),
\qquad
g'_{\mathrm{filt}}(b) = \log\!\left(1 - \frac{p}{1 - b}\right)
\qquad (0 \le b \le 1 - 2p).
\label{eq:S_g_filt}
\end{equation}
Because $g_{\mathrm{filt}}(b)$ is strictly concave on $[0, 1 - 2p)$ with $c(p) < 1 - 2p$ and $g_{\mathrm{filt}}(0) = H$, its upper convex hull with $(c(p), 1 - c(p))$ strictly improves straight-line time sharing between $(0, H)$ and $(c(p), 1 - c(p))$ if and only if the initial slope exceeds the time-sharing secant slope,
\begin{equation}
g'_{\mathrm{filt}}(0) = \log(1 - p) > -\frac{H + c(p) - 1}{c(p)},
\label{eq:S_filt_crit}
\end{equation}
which holds for $0 < p < p_{\mathrm{crit}} \approx 0.311788$ (including $p = 0.1$). Across this regime, there is a unique interior tangent point $b_{\tan} \in (0, c(p))$ solving $[g_{\mathrm{filt}}(b) - (1 - c(p))]/(b - c(p)) = g'_{\mathrm{filt}}(b)$ ($b_{\tan} \approx 0.572348$ and $g_{\mathrm{filt}}(b_{\tan}) \approx 0.335551$ at $p = 0.1$). Following $g_{\mathrm{filt}}(b)$ on $[0, b_{\tan}]$, the tangent line on $[b_{\tan}, c(p)]$, and $1 - b$ on $[c(p), 1]$ produces the dashed orange achievable boundary in Fig.~1(b). For $p \ge p_{\mathrm{crit}}$, the curve $g_{\mathrm{filt}}(b)$ lies strictly below straight-line time sharing on $(0, c(p))$, so its upper convex hull with $(c(p), 1 - c(p))$ reduces to straight-line time sharing. More generally, choose $0 \le x < p < y \le 1/2$ with $p = wx + (1 - w)y$, and apply the diagonal Kraus operators $\operatorname{diag}(\sqrt{w(1 - x)/(1 - p)}, \sqrt{wx/p})$ and $\operatorname{diag}(\sqrt{(1 - w)(1 - y)/(1 - p)}, \sqrt{(1 - w)y/p})$ on $C$. This decomposes $|\chi_p\rangle$ into $|\chi_x\rangle$ (probability $w$, full-yield distilled) and $|\chi_y\rangle$ (probability $1 - w$, GHZ-distilled), achieving $(b, g) = (w c(x),\, w[1 - c(x)] + (1 - w)h_2(y))$, which reduces to Eq.~\eqref{eq:S_g_filt} at $x = 0$ and yields a slight further improvement even when $p \ge p_{\mathrm{crit}}$.

Because $1 - H < c(p)$ for all $0 < p < 1/2$, the cut-matched point $(1 - H, H)$ violates both Eq.~\eqref{eq:S_form_outer} and Eq.~\eqref{eq:S_dist_outer}. At $p = 0.1$ and $b = 1 - H \approx 0.5310$, formation requires $g \ge H + e_{\omega_{0.1}}(1 - H) \approx 0.562310$ whereas simultaneous distillation yields $g \le H - e_{\omega_{0.1}}(1 - H)/2 \approx 0.422338$, isolating $H \approx 0.468996$ strictly inside the white forbidden corridor and proving bidirectional incomparability. Comparing $(c(p), H)$ with $(c(p), 1 - c(p))$ at fixed Bell rate $c(p)$ gives the net GHZ cycle loss $\Delta_{\mathrm{GHZ}} = H + c(p) - 1 = E_C(\omega_p) - E_D(\omega_p)$. More generally, let $|\psi\rangle_{ABC}$ purify any finite-dimensional maximally correlated state $\rho_{AB} = V a V^\dagger$, for which $S := S(A)_\psi = S(B)_\psi = S(\rho_A)$ and $H_\rho := S(C)_\psi = S(\rho_{AB})$. Under formation along $g = H_\rho$, Eq.~(4) at $t = b$ forces $e_{\rho_{AB}}(b) = 0$ and hence $b \ge E_F(\rho_{AB}) = E_C(\rho_{AB})$ by Theorem~2, matched by the general coherent ensemble-preparation protocol above. Under simultaneous distillation along $g + b = S$, Eq.~(5) at $t = b$ forces $b \ge E_F(\rho_{AB})$ and $g \le S(\rho_A) - E_F(\rho_{AB})$, matched by the Smolin-Verstraete-Winter broadcast protocol \cite{Smolin2005PRA}. Both extremal corners $(E_C(\rho_{AB}), H_\rho)$ and $(E_C(\rho_{AB}), S(\rho_A) - E_C(\rho_{AB}))$ are therefore exact, with cycle loss
\begin{equation}
\Delta_{\mathrm{GHZ}} = H_\rho + E_C(\rho_{AB}) - S(\rho_A) = E_C(\rho_{AB}) - E_D(\rho_{AB}),
\label{eq:S_mc_cycle_exact}
\end{equation}
since $E_D(\rho_{AB}) = S(\rho_A) - H_\rho$ by Eq.~\eqref{eq:S_mc_strong_irrev}.

\paragraph{Proportional conversion brackets.}
For proportional formation converting one cut-matched unit $(1 - H, H)$ into $r$ copies of $|\chi_p\rangle$, Eq.~\eqref{eq:S_form_outer} applied at $(b, g) = (a_0/r, H/r)$ yields
\begin{equation}
r\bigl[H + e_{\omega_p}(a_0/r)\bigr] \le H,
\label{eq:S_glp_rate}
\end{equation}
whose left-hand side increases strictly in $r$ from below $H$ at $r = a_0/c(p)$ to above $H$ at $r = 1$, defining a unique ceiling $r_{\max} \in (a_0/c(p), 1)$. Allocating the coherent-parity protocol to a rate approaching $a_0/c(p)$ consumes all $a_0$ Bell pairs and leaves $H[1 - a_0/c(p)]$ GHZ states for single-GHZ preparation, achieving total yield
\begin{equation}
\frac{a_0}{c(p)} + H\left(1 - \frac{a_0}{c(p)}\right) = H + \frac{(1 - H)^2}{c(p)},
\label{eq:S_achiev_sum}
\end{equation}
proving Eq.~(8). At $p = 0.1$, we have $H \approx 0.46899559$, $a_0 \approx 0.53100441$, and $c(0.1) \approx 0.72192809$. Evaluating Eq.~(8) yields $r_{\mathrm{form}}^{\mathrm{ach}} \approx 0.85956867$ and $r_{\max} \approx 0.89601053$, giving the outward-rounded rigorous bracket
\begin{equation}
0.85956 \le r_{\mathrm{form}}^{\mathrm{opt}} \le 0.89602.
\label{eq:S_r_exact}
\end{equation}
An explicit single-parameter test with $\lambda = 1/4$ ($\eta_{1/4} = 3/5$) and $y = 1/5$ certifies $r_{\max} < 0.898$ without inverting $h_2$. Setting $\nu = \ln 7/\ln 5 \approx 1.209062$ ($s = 2/\nu - 1 \approx 0.654175$) satisfies $\phi_\nu(1/5) = 3/5 = \eta_{1/4}$, giving
\begin{equation}
\|X_{1/4}\|_{\nu\to 2}^2 = G_{1/4,\nu}(1/5) = \frac{4}{5}\left(\frac{7}{8}\right)^{2/\nu} \approx 0.641448,
\qquad
b_{\mathrm{lin}} := -0.1\log 4 - \log\|X_{1/4}\|_{\nu\to 2}^2 \approx 0.440597,
\label{eq:S_rat_check}
\end{equation}
whence $e_{\omega_{0.1}}(t) \ge b_{\mathrm{lin}} - st$ and $r_{\max} \le (H + s a_0)/(H + b_{\mathrm{lin}}) \approx 0.897507 < 0.898$.

Similarly, for proportional simultaneous distillation producing $r$ cut-matched units $(1 - H, H)$ per copy of $|\chi_p\rangle$, Eq.~\eqref{eq:S_dist_outer} gives $e_{\omega_p}(r a_0) \le 2(1 - r)$ (whose left-hand side minus $2(1 - r)$ increases strictly with $r$), yielding $r_{\mathrm{dist}}^{\mathrm{ub}} \approx 0.94300606$ at $p = 0.1$. On the achievable side, solving $(1 - r a_0)h_2(p/(1 - r a_0)) = r H$ via Eq.~\eqref{eq:S_g_filt} yields $r_{\mathrm{dist}}^{\mathrm{filt}} \approx 0.81320832$ (hitting $g_{\mathrm{filt}}$ at $b = r_{\mathrm{dist}}^{\mathrm{filt}} a_0 \approx 0.431817 < b_{\tan}$, well above straight-line time sharing $0.76956823$), giving the outward-rounded rigorous bracket
\begin{equation}
0.81320 \le r_{\mathrm{dist}}^{\mathrm{opt}} \le 0.94301.
\label{eq:S_r_dist_exact}
\end{equation}

\paragraph{Exponential fidelity converses in both directions.}
We first prove that for the unassisted cut-matched source Eq.~\eqref{eq:S_glp_source} with $g_n = nH + o(n)$ and $b_n = n a_0 + o(n)$, the squared fidelity decays exponentially at every fixed formation rate $r > r_{\max}$ ($m = rn + o(n)$ targets). Set $M_g := 2^{g_n}$ and $K := 2^{b_n}$. Expanding the $g_n$ GHZ states in the computational basis writes $|\Gamma_n\rangle = M_g^{-1/2}\sum_{i=1}^{M_g} |v_i\rangle_{AB}|i\rangle_C$, where each normalized $|v_i\rangle_{AB}$ has Schmidt rank $K$ across $A:B$. By operator Cauchy-Schwarz,
\begin{equation}
\Gamma_n \le \sum_{i=1}^{M_g} v_i \otimes |i\rangle\langle i|_C = M_g\,\Omega_{\mathrm{in}},
\qquad
\Omega_{\mathrm{in}} := \frac{1}{M_g}\sum_{i=1}^{M_g} v_i \otimes |i\rangle\langle i|_C \in \mathcal{T}_K,
\label{eq:S_direct_source}
\end{equation}
where $\mathcal{T}_K$ is defined in Eq.~\eqref{eq:S_Talt} below. Hence $\omega_n := \Lambda_n(\Gamma_n)$ obeys $\omega_n \le M_g\,\Omega_{\mathrm{out}}$ for some $\Omega_{\mathrm{out}} \in \mathcal{T}_K$.

Fix $\delta > 0$, and retain only those terms of $|\chi_p\rangle^{\otimes m}$ whose Bell phase strings $v \in \{0, 1\}^m$ obey $\bigl||v|/m - p\bigr| \le \delta$. Denote this unnormalized vector by $|w\rangle$, its orthogonal remainder by $|w_\perp\rangle := |\chi_p\rangle^{\otimes m} - |w\rangle$, and the projector onto the span of the retained $|B_v\rangle$ on $AB$ by $\Pi$. By Hoeffding's inequality \cite{Hoeffding1963JASA}, $\|w_\perp\|^2 \le 2e^{-2m\delta^2}$. Set $\ell_p^{\mathrm{ph}} := \log[(1 - p)/p]$. Every retained string satisfies $P_v \le 2^{-m(H - \delta \ell_p^{\mathrm{ph}})}$. For every product term $\sigma \otimes \tau$ with $\sigma \in \mathcal{C}_K$ and $\tau \le \mathbb{I}_C$,
\begin{equation}
\langle w|\sigma \otimes \tau|w\rangle
\le \mathrm{Tr}\!\left[\sigma \sum_{v\ \text{retained}} P_v |B_v\rangle\langle B_v|\right]
\le 2^{-m(H - \delta \ell_p^{\mathrm{ph}})}\mathrm{Tr}(\sigma\Pi).
\label{eq:S_direct_w}
\end{equation}
For any fixed $s \in (0, 1)$, take the optimal parameters $\lambda, \nu, \ell_\lambda$ from Section~\ref{sec:S4.3}. On the retained subspace, $W_m(X_\lambda) \ge \lambda^{m(p + \delta)}\Pi$. Combining Eqs.~\eqref{eq:S_WM_mixed} and \eqref{eq:S_bp_exact} therefore yields
\begin{equation}
\mathrm{Tr}(\sigma\Pi)
\le K^s \ell_\lambda^{2m} \lambda^{-m(p + \delta)}
= 2^{s b_n - m[b_p(s) - \delta|\log\lambda|]}.
\label{eq:S_direct_Pi}
\end{equation}
By convexity, every $\Omega_{\mathrm{out}} \in \mathcal{T}_K$ satisfies the product of Eqs.~\eqref{eq:S_direct_w} and \eqref{eq:S_direct_Pi}. Let $f_n := \mathrm{Tr}(\omega_n \chi_p^{\otimes m})$ be the squared fidelity. Applying the triangle inequality to $\sqrt{\omega_n}(|w\rangle + |w_\perp\rangle)$ and inserting $\omega_n \le 2^{g_n} \Omega_{\mathrm{out}}$ yields
\begin{equation}
\sqrt{f_n} \le 2^{\{g_n + s b_n - m[H + b_p(s) - \delta(\ell_p^{\mathrm{ph}} + |\log\lambda|)]\}/2} + \sqrt{2}\,e^{-m\delta^2}.
\label{eq:S_direct_exp}
\end{equation}
Whenever $r[H + b_p(s)] > H + s a_0$ holds for some $s \in (0, 1)$, choosing a sufficiently small fixed $\delta > 0$ makes both terms in Eq.~\eqref{eq:S_direct_exp} decay exponentially in $n$. By Legendre inversion Eq.~\eqref{eq:S_inversion}, such an $s \in (0, 1)$ exists if and only if $r[H + e_{\omega_p}(a_0/r)] > H$, namely $r > r_{\max}$. Thus squared fidelity $f_n$ and $1 - T_n \le f_n$ decay exponentially at every fixed $r > r_{\max}$.

At unit rate ($r = 1$) without typical truncation, setting $\lambda = p/(1 - p)$ writes $\omega_p^{\otimes n} = (1 - p)^n W_n(X_\lambda)$, so $\Omega_{\mathrm{out}} \le (\Omega_{\mathrm{out}})_{AB} \otimes \mathbb{I}_C$ and Eq.~\eqref{eq:S_WM_mixed} yield
\begin{equation}
f_n \le 2^{g_n}\mathrm{Tr}\!\left[(\Omega_{\mathrm{out}})_{AB}\,\omega_p^{\otimes n}\right]
\le 2^{g_n + s b_n}\bigl[(1 - p)\|X_\lambda\|_{\nu\to 2}^2\bigr]^n
\qquad \bigl(s \in (0, 1),\; \nu = 2/(1 + s)\bigr).
\label{eq:S_unit_exp_tight}
\end{equation}
Choosing $s = 1 - 2p$ maximizes $G_{\lambda,\nu}$ at $y = 1$ with $\|X_\lambda\|_{\nu\to 2}^2 = 2^{-s}$, giving the closed-form exponent $-\log(1 - p) - 2pH$ ($\approx 0.05820397$ at $p = 0.1$). At $p = 0.1$ ($\lambda = 1/9$), choosing $y = 1/6$ and $\nu = \ln(204/29)/\ln 6$ satisfies $\phi_\nu(1/6) = 4/5 = \eta_{1/9}$ and yields $(1 - p)\|X_{1/9}\|_{\nu\to 2}^2 = (233/360)(204/233)^{2/\nu}$, sharpening the certified unit-rate forward exponent to $0.06651049$.

We also certify an elementary exponential fidelity converse in the \emph{reverse} direction at unit rate ($|\chi_p\rangle^{\otimes n} \to |\Gamma_n\rangle$ under any separable channel $\Lambda_n(X) = \sum_i (A_i \otimes B_i \otimes C_i) X (A_i \otimes B_i \otimes C_i)^\dagger$), with $g_n = nH + o(n)$ and $b_n = n a_0 + o(n)$. Here $(\Gamma_n)_A$ and $(\Gamma_n)_B$ are maximally mixed on support dimension $D' := 2^{g_n + b_n} = 2^{n + o(n)}$, while $(\Gamma_n)_{AB} \in \mathcal{C}_K$ with $K := 2^{b_n}$. Decompose $|\chi_p\rangle^{\otimes n} = \sum_{j=0}^n \sqrt{\pi_j}\,|v_j\rangle$ into its $n + 1$ orthogonal sectors of Bell-phase weight $j$, where $\pi_j = \binom{n}{j} p^j (1 - p)^{n - j}$ and $P_j$ projects onto weight-$j$ Bell strings on $AB$. Fixing any $\lambda, s \in (0, 1)$ with $\nu = 2/(1 + s)$, we have $W_n(X_\lambda) \ge \lambda^j P_j$, so Eq.~\eqref{eq:S_WM_mixed} bounds
\begin{equation}
\max_{\sigma \in \mathcal{C}_K} \mathrm{Tr}(P_j \sigma) \le \alpha_j := \lambda^{-j} K^s \|X_\lambda\|_{\nu\to 2}^{2n}.
\label{eq:S_rev_alpha_j}
\end{equation}
For each branch $i$, set $h_{Ai} := \mathrm{Tr}(A_i^\dagger A_i)$, $h_{Bi} := \mathrm{Tr}(B_i^\dagger B_i)$, and $c_{ij} := \mathrm{Tr}[(v_j)_C C_i^\dagger C_i]$. Fix a threshold $\Lambda_j > 0$, let $Q_{Ai}$ project onto left singular directions of $A_i$ with squared singular value above $\Lambda_j h_{Ai}/D'$ (rank at most $D'/\Lambda_j$), and write $A_i^{\mathrm{sm}} := (\mathbb{I} - Q_{Ai})A_i$ (so $\|A_i^{\mathrm{sm}}\|_\infty^2 \le \Lambda_j h_{Ai}/D'$). Because $(\Gamma_n)_A = \mathbb{I}_{D'}/D'$, the large-singular-value contribution to sector fidelity $f^{(j)} := \sum_i |\langle\Gamma_n|(A_i \otimes B_i \otimes C_i)|v_j\rangle|^2$ has root at most $\Lambda_j^{-1/2}$. For the remaining part, set $U_i := A_i^{\mathrm{sm}} \otimes B_i$. Using $P_j|v_j\rangle = |v_j\rangle$, Cauchy-Schwarz, preservation of $\mathcal{C}_K$ under $U_i^\dagger$, and flatness of $(\Gamma_n)_B = \mathbb{I}_{D'}/D'$ gives
\begin{align}
\bigl|\langle\Gamma_n|(U_i P_j \otimes C_i)|v_j\rangle\bigr|^2
&\le c_{ij}\, \mathrm{Tr}\!\bigl[P_j U_i^\dagger (\Gamma_n)_{AB} U_i\bigr]
\le c_{ij}\,\alpha_j\, \mathrm{Tr}\!\Bigl[\bigl(A_i^{\mathrm{sm}} (A_i^{\mathrm{sm}})^\dagger \otimes B_i B_i^\dagger\bigr)(\Gamma_n)_{AB}\Bigr] \nonumber \\
&\le c_{ij}\,\alpha_j\,\frac{\Lambda_j h_{Ai}}{D'}\,\mathrm{Tr}\!\bigl(B_i B_i^\dagger (\Gamma_n)_B\bigr)
= c_{ij}\,\alpha_j\,\frac{\Lambda_j h_{Ai} h_{Bi}}{(D')^2}.
\label{eq:S_rev_exp_branch}
\end{align}
Tracing $\sum_i A_i^\dagger A_i \otimes B_i^\dagger B_i \otimes C_i^\dagger C_i = \mathbb{I}$ against $\mathbb{I}_{A^n} \otimes \mathbb{I}_{B^n} \otimes (v_j)_C$ yields $\sum_i c_{ij} h_{Ai} h_{Bi} = D^2$ with $D := 2^n$. Taking square roots gives $\sqrt{f^{(j)}} \le \Lambda_j^{-1/2} + \sqrt{\Lambda_j \alpha_j}\,(D/D')$. Balancing at $\Lambda_j = D'/(D\sqrt{\alpha_j})$ yields $f^{(j)} \le 4(D/D')\sqrt{\alpha_j}$. Because $|\chi_p\rangle^{\otimes n}$ is a coherent sum of $n + 1$ sectors, Cauchy-Schwarz costs only a factor $n + 1$,
\begin{equation}
f_n^{\mathrm{rev}}
\le (n + 1)\sum_{j=0}^{n} \pi_j f^{(j)}
\le 4(n + 1)\frac{D}{D'} K^{s/2} \|X_\lambda\|_{\nu\to 2}^n \left(1 - p + \frac{p}{\sqrt{\lambda}}\right)^n.
\label{eq:S_rev_exp_final}
\end{equation}
At $p = 0.1$, choosing $\lambda = 4/9$, $y = 1/4$, and $\nu = \ln(76/11)/\ln 4$ ($s = 2/\nu - 1$) satisfies $\phi_\nu(1/4) = 5/13 = \eta_{4/9}$ and gives $\|X_{4/9}\|_{\nu\to 2}^2 = (29/32)(76/87)^{2/\nu}$, certifying exponential decay $f_n^{\mathrm{rev}} \le 2^{-0.0251405 n + o(n)}$. Both exponential bounds apply to the unassisted product inputs above (an independent auxiliary mixture preparing the ideal target with probability $1/n$ on an orthogonally flagged branch has sublinear local entropy yet squared fidelity at least $1/n$).

\subsection{Tripartite Hypothesis Testing, Fixed-Error Two-Sided Balance, Stability, and Catalysts}
\label{sec:S6.3}

We now lift both sides of the two-sided balance law Eq.~(5), Theorem~1, and Corollary~1 to fixed joint trace-distance errors strictly below $1$ under separable channels. We then prove the quantitative unidirectional compression bound $L_{\min} > 0$, extend the reversible count to mixed generators, and determine the exact correlated-catalyst error threshold $\delta_{\min}(p) = 1 - \sqrt{h_2(p)}$.

\paragraph{Tripartite comparison set and logarithmic spectral-grouping bound.}
Let $\mathcal{D}(C)$ be the set of density operators on $\mathcal{H}_C$, and define
\begin{equation}
\mathcal{T}_K := \operatorname{conv}\bigl\{\sigma_{AB} \otimes \tau_C : \sigma_{AB} \in \mathcal{C}_K(A:B),\; \tau_C \in \mathcal{D}(C)\bigr\}.
\label{eq:S_Talt}
\end{equation}
This set consists of mixtures of products across $AB:C$ whose $AB$ factors have Schmidt number at most $K$. It is compact by Carath\'{e}odory's theorem, contains $\mathbb{I}_{ABC}/d_{ABC}$, and obeys $\mathcal{T}_K \otimes \mathcal{T}_L \subseteq \mathcal{T}_{KL}$. Every tripartite separable channel (including every channel in $\overline{\mathrm{LOCC}}$) maps $\mathcal{T}_K$ into the corresponding output set at the same $K$, because every product Kraus operator $A_j \otimes B_j \otimes C_j$ preserves product structure across $AB:C$ and cannot raise pure-state Schmidt rank on $AB$.

Denote the relative-entropy distance to $\mathcal{T}_K$ by $E_{\mathcal{T}_K}(\omega) := \inf_{\Omega \in \mathcal{T}_K} D(\omega\|\Omega)$. For any pure tripartite state $|\psi\rangle_{ABC}$ with marginal $\rho := \psi_{AB}$ and dimension $d := d_A d_B$, we prove
\begin{equation}
F_K(\psi) \le E_{\mathcal{T}_K}(\psi) \le F_K(\psi) + 2 + \log\!\bigl(1 + \lceil\log(2d)\rceil\bigr).
\label{eq:S_liftbound}
\end{equation}
For the lower bound, every $\Omega = \sum_i p_i \sigma_i \otimes \tau_i \in \mathcal{T}_K$ satisfies $\tau_i \le \mathbb{I}_C$, so $\Omega \le \Omega_{AB} \otimes \mathbb{I}_C$ with $\Omega_{AB} \in \mathcal{C}_K$. Full-rank smoothing and operator monotonicity of the logarithm yield
\begin{equation}
D(\psi\|\Omega) = -\mathrm{Tr}(\psi\log\Omega) \ge -\mathrm{Tr}(\rho\log\Omega_{AB}) \ge F_K(\psi).
\label{eq:S_lift_lower}
\end{equation}

For the upper bound, take any $\sigma_0 \in \mathcal{C}_K$ with $D(\rho\|\sigma_0) < \infty$, and define the smoothed reference $\sigma := (\sigma_0 + \mathbb{I}_{AB}/d)/2 \in \mathcal{C}_K$. Since $\sigma \ge \sigma_0/2$, smoothing adds at most $1$ bit to the divergence, and every eigenvalue $x$ of $\sigma$ lies in $[1/(2d), 1]$. Group the eigenvalues of $\sigma$ into dyadic shells indexed by the integer $\ell := \lceil -\log x\rceil \in \{0, 1, \dots, \lceil\log(2d)\rceil\}$, so that
\begin{equation}
2^{-\ell} \le x < 2^{-\ell + 1},
\qquad
\text{equivalently} \quad x^{-1} \le 2^\ell \ \ \text{and} \ \ \ell < 1 - \log x.
\label{eq:S_dyadic_shell}
\end{equation}
Let $P_\ell$ be the spectral projector of $\sigma$ onto shell $\ell$, and write $(P_\ell \otimes \mathbb{I}_C)|\psi\rangle = \sqrt{p_\ell}\,|\psi_\ell\rangle$. Retain only the $J \le 1 + \lceil\log(2d)\rceil$ occupied shells with $p_\ell > 0$, for which $\{|\psi_\ell\rangle\}$ are orthonormal and $|\psi\rangle = \sum_\ell \sqrt{p_\ell}\,|\psi_\ell\rangle$.

Decompose $\sigma = \sum_i w_i |v_i\rangle\langle v_i|$ into normalized vectors $|v_i\rangle$ of Schmidt rank at most $K$. For each occupied shell $\ell$, define the unnormalized partner vectors on $C$ by
\begin{equation}
|c_{i\ell}\rangle := \bigl(\langle v_i|\sigma^{-1} \otimes \mathbb{I}_C\bigr)|\psi_\ell\rangle.
\label{eq:S_partner_vec}
\end{equation}
Using $\sum_i w_i |v_i\rangle\langle v_i|\sigma^{-1} = \mathbb{I}_{AB}$ yields the exact expansion and weighted norm bound
\begin{equation}
|\psi_\ell\rangle = \sum_{i} w_i |v_i\rangle |c_{i\ell}\rangle,
\qquad
\sum_{i} w_i \|c_{i\ell}\|^2 = \langle\psi_\ell|(\sigma^{-1} \otimes \mathbb{I}_C)|\psi_\ell\rangle \le 2^\ell,
\label{eq:S_partner_norm}
\end{equation}
where the inequality follows from $P_\ell \sigma^{-1} P_\ell \le 2^\ell P_\ell$. Let $|\hat{c}_{i\ell}\rangle$ be the unit vector along $|c_{i\ell}\rangle$ (chosen arbitrarily if $|c_{i\ell}\rangle = 0$), and define $R_\ell := \sum_i w_i v_i \otimes \hat{c}_{i\ell} \in \mathcal{T}_K$. For any test vector $|\phi\rangle$, applying Cauchy-Schwarz to Eq.~\eqref{eq:S_partner_norm} yields
\begin{equation}
|\langle\phi|\psi_\ell\rangle|^2
= \left|\sum_{i} \bigl(\sqrt{w_i}\|c_{i\ell}\|\bigr)\bigl(\sqrt{w_i}\langle\phi|(|v_i\rangle|\hat{c}_{i\ell}\rangle)\bigr)\right|^2
\le \left(\sum_{i} w_i \|c_{i\ell}\|^2\right)\langle\phi|R_\ell|\phi\rangle
\le 2^\ell \langle\phi|R_\ell|\phi\rangle,
\label{eq:S_Rl_dom}
\end{equation}
so $\psi_\ell \le 2^\ell R_\ell$. Forming the uniform mixture $\Omega := J^{-1}\sum_\ell R_\ell \in \mathcal{T}_K$ gives $\Omega \ge M := J^{-1}\sum_\ell 2^{-\ell}\psi_\ell$, where $M$ is diagonal in $\{|\psi_\ell\rangle\}$ and contains $|\psi\rangle$ in its support. Adding $u\mathbb{I}$ to both sides, applying operator monotonicity of $\log$, letting $u \downarrow 0$, and using $\ell < 1 - \log x$ from Eq.~\eqref{eq:S_dyadic_shell} yields
\begin{align}
D(\psi\|\Omega)
&\le -\langle\psi|\log M|\psi\rangle = \log J + \sum_{\ell} p_\ell \ell \nonumber \\
&\le \log J + 1 - \mathrm{Tr}(\rho\log\sigma)
\le S(C)_\psi + D(\rho\|\sigma_0) + \log J + 2.
\label{eq:S_lift_finish}
\end{align}
Taking the infimum over $\sigma_0$ proves Eq.~\eqref{eq:S_liftbound}. Whenever $\log d = O(n)$, the additive overhead is $O(\log(n + 1))$ uniformly in $K$.

\paragraph{General regularized full-separability identity.}
Specializing Eq.~\eqref{eq:S_liftbound} to $K = 1$, where $\mathcal{T}_1$ is the set of fully separable tripartite states, yields an unconditional regularized identity saturating the single-copy bound of Plenio and Vedral \cite{PlenioVedral2001JPA} (see Ref.~\cite{Zhu2010NJP} for single-copy saturation in special classes).

\begin{proposition}[Regularized full-separability identity]
\label{prop:S_fullsep}
For every finite-dimensional pure tripartite state $|\psi\rangle_{ABC}$,
\begin{equation}
E_{R, A:B:C}^\infty(\psi) = S(C)_\psi + E_{R, A:B}^\infty(\psi_{AB}) = S(A)_\psi + E_{R, B:C}^\infty(\psi_{BC}) = S(B)_\psi + E_{R, A:C}^\infty(\psi_{AC}).
\label{eq:S_fullsep}
\end{equation}
\end{proposition}

\begin{proof}
Applying Eq.~\eqref{eq:S_liftbound} at $K = 1$ to $\psi^{\otimes n}$, dividing by $n$, and letting $n \to \infty$ gives the first equality; permutation symmetry of $\mathcal{T}_1$ yields the remaining two.
\end{proof}

Regularization is strictly necessary in Proposition~\ref{prop:S_fullsep}, as certified unconditionally on the three-qubit state $|\zeta\rangle := (2|000\rangle + |101\rangle + |110\rangle)/\sqrt{6}$ of Ref.~\cite{Galvao2000JPA}, whose single-copy $AB$ distance obeys $E_R(\zeta_{AB}) \approx 0.35476 > 0.354$ and whose cut entropies are $S(A) = h_2(1/3)$ and $S(C) = h_2(1/6)$. Tracing out $A$ gives $\zeta_{BC} = \frac{2}{3}|00\rangle\langle 00| + \frac{1}{3}\Psi_+$ with $|\Psi_\pm\rangle := (|01\rangle \pm |10\rangle)/\sqrt{2}$. Averaging $(|v_\theta\rangle\langle v_\theta|)^{\otimes 2}$ for $|v_\theta\rangle := \sqrt{5/6}|0\rangle + e^{i\theta}\sqrt{1/6}|1\rangle$ over $\theta \in [0, 2\pi)$ builds the separable state
\begin{equation}
\sigma_{BC} = \frac{25}{36}|00\rangle\langle 00| + \frac{10}{36}\Psi_+ + \frac{1}{36}|11\rangle\langle 11|,
\label{eq:S_galvao_sep}
\end{equation}
yielding the upper bound
\begin{equation}
E_R^\infty(\zeta_{BC}) \le D(\zeta_{BC}\|\sigma_{BC}) = \frac{2}{3}\log\frac{24}{25} + \frac{1}{3}\log\frac{6}{5} \approx 0.04841568.
\label{eq:S_galvao_ub}
\end{equation}
Conversely, define the Hermitian operator
\begin{equation}
W := \frac{24}{25}|00\rangle\langle 00| + \frac{6}{5}\Psi_+ + \frac{4}{5}\Psi_-.
\label{eq:S_galvao_W}
\end{equation}
Its partial transpose $W^{T_B}$ has eigenvalues $\{1, 1, 1, -1/25\}$, so $\|W^{T_B}\|_\infty = 1$. Hence every normalized $n$-copy PPT state $\tau_n$ obeys $\mathrm{Tr}(W^{\otimes n}\tau_n) = \mathrm{Tr}[(W^{T_B})^{\otimes n}\tau_n^{T_B}] \le 1$. Measure $\zeta_{BC}^{\otimes n}$ and $\tau_n$ in the product eigenbasis of $W$, obtaining distributions $P$ and $Q$. Although $W$ vanishes on $|11\rangle\langle 11|$, its eigenvalues $w_{\mathbf{k}}$ are strictly positive on the occupied index set $\mathcal{I}_+ := \{\mathbf{k} : P_{\mathbf{k}} > 0\}$ and nonnegative elsewhere, so restricting the variational bound Eq.~\eqref{eq:S_var_D} to $\mathcal{I}_+$ yields
\begin{equation}
D(\zeta_{BC}^{\otimes n} \| \tau_n)
\ge \sum_{\mathbf{k} \in \mathcal{I}_+} P_{\mathbf{k}}\log w_{\mathbf{k}} - \log\!\left(\sum_{\mathbf{k} \in \mathcal{I}_+} Q_{\mathbf{k}} w_{\mathbf{k}}\right)
\ge n\mathrm{Tr}(\zeta_{BC}\log W) - \log\mathrm{Tr}(W^{\otimes n}\tau_n)
\ge n D(\zeta_{BC} \| \sigma_{BC}),
\label{eq:S_galvao_lb}
\end{equation}
with $\log W$ evaluated on $\operatorname{supp}(\zeta_{BC})$, proving $E_R^\infty(\zeta_{BC}) = D(\zeta_{BC}\|\sigma_{BC})$ unconditionally. Substituting into Eq.~\eqref{eq:S_fullsep} yields
\begin{equation}
E_R^\infty(\zeta_{AB}) = S(A) - S(C) + E_R^\infty(\zeta_{BC}) = h_2(1/6) - \frac{1}{3} \approx 0.31668909 < E_R(\zeta_{AB}).
\label{eq:S_galvao_exact}
\end{equation}
Proposition~\ref{prop:S_fullsep} extends directly to any fixed $N \ge 3$ laboratories by replacing $AB$ with the first $N - 1$ laboratories and $C$ with the $N$-th laboratory (without iterating directly, since the remaining $(N - 1)$-party marginal can be mixed).

\paragraph{Single-species and multi-species hypothesis testing.}
For any tripartite state $\omega$ (pure or mixed) and fixed type-I rejection tolerance $\epsilon \in (0, 1)$, define the composite hypothesis-testing divergence
\begin{equation}
D_H^\epsilon(\omega \| \mathcal{T}_K) := -\log \min_{\substack{0 \le Q \le \mathbb{I}\\ \mathrm{Tr}(Q\omega) \ge 1 - \epsilon}} \max_{\Omega \in \mathcal{T}_K} \mathrm{Tr}(Q\Omega).
\label{eq:S_testing}
\end{equation}
For each fixed $t \ge 0$, the sequence $\mathcal{T}_{K_n(t)}$ is closed and convex, contains a full-rank state, and is closed under tensor products across block lengths since $K_n(t) K_m(t) \le K_{n+m}(t)$. Unlike the partial-trace axiom of Ref.~\cite{Lami2025IEEE}, properties State1 to State3 of Theorem~1 in Hayashi and Yamasaki \cite{HayashiYamasaki2025} require no closure under discarding a site while reducing $K_n(t)$ to $K_{n-1}(t)$. Applying their generalized quantum Stein lemma in bits establishes, for every finite-dimensional tripartite state $\rho$,
\begin{equation}
\lim_{n\to\infty} \frac{1}{n} D_H^\epsilon\!\left(\rho^{\otimes n} \,\|\, \mathcal{T}_{K_n(t)}\right)
= \lim_{n\to\infty} \frac{1}{n} E_{\mathcal{T}_{K_n(t)}}(\rho^{\otimes n})
=: \mathcal{E}_\rho(t).
\label{eq:S_Stein_general}
\end{equation}
On every pure tripartite state $\psi$, Eq.~\eqref{eq:S_liftbound} evaluates this exponent explicitly as
\begin{equation}
\mathcal{E}_\psi(t) = S(C)_\psi + e_{\psi_{AB}}(t).
\label{eq:S_Steinone}
\end{equation}

To handle multi-species blocks (allowing pure or mixed species), fix a finite list of tripartite states $\rho_1, \dots, \rho_{N_{\mathrm{sp}}}$ and set $V(\mathbf{m}) := \bigotimes_{\ell=1}^{N_{\mathrm{sp}}} \rho_\ell^{\otimes m_\ell}$ for $\mathbf{m} \in \mathbb{Z}_+^{N_{\mathrm{sp}}}$. Define the heterogeneous testing exponent
\begin{equation}
\mathcal{E}(\mathbf{x}, t) := \lim_{n\to\infty} \frac{1}{n} E_{\mathcal{T}_{K_n(t)}}\bigl(V(\lfloor n\mathbf{x}\rfloor)\bigr) \qquad (\mathbf{x} \in \mathbb{R}_+^{N_{\mathrm{sp}}},\; t \ge 0).
\label{eq:S_fxt_def}
\end{equation}
With ceilings, the numerator is subadditive in $n$ by $\mathcal{T}_K \otimes \mathcal{T}_L \subseteq \mathcal{T}_{KL}$ and monotone under discarding factors at fixed $K$. Changing one count by unity shifts $E_{\mathcal{T}_K}$ by at most $\log d_{ABC}^{(\ell)}$. Fekete's lemma therefore proves existence, Lipschitz continuity in $\mathbf{x}$, and invariance for every integer sequence obeying $\mathbf{m}(n) = n\mathbf{x} + o(n)$. Meanwhile, the Schmidt-partition bound Eq.~\eqref{eq:S_EK_EL} transfers directly to $\mathcal{T}_K$ and makes $\mathcal{E}(\mathbf{x}, t)$ nonincreasing and $1$-Lipschitz in $t$. Taking $m = \lfloor \gamma n\rfloor$ for $\gamma > 0$ changes counts and logarithmic budgets by $O(1)$, proving the joint homogeneity law
\begin{equation}
\mathcal{E}(\gamma\mathbf{x}, \gamma t) = \gamma \mathcal{E}(\mathbf{x}, t),
\qquad
\text{equivalently} \quad \mathcal{E}(\gamma\mathbf{x}, t) = \gamma \mathcal{E}(\mathbf{x}, t/\gamma) \quad (\gamma > 0).
\label{eq:S_joint_homog}
\end{equation}
On pure blocks, Eq.~\eqref{eq:S_liftbound} gives $\mathcal{E}(\mathbf{x}, t) = \sum_\ell x_\ell S(C)_{\psi_\ell} + P(\mathbf{x}, t)$, with $P(\mathbf{x}, t)$ from Eq.~\eqref{eq:S_Pxt_def}.

We verify that $n^{-1} D_H^\epsilon(V(\mathbf{m}(n)) \| \mathcal{T}_{K_n(t)}) \to \mathcal{E}(\mathbf{x}, t)$ for every $\mathbf{m}(n) = n\mathbf{x} + o(n)$. At fixed $K$, adding copies weakly increases $D_H^\epsilon$ since any test can ignore extra registers; at fixed counts, enlarging $K$ weakly decreases $D_H^\epsilon$ by set inclusion. Choose rational vectors $\mathbf{x}^- \le \mathbf{x} \le \mathbf{x}^+$ with a common positive integer denominator $q_0$ strictly bracketing every positive coordinate (taking $x_\ell^- = 0 < x_\ell^+$ whenever $x_\ell = 0$). Set $k_- := \lfloor n/q_0\rfloor$ and $k_+ := \lceil n/q_0\rceil$. For any $\gamma > 0$ and all sufficiently large $n$,
\begin{equation}
q_0 k_- \mathbf{x}^- \le \mathbf{m}(n) \le q_0 k_+ \mathbf{x}^+,
\qquad
K_{q_0 k_+}\bigl([t - \gamma]_+\bigr) \le K_n(t) \le K_{q_0 k_-}(t + \gamma).
\label{eq:S_rational_bracket}
\end{equation}
Treating $\Theta_\pm := V(q_0 \mathbf{x}^\pm)$ as single blocks with per-block budgets $q_0 t_\pm$ ($t_- := t + \gamma$ and $t_+ := [t - \gamma]_+$) gives via Eq.~\eqref{eq:S_Stein_general}
\begin{equation}
\lim_{n\to\infty} \frac{1}{n} D_H^\epsilon\!\left(\Theta_\pm^{\otimes k_\pm} \,\|\, \mathcal{T}_{K_{q_0 k_\pm}(t_\pm)}\right)
= \frac{1}{q_0} \mathcal{E}_{\Theta_\pm}(q_0 t_\pm)
= \mathcal{E}(\mathbf{x}^\pm, t_\pm),
\label{eq:S_block_scale}
\end{equation}
since $k_\pm / n \to 1/q_0$. Thus the lower and upper limits of $n^{-1} D_H^\epsilon(V(\mathbf{m}(n)) \| \mathcal{T}_{K_n(t)})$ lie between $\mathcal{E}(\mathbf{x}^-, t + \gamma)$ and $\mathcal{E}(\mathbf{x}^+, [t - \gamma]_+)$. Letting $\mathbf{x}^\pm \to \mathbf{x}$ and $\gamma \downarrow 0$ proves convergence to $\mathcal{E}(\mathbf{x}, t)$, including along arbitrary diverging subsequences.

\paragraph{Fixed-error upper bound and mixed-generator counting.}
Suppose a sequence of tripartite separable channels (including channels in $\overline{\mathrm{LOCC}}$) converts proportions $\mathbf{x}$ to proportions $\mathbf{y}$ with lower limiting joint error strictly below $1$. Pass to a subsequence with errors at most $\delta < 1$, and fix a rejection tolerance $\epsilon \in (0, 1 - \delta)$. For any output test $0 \le Q \le \mathbb{I}$ satisfying $\mathrm{Tr}[Q V(\mathbf{m}_{\mathrm{out}})] \ge 1 - \epsilon$, its pullback $\Lambda^\dagger(Q)$ obeys $\mathrm{Tr}[\Lambda^\dagger(Q) V(\mathbf{m}_{\mathrm{in}})] \ge 1 - \epsilon - \delta$ and, by preservation of $\mathcal{T}_K$,
\begin{equation}
\max_{\Omega \in \mathcal{T}_K} \mathrm{Tr}\bigl[\Lambda^\dagger(Q)\Omega\bigr]
= \max_{\Omega \in \mathcal{T}_K} \mathrm{Tr}\bigl[Q\Lambda(\Omega)\bigr]
\le \max_{\Omega' \in \mathcal{T}_K} \mathrm{Tr}(Q\Omega').
\label{eq:S_pullback_typeII}
\end{equation}
Therefore the hypothesis-testing divergence obeys
\begin{equation}
D_H^{\epsilon + \delta}\!\left(V(\mathbf{m}_{\mathrm{in}}) \,\|\, \mathcal{T}_{K_n(t)}\right) \ge D_H^\epsilon\!\left(V(\mathbf{m}_{\mathrm{out}}) \,\|\, \mathcal{T}_{K_n(t)}\right).
\label{eq:S_pullback_DH}
\end{equation}
Dividing by $n$ and taking the limit yields the fixed-error transfer law
\begin{equation}
\mathcal{E}(\mathbf{x}, t) \ge \mathcal{E}(\mathbf{y}, t) \qquad (\forall t \ge 0).
\label{eq:S_Steintransfer}
\end{equation}
Any strict violation forces the joint trace-distance error to $1$. Specializing to single-species pure conversion at rate $r > 0$ proves Eq.~(4) at fixed error, and taking large $t$ recovers cut conservation on pure species. Appending untouched spectators leaves the joint error unchanged, so reversible generation at matching limiting rates gives $\mathcal{E}(\mathbf{x} + \mathbf{e}_j, t) = \mathcal{E}(\mathbf{x} + \mathbf{r}_j, t)$ for all $t \ge 0$. Applying joint homogeneity Eq.~\eqref{eq:S_joint_homog} with spectator $\mathbf{x}/\gamma$ and budget $t/\gamma$ yields $\mathcal{E}(\mathbf{x} + \gamma\mathbf{e}_j, t) = \mathcal{E}(\mathbf{x} + \gamma\mathbf{r}_j, t)$ for all $\gamma \ge 0$, even along independent subsequences.

Define the full tripartite Legendre dual
\begin{equation}
\widetilde{b}_s(\mathbf{x}) := \inf_{t \ge 0}\bigl\{\mathcal{E}(\mathbf{x}, t) + st\bigr\} \qquad \bigl(s \in [0, 1]\bigr).
\label{eq:S_btilde_def}
\end{equation}
On any pure block $\mathbf{x}$, evaluating $E_{\mathcal{T}_{K_n(t)}}(V(\lceil n\mathbf{x}\rceil))$ with ceiling counts ensures subadditivity in $n$, so Fekete's lemma supplies the infimum representation $\mathcal{E}(\mathbf{x}, t) = \inf_{n \ge 1} n^{-1} E_{\mathcal{T}_{K_n(t)}}(V(\lceil n\mathbf{x}\rceil))$. Repeating Eq.~\eqref{eq:S_Bs_leg_conv} on these ceiling-rounded blocks with Eq.~\eqref{eq:S_liftbound} and $O(1)$ count Lipschitz continuity gives
\begin{equation}
\widetilde{b}_s(\mathbf{x}) = \sum_{\ell=1}^{N_{\mathrm{sp}}} x_\ell S(C)_{\psi_\ell} + \bar{b}_s(\mathbf{x}),
\label{eq:S_f_legendre}
\end{equation}
so canceling conserved $C$ entropies recovers Eq.~\eqref{eq:S_bbar_replace} and Theorem~1 (and Corollary~1) under the fixed-error criterion Eq.~\eqref{eq:S_fixed_err_crit}. Moreover, even when the $M$ generators in $\mathcal{G}$ are arbitrary finite-dimensional mixed tripartite states and the channels are arbitrary separable operations, the substitution identity
\begin{equation}
\widetilde{b}_s(\mathbf{x} + \gamma\mathbf{e}_j) = \widetilde{b}_s(\mathbf{x} + \gamma\mathbf{r}_j) \qquad (\forall \mathbf{x} \in \mathbb{R}_+^{N_{\mathrm{sp}}},\; \gamma \ge 0)
\label{eq:S_mixed_subst}
\end{equation}
still holds directly without canceling $C$ entropies. Substituting into any linear dependence Eq.~\eqref{eq:S_lin_dep_uv} yields $\widetilde{b}_s(\sum_j u_j \mathbf{e}_j) = \widetilde{b}_s(\sum_j v_j \mathbf{e}_j)$ on pure witness products. By Eqs.~\eqref{eq:S_f_legendre} and \eqref{eq:S_hetero_add}, this becomes
\begin{equation}
\sum_{j=1}^{M+1} (u_j - v_j)\bigl[h_2(p_j) + b_{p_j}(s)\bigr] = 0 \qquad \bigl(\forall s \in (0, 1)\bigr).
\label{eq:S_mixed_gen_indep}
\end{equation}
Because $h_2(p_j) + b_{p_j}(s) \to 1$ as $s \uparrow 1$ with identical exponential correction $1 - [h_2(p_j) + b_{p_j}(s)] = 1 - h_2(p_j) - b_{p_j}(s)$, subtracting the $s \uparrow 1$ limit recovers Eq.~\eqref{eq:S_lin_indep_sub} verbatim and forces $\mathbf{u} = \mathbf{v}$. Thus any $M$ finite-dimensional tripartite states, pure or mixed, reversibly generate at most $M$ distinct $|\chi_p\rangle$ states even under separable operations with fixed errors below $1$.

The same fixed-error theorem persists under independent consumable sublinear assistance and classically routed sublinear quantum communication (Sections~\ref{sec:S5.1} and \ref{sec:S5.2}), where independence from the primary input is assumed explicitly for mixed generators. Choose $w_n = o(n)$ with $\max_Y S(Y_{\mathrm{aux}}) = o(w_n)$, and project each local auxiliary marginal onto eigenvalues at least $2^{-w_n}$. By Markov's inequality and a union bound, the product projection succeeds with probability at least $1 - \sum_Y S(Y_{\mathrm{aux}})/w_n = 1 - o(1)$, so by the gentle measurement lemma the normalized post-projection state lies within trace distance $o(1)$ of $\tau_{\mathrm{aux},n}$ and has local support dimensions at most $2^{w_n}$. That compressed state can be prepared locally by one party, distributed by teleportation using $O(w_n)$ Bell pairs (additional pure species at zero limiting rate), and mapped back into the original auxiliary spaces by local isometric embeddings. Contractivity preserves $\liminf T < 1$, reducing independent consumable assistance and classically routed sublinear quantum communication directly to Eq.~\eqref{eq:S_Steintransfer}.

\paragraph{Fixed-error two-sided balance law Eq.~(5) for pure product blocks.}
We now prove that for conversions between finite-species products of \emph{pure} tripartite states under arbitrary separable channels, the complementary lower bound of Eq.~(5) also holds whenever $\liminf_n T_n < 1$.

\begin{theorem}[Fixed-error two-sided balance]
\label{thm:S_fixed_two_sided}
Suppose a sequence of tripartite separable channels $\Lambda_n$ converts pure finite-species product blocks $|\phi_n\rangle$ (proportions $\mathbf{x}$) into pure finite-species product blocks $|\psi_n\rangle$ (proportions $\mathbf{y}$) with $\liminf_{n\to\infty} T(\Lambda_n(\phi_n), \psi_n) < 1$. Let $s_Y^{\mathrm{in}} := \lim_{n\to\infty} n^{-1} S(Y)_{\phi_n}$, $s_Y^{\mathrm{out}} := \lim_{n\to\infty} n^{-1} S(Y)_{\psi_n}$, and $\Delta_Y := s_Y^{\mathrm{in}} - s_Y^{\mathrm{out}}$ for $Y \in \{A, B, C\}$. Then for every $t \ge 0$,
\begin{equation}
0 \le \mathcal{E}(\mathbf{x}, t) - \mathcal{E}(\mathbf{y}, t) \le \Delta_A + \Delta_B + \Delta_C,
\qquad
-\Delta_A - \Delta_B \le P(\mathbf{y}, t) - P(\mathbf{x}, t) \le \Delta_C.
\label{eq:S_fixed_two_sided}
\end{equation}
\end{theorem}

\begin{proof}
The lower inequality $0 \le \mathcal{E}(\mathbf{x}, t) - \mathcal{E}(\mathbf{y}, t)$ is Eq.~\eqref{eq:S_Steintransfer}, which already forces $\Delta_Y \ge 0$ ($Y = A, B, C$) by taking large $t$ on cyclic permutations. It remains to prove $\mathcal{E}(\mathbf{y}, t) \ge \mathcal{E}(\mathbf{x}, t) - D_{\mathrm{in}} + D_{\mathrm{out}}$, where $D_{\mathrm{in}} := \sum_Y s_Y^{\mathrm{in}}$ and $D_{\mathrm{out}} := \sum_Y s_Y^{\mathrm{out}}$. Substituting $\mathcal{E}(\mathbf{x}, t) = s_C^{\mathrm{in}} + P(\mathbf{x}, t)$ and $\mathcal{E}(\mathbf{y}, t) = s_C^{\mathrm{out}} + P(\mathbf{y}, t)$ then yields Eq.~\eqref{eq:S_fixed_two_sided}.

Pass to a diverging subsequence on which $T(\Lambda_n(\phi_n), \psi_n) \le \delta < 1$, and set $c_0 := 1 - \delta > 0$, so $\langle\psi_n|\Lambda_n(\phi_n)|\psi_n\rangle \ge c_0$. Write $h_K(Q) := \max_{\Omega \in \mathcal{T}_K} \mathrm{Tr}(Q\Omega)$ for any $Q \ge 0$, and fix small constants $\epsilon := c_0/16$ and $\eta > 0$. By Eq.~\eqref{eq:S_block_scale}, for all sufficiently large $n$ there exists an input test $0 \le Q_n \le \mathbb{I}$ satisfying $\langle\phi_n|Q_n|\phi_n\rangle \ge 1 - \epsilon$ and $h_{K_n(t)}(Q_n) \le 2^{-n[\mathcal{E}(\mathbf{x}, t) - \eta]}$.

For each party $Y \in \{A, B, C\}$, choose a local typical projector $P_Y$ for $(\phi_n)_Y$ (acting as the identity on any zero-rate species, which contribute $2^{o(n)}$ to rank) obeying $\operatorname{rank} P_Y \le 2^{n(s_Y^{\mathrm{in}} + \eta)}$ and $\|(\mathbb{I} - P_Y)|\phi_n\rangle\|_2 \to 0$. Set $P := P_A \otimes P_B \otimes P_C$ (so $\operatorname{rank} P \le 2^{n(D_{\mathrm{in}} + 3\eta)}$ and $\|(\mathbb{I} - P)|\phi_n\rangle\|_2 \to 0$) and define $|u_n\rangle := P Q_n |\phi_n\rangle$. Since $Q_n^2 \le Q_n$, we have
\begin{equation}
\||u_n\rangle - |\phi_n\rangle\|_2 \le \|(Q_n - \mathbb{I})|\phi_n\rangle\|_2 + \|(\mathbb{I} - P)|\phi_n\rangle\|_2 \le \sqrt{\epsilon} + o(1),
\label{eq:S_un_err}
\end{equation}
and $|u_n\rangle\langle u_n| \le P Q_n P$. Because the product contraction $P$ maps $\mathcal{T}_K$ into its subnormalized cone,
\begin{equation}
h_{K_n(t)}(|u_n\rangle\langle u_n|) \le h_{K_n(t)}(Q_n) \le 2^{-n[\mathcal{E}(\mathbf{x}, t) - \eta]}.
\label{eq:S_un_hK}
\end{equation}

Write the separable channel in finite product Kraus form $\Lambda_n(X) = \sum_j K_j X K_j^\dagger$ with $K_j = K_{jA} \otimes K_{jB} \otimes K_{jC}$ and $\sum_j K_j^\dagger K_j = \mathbb{I}$. For each $j$ and $Y \in \{A, B, C\}$, form the singular value decomposition of $K_{jY} P_Y$, let $V_{jY}$ project onto its $r_Y := \lfloor 2^{n(s_Y^{\mathrm{out}} - \eta)}\rfloor$ largest left singular directions (with $V_{jY} = 0$ whenever $r_Y = 0$, including $s_Y^{\mathrm{out}} = 0$), and define $T_j := \bigotimes_Y (\mathbb{I} - V_{jY})$ and $\widetilde{K}_j := T_j K_j P$. Because the $(r_Y + 1)$-th singular value satisfies $\sigma_{r_Y + 1}^2 \le \|K_{jY} P_Y\|_F^2 / (r_Y + 1)$ and $r_Y + 1 > 2^{n(s_Y^{\mathrm{out}} - \eta)}$ holds even when $r_Y = 0$, multiplicativity of operator and Frobenius norms under tensor products gives
\begin{equation}
\|\widetilde{K}_j\|_\infty^2 \le 2^{-n(D_{\mathrm{out}} - 3\eta)} \|K_j P\|_F^2.
\label{eq:S_Lj_svd}
\end{equation}
Summing Eq.~\eqref{eq:S_Lj_svd} over all branches $j$ eliminates any dependence on the number of Kraus operators,
\begin{equation}
\sum_{j} \|\widetilde{K}_j\|_\infty^2
\le 2^{-n(D_{\mathrm{out}} - 3\eta)} \sum_{j} \mathrm{Tr}(P K_j^\dagger K_j P)
= 2^{-n(D_{\mathrm{out}} - 3\eta)} \mathrm{Tr}(P)
\le 2^{n(D_{\mathrm{in}} - D_{\mathrm{out}} + 6\eta)}.
\label{eq:S_Lj_sum}
\end{equation}

On the output side, spectral typicality of $(\psi_n)_Y$ (splitting eigenvalues at $2^{-n(s_Y^{\mathrm{out}} - \eta/2)}$) implies that every projector $V$ of rank at most $2^{n(s_Y^{\mathrm{out}} - \eta)}$ satisfies $\mathrm{Tr}[V(\psi_n)_Y] \le o(1) + 2^{-n\eta/2} = o(1)$ uniformly in $V$. Hence $\max_j \|(\mathbb{I} - T_j)|\psi_n\rangle\|_2 = o(1)$. Because $P|u_n\rangle = |u_n\rangle$ and $\sum_j \|K_j|u_n\rangle\|_2^2 = \|u_n\|_2^2 \le 1$, we obtain
\begin{equation}
\sum_{j} \bigl|\langle\psi_n|(K_j - \widetilde{K}_j)|u_n\rangle\bigr|^2
\le \max_{j} \|(\mathbb{I} - T_j)|\psi_n\rangle\|_2^2 \sum_{j} \|K_j|u_n\rangle\|_2^2 = o(1).
\label{eq:S_trunc_neglig}
\end{equation}
Applying the triangle inequality in $\ell^2$ over $j$ together with Eq.~\eqref{eq:S_un_err} and $\epsilon = c_0/16$ gives, for all sufficiently large $n$,
\begin{equation}
\left(\sum_{j} \bigl|\langle\psi_n|\widetilde{K}_j|u_n\rangle\bigr|^2\right)^{1/2}
\ge \sqrt{c_0} - \sqrt{\epsilon} - o(1)
\ge \frac{\sqrt{c_0}}{2},
\qquad
\sum_{j} \bigl|\langle\psi_n|\widetilde{K}_j|u_n\rangle\bigr|^2 \ge \frac{c_0}{4}.
\label{eq:S_output_accept}
\end{equation}

Finally, define the output test operator $Q'_n := \sum_j \widetilde{K}_j |u_n\rangle\langle u_n| \widetilde{K}_j^\dagger \ge 0$. Since $\sum_j \widetilde{K}_j^\dagger \widetilde{K}_j \le P$ and $\|u_n\|_2^2 \le 1$, we have $\mathrm{Tr}(Q'_n) \le 1$, hence $0 \le Q'_n \le \mathbb{I}$ with target acceptance $\langle\psi_n|Q'_n|\psi_n\rangle \ge c_0/4$. Because each normalized product contraction $\widetilde{K}_j^\dagger / \|\widetilde{K}_j\|_\infty$ maps $\mathcal{T}_K$ into its subnormalized cone, Eqs.~\eqref{eq:S_un_hK} and \eqref{eq:S_Lj_sum} bound every $\Omega \in \mathcal{T}_{K_n(t)}$ by
\begin{equation}
\mathrm{Tr}(Q'_n \Omega)
= \sum_{j} \langle u_n| \widetilde{K}_j^\dagger \Omega \widetilde{K}_j |u_n\rangle
\le \left(\sum_{j} \|\widetilde{K}_j\|_\infty^2\right) h_{K_n(t)}(|u_n\rangle\langle u_n|)
\le 2^{-n[\mathcal{E}(\mathbf{x}, t) - D_{\mathrm{in}} + D_{\mathrm{out}} - 7\eta]}.
\label{eq:S_Qprime_hK}
\end{equation}
Since the rejection tolerance $1 - c_0/4$ lies strictly inside $(0, 1)$, Eq.~\eqref{eq:S_block_scale} implies $\mathcal{E}(\mathbf{y}, t) \ge \mathcal{E}(\mathbf{x}, t) - D_{\mathrm{in}} + D_{\mathrm{out}} - 7\eta$. Letting $\eta \downarrow 0$ completes the proof.
\end{proof}

Specializing Theorem~\ref{thm:S_fixed_two_sided} to single-species conversion at rate $r > 0$ establishes Eq.~(5) at any fixed error below $1$ under separable channels.

\paragraph{Quantitative stability of unidirectional compression.}
We now derive the target-dependent minimum cut-entropy loss $L_{\min}(p_1, \dots, p_{M+1}) > 0$ stated in the Main Text. Fix $M + 1$ distinct parameters $0 < p_1 < \dots < p_{M+1} < 1/2$, and suppose $M$ fixed finite-dimensional pure generators $|g_1\rangle, \dots, |g_M\rangle$ prepare every $|\chi_{p_j}\rangle$ one way (without recovery) at rate vectors $\mathbf{r}_j \in \mathbb{R}_+^M$ under separable channels with $\liminf_n T_n < 1$. Define the total cut entropy wasted per copy on target $j$ by
\begin{equation}
L_j := \sum_{Y=A,B,C}\left[\sum_{i=1}^{M} r_{j,i} S(Y)_{g_i} - S(Y)_{\chi_{p_j}}\right] \ge 0,
\label{eq:S_Lj_total_def}
\end{equation}
and set $w_j(s) := h_2(p_j) + b_{p_j}(s)$ for $s \in [0, 1]$ (with continuous boundary values $w_j(0) = h_2(p_j)$ and $w_j(1) = 1$). Appending untouched spectators $\mathbf{x} \in \mathbb{R}_+^{N_{\mathrm{sp}}}$ preserves $\liminf_n T_n < 1$ and leaves $\Delta_A + \Delta_B + \Delta_C = L_j$ unchanged. Applying Theorem~\ref{thm:S_fixed_two_sided} gives $0 \le \mathcal{E}(\mathbf{x} + \mathbf{r}_j, t) - \mathcal{E}(\mathbf{x} + \mathbf{e}_j, t) \le L_j$ for all $t \ge 0$. Taking the infimum over $t \ge 0$ in Eq.~\eqref{eq:S_btilde_def} and using homogeneity yields
\begin{equation}
0 \le \widetilde{b}_s(\mathbf{x} + \gamma\mathbf{r}_j) - \widetilde{b}_s(\mathbf{x} + \gamma\mathbf{e}_j) \le \gamma L_j \qquad (\forall \mathbf{x} \in \mathbb{R}_+^{N_{\mathrm{sp}}},\; \gamma \ge 0,\; s \in [0, 1]).
\label{eq:S_btilde_stab_step}
\end{equation}
Choose a nonzero linear dependence $\sum_{j=1}^{M+1} \alpha_j \mathbf{r}_j = 0$ normalized to $\|\boldsymbol{\alpha}\|_1 = \sum_{j=1}^{M+1} |\alpha_j| = 1$, and split $\alpha_j = u_j - v_j$ into nonnegative parts with $u_j v_j = 0$, so $\sum_j u_j \mathbf{r}_j = \sum_j v_j \mathbf{r}_j =: \mathbf{y}$ and $\max\{\sum_j u_j, \sum_j v_j\} \le 1$. Repeated application of Eq.~\eqref{eq:S_btilde_stab_step} together with Eqs.~\eqref{eq:S_f_legendre} and \eqref{eq:S_hetero_add} gives
\begin{equation}
0 \le \widetilde{b}_s(\mathbf{y}) - \sum_{j=1}^{M+1} u_j w_j(s) \le \sum_{j=1}^{M+1} u_j L_j,
\qquad
0 \le \widetilde{b}_s(\mathbf{y}) - \sum_{j=1}^{M+1} v_j w_j(s) \le \sum_{j=1}^{M+1} v_j L_j.
\label{eq:S_btilde_uv_bounds}
\end{equation}
Subtracting the two inequalities in Eq.~\eqref{eq:S_btilde_uv_bounds} yields
\begin{equation}
\left|\sum_{j=1}^{M+1} \alpha_j w_j(s)\right|
\le \max\!\left\{\sum_{j=1}^{M+1} u_j L_j,\; \sum_{j=1}^{M+1} v_j L_j\right\}
\le \max_{1 \le j \le M+1} L_j
\qquad \bigl(\forall s \in [0, 1]\bigr).
\label{eq:S_stab_sub}
\end{equation}
Taking the supremum over $s \in [0, 1]$ and minimizing over the compact $\ell^1$ unit sphere proves
\begin{equation}
\max_{1 \le j \le M+1} L_j
\ge L_{\min}(p_1, \dots, p_{M+1})
:= \min_{\|\boldsymbol{\alpha}\|_1 = 1} \sup_{s \in [0, 1]} \left|\sum_{j=1}^{M+1} \alpha_j w_j(s)\right| > 0,
\label{eq:S_Lmin_def}
\end{equation}
where strict positivity follows from linear independence of $\{w_j(s)\}$ (Section~\ref{sec:S4.3}) and continuity on the compact unit sphere.

As a concrete numerical example, consider $M = 2$ pure generators and three targets $(p_1, p_2, p_3) = (0.01, 0.1, 0.4)$. Evaluating $w_j(s) = h_2(p_j) + b_{p_j}(s)$ at just three slopes $s \in \{0, 1/2, 1\}$ gives the $3 \times 3$ matrix
\begin{equation}
W_{\mathrm{st}} =
\begin{pmatrix}
0.08079314 & 0.46899559 & 0.97095059 \\
0.56500821 & 0.81754344 & 0.99892635 \\
1 & 1 & 1
\end{pmatrix}.
\label{eq:S_W_stab}
\end{equation}
For every $\boldsymbol{\alpha}$ with $\|\boldsymbol{\alpha}\|_1 = 1$, submultiplicativity gives
\begin{equation}
1 = \bigl\|W_{\mathrm{st}}^{-1} W_{\mathrm{st}}\boldsymbol{\alpha}\bigr\|_1 \le \bigl\|W_{\mathrm{st}}^{-1}\bigr\|_{\infty\to 1} \bigl\|W_{\mathrm{st}}\boldsymbol{\alpha}\bigr\|_\infty,
\label{eq:S_W_stab_norm}
\end{equation}
certifying
\begin{equation}
L_{\min}(0.01, 0.1, 0.4) \ge \frac{1}{\|W_{\mathrm{st}}^{-1}\|_{\infty\to 1}} \approx 0.01547905 > 0.0154.
\label{eq:S_Lmin_num}
\end{equation}
Thus any two pure tripartite resources of arbitrary finite local dimensions preparing these three witnesses under separable channels at fixed error below $1$ must waste at least $0.0154$ bits of total cut entropy per copy on at least one target.

\paragraph{Exact error threshold for correlated returned catalysts.}
Unlike independent consumable assistance or vanishing-error catalysis (Section~\ref{sec:S5.3}), combining a fixed positive error tolerance $\delta$ with an exactly returned catalyst that may remain correlated with the output breaks Theorem~1 \cite{Masajada2026Preprint}. We now determine the exact optimal common trace-distance tolerance $\delta_{\min}(p)$ for reversible conversion between a single GHZ resource and $|\chi_p\rangle$ at any matching limiting rate $r > 0$ under exact marginal catalyst return,
\begin{equation}
\delta_{\min}(p) = 1 - \sqrt{h_2(p)}.
\label{eq:S_cat_exact_thresh}
\end{equation}

For the converse, suppose a pure input block with single-party cut entropy $n h_{\mathrm{in}} + o(n)$ across a chosen bipartition is converted with an exactly returned catalyst $\tau_n$ into a pure target block of cut entropy $n h_{\mathrm{out}} + o(n)$ at primary trace-distance error at most $\delta \in [0, 1)$. Reusing the exact catalyst marginal $L$ times on fresh inputs produces $L$ (possibly correlated) output blocks, each within $\delta$ of the ideal pure target. Applying bipartite entanglement concentration across the chosen cut to each output block yields rank-$d_n$ maximally entangled targets ($\log d_n = n h_{\mathrm{out}} + o(n)$) with error at most $\delta + o(1)$. Measuring each block with its maximally entangled target projector produces an $L$-bit outcome whose expected Hamming weight is at least $L[1 - \delta - o(1)]$. On any globally separable state across the cut, any $L$-bit pattern with Hamming weight $k$ has probability at most $d_n^{-k}$, because its marginal on the $k$ successful blocks remains separable. Data processing of $E_1$ under this $L$-bit measurement and the $L$-bit Shannon entropy bound give
\begin{equation}
L\bigl[n h_{\mathrm{in}} + o(n)\bigr] + E_1(\tau_n)
\ge E_1(\text{joint output})
\ge L\bigl[1 - \delta - o(1)\bigr]\log d_n - L.
\label{eq:S_cat_cut_step}
\end{equation}
Dividing Eq.~\eqref{eq:S_cat_cut_step} by $nL$, letting $L \to \infty$ at fixed $n$, and then sending $n \to \infty$ proves the correlated-catalytic cut law
\begin{equation}
(1 - \delta)\, h_{\mathrm{out}} \le h_{\mathrm{in}}.
\label{eq:S_cat_cut_law}
\end{equation}
For reversible generation of $|\chi_p\rangle$ from $r$ GHZ states per copy at common tolerance $\delta$, applying Eq.~\eqref{eq:S_cat_cut_law} across $A:BC$ in formation gives $1 - \delta \le r$, and across $C:AB$ in recovery gives $(1 - \delta)r \le h_2(p)$. Combining both yields $(1 - \delta)^2 \le h_2(p)$, hence $\delta \ge 1 - \sqrt{h_2(p)}$.

For achievability, fix any rational $a/b \in (0, 1)$ and any pure resource $|\zeta\rangle$. Following the cyclic clock construction of Ref.~\cite{Masajada2026Preprint}, prepare a catalyst consisting of a uniform mixture of locally readable classical levels $i \in \{0, \dots, b - 1\}$ storing $i$ copies of $|\zeta\rangle$ (padded with product states to a uniform dimension). On receiving $a$ fresh copies of $|\zeta\rangle$, update $j := (i + a) \bmod b$; whenever $i + a \ge b$ (which occurs for exactly $a$ levels), release $b$ copies of $|\zeta\rangle$ and store $j$ copies in the catalyst, while for $i + a < b$ store $j$ copies and output a fixed product state. Because $i \mapsto (i + a) \bmod b$ is a bijection, the catalyst marginal is preserved identically, while the output succeeds with probability $a/b$ (joint trace-distance error at most $1 - a/b$). Setting $r = \sqrt{h_2(p)}$ and combining two independent catalyst registers (leaving the unused register untouched in the opposite direction), formation amplifies $rn$ GHZ states to $n$ GHZ states with success probability approaching $r$ and converts them deterministically to $|\chi_p\rangle^{\otimes n}$ via Eq.~\eqref{eq:S_ghz_to_chi}. Recovery amplifies $n$ copies of $|\chi_p\rangle$ to $\lfloor rn/h_2(p)\rfloor$ copies with success probability approaching $h_2(p)/r$ and applies GHZ-only distillation \cite{Smolin2005PRA} to output $rn$ GHZ states with vanishing distillation error (without disturbing the exact catalyst return). Both directions achieve asymptotic error approaching $1 - \sqrt{h_2(p)}$, establishing Eq.~\eqref{eq:S_cat_exact_thresh} and showing that at any fixed error tolerance $\delta \in (0, 1)$, a single GHZ resource reversibly covers precisely the parameter region $h_2(p) \ge (1 - \delta)^2$.

\subsection{Shorter Counting Proof Without the Exact Profile}
\label{sec:S6.4}

Although Theorem~3 is required for the quantitative rate brackets and Fig.~1, the sharp at-most-$M$ count of Theorem~1 can also be proved without solving Eq.~\eqref{eq:S_z_eq} or proving heterogeneous additivity. Combining Eq.~\eqref{eq:S_mixed_subst}, norm tensorization, and fixed-weight Hamming superpositions yields the full count for both pure and mixed generators under separable channels at fixed error below $1$.

For any finite nonnegative combination $\mathbf{u} \in \mathbb{R}_+^{M+1}$ of witnesses $|\chi_{p_j}\rangle$, define the improvement relative to the $K = 1$ separable intercept by
\begin{equation}
\Delta_s(\mathbf{u}) := \sum_{j=1}^{M+1} u_j - \widetilde{b}_s\!\left(\sum_{j=1}^{M+1} u_j \mathbf{e}_j\right)
= \sum_{j=1}^{M+1} u_j\bigl[1 - h_2(p_j)\bigr] - \bar{b}_s\!\left(\sum_{j=1}^{M+1} u_j \mathbf{e}_j\right) \ge 0,
\label{eq:S_Delta_u_def}
\end{equation}
where the second equality uses Eq.~\eqref{eq:S_f_legendre} and nonnegativity follows by testing $K = 1$ with $\sigma_0^{\otimes \sum_j \lfloor n u_j\rfloor}$. Fix $p \in (0, 1/2)$, set $\xi := 1 - 2p$, and set $\nu := 2/(1 + s)$.

\paragraph{Upper bound from unoptimized weights.}
Insert the unoptimized weight $\lambda = p/(1 - p)$ into Eq.~\eqref{eq:S_bp_lower_step}. With $G_{\lambda,\nu}(y)$ from Eq.~\eqref{eq:S_g_deriv}, we have $p\log\lambda - \log G_{\lambda,\nu}(0) = 1 - h_2(p)$ and
\begin{equation}
\frac{G_{\lambda,\nu}(y)}{G_{\lambda,\nu}(0)} = \frac{1 + 2\xi y + y^2}{(1 + y^\nu)^{2/\nu}} \qquad (0 \le y \le 1).
\label{eq:S_g_unopt}
\end{equation}
For any $\alpha_+ \in (\xi, 1)$, choose $d_0 \in (0, 1)$ obeying $d_0 < 2(\alpha_+ - \xi)$. On $[d_0, 1]$, Eq.~\eqref{eq:S_g_unopt} converges uniformly as $\nu \downarrow 1$ to $(1 + 2\xi y + y^2)/(1 + y)^2 < 1$. On $(0, d_0)$ with $y^{\nu - 1} \ge \alpha_+$, Bernoulli's inequality gives $(1 + y^\nu)^{2/\nu} \ge 1 + (2\alpha_+/\nu)y$, which exceeds $1 + (2\xi + d_0)y$ for $\nu$ close to $1$. On the remaining region $0 \le y < \alpha_+^{1/(\nu - 1)}$, the ratio is at most $1 + 3\alpha_+^{1/(\nu - 1)}$. Applying this weight to each species at common $\nu$ with Eq.~\eqref{eq:S_tensor_power} yields, for every $\alpha_+ \in (\max_{j:u_j>0}(1 - 2p_j),\, 1)$ and all $s$ sufficiently close to $1$,
\begin{equation}
0 \le \Delta_s(\mathbf{u}) \le \left(\sum_{j=1}^{M+1} u_j\right)\log\!\left(1 + 3\alpha_+^{(1+s)/(1-s)}\right).
\label{eq:S_shell_upper}
\end{equation}

\paragraph{Lower bound from a single Hamming sphere.}
Fix any $\alpha_- \in (0, \xi)$ and small $q > 0$, and set $k := \lfloor nq\rfloor$. Embed the uniform unit vector over all binary strings of Hamming weight $k$ via $V^{\otimes n}$ (Schmidt rank $K = \binom{n}{k}$) and dephase by paired bit flips as in Section~\ref{sec:S4.3}. Each Bell string of Hamming weight $w$ receives probability $2^{-n} K R_k(w)^2$, where the normalized Krawtchouk coefficient \cite{Kirshner2021IEEE} is
\begin{equation}
R_k(w) := \binom{n}{k}^{-1} [x^k](1 - x)^w (1 + x)^{n - w}.
\label{eq:S_krawtchouk}
\end{equation}
Differentiating $A(x) := (1 - x)^w(1 + x)^{n - w}$ and multiplying by $1 - x^2$ gives $(1 - x^2)A'(x) = (n - 2w - nx)A(x)$, which yields the three-term recurrence
\begin{equation}
(n - \ell) R_{\ell + 1}(w) = (n - 2w) R_\ell(w) - \ell R_{\ell - 1}(w),
\qquad
R_0(w) = 1,
\qquad
R_1(w) = 1 - \frac{2w}{n}.
\label{eq:S_kraw_rec}
\end{equation}
Choose $\delta, q > 0$ small enough that $\xi - 2\delta - q/\alpha_- \ge \alpha_-$. Whenever $|w/n - p| \le \delta$, induction over $0 \le \ell < k$ yields $R_{\ell + 1}(w)/R_\ell(w) \ge \alpha_-$, hence $R_k(w) \ge \alpha_-^k$. Mixing this dephased state equally with $\sigma_0^{\otimes n}$ assigns probability at least $2^{-n - 1} K \alpha_-^{2k}$ to every typical string and at least $2^{-n - 1}$ elsewhere. Since the atypical target probability vanishes and $n^{-1}\log K \to h_2(q)$, evaluating the relative entropy and adding $s\log K$ gives $1 - h_2(p) - b_p(s) \ge (1 - s)h_2(q) + 2q\log\alpha_-$. Optimizing at $q = \alpha_-^{2/(1 - s)}/(1 + \alpha_-^{2/(1 - s)})$ (admissibly small as $s \uparrow 1$) and using subadditivity with $\sigma_0$ on all other species gives, for every $j$ with $u_j > 0$ and $\alpha_- < 1 - 2p_j$,
\begin{equation}
\Delta_s(\mathbf{u}) \ge u_j(1 - s)\log\!\left(1 + \alpha_-^{2/(1 - s)}\right).
\label{eq:S_shell_lower}
\end{equation}

Raising Eqs.~\eqref{eq:S_shell_upper} and \eqref{eq:S_shell_lower} to the power $(1 - s)/2$, taking $s \uparrow 1$ (using $\log(1 + x) \sim x/\ln 2$ and $(1 - s)^{(1 - s)/2} \to 1$), and then sending $\alpha_\pm$ to $\max_{j:u_j>0}(1 - 2p_j)$ from opposite sides establishes, for every nonempty $\mathbf{u}$,
\begin{equation}
\lim_{s \uparrow 1} \bigl[\Delta_s(\mathbf{u})\bigr]^{(1 - s)/2} = \max_{j : u_j > 0}(1 - 2p_j).
\label{eq:S_shell_limit}
\end{equation}
Now split any nonzero linear dependence of the $M + 1$ generator rate vectors into nonnegative vectors $\mathbf{u}$ and $\mathbf{v}$ with disjoint supports. Spectator substitution Eq.~\eqref{eq:S_mixed_subst} equates $\widetilde{b}_s(\sum_j u_j \mathbf{e}_j) = \widetilde{b}_s(\sum_j v_j \mathbf{e}_j)$. Equation~\eqref{eq:S_shell_upper} forces equality of the $s \uparrow 1$ limits $\sum_j u_j = \sum_j v_j$, whence $\Delta_s(\mathbf{u}) = \Delta_s(\mathbf{v})$ for every $s \in (0, 1)$. Two nonempty disjoint subsets of distinct parameters cannot share the same smallest $p_j$, contradicting Eq.~\eqref{eq:S_shell_limit}, while an empty side gives $\Delta_s = 0$, contradicting Eq.~\eqref{eq:S_shell_lower}. This proves the sharp at-most-$M$ count for both pure and mixed generators without solving the exact profile.

\bibliography{Refs}